\documentclass[11pt]{article}
\usepackage{amssymb,amsmath}
\usepackage{bm} 
\usepackage{booktabs} 
\usepackage{array}
\usepackage{latexsym}
\usepackage{graphicx}
\usepackage{color}
\usepackage{datetime}
\usepackage[nosort]{cite}   
\usepackage{verbatim}
\usepackage{enumerate}
\usepackage{chngpage} 
\usepackage{mathrsfs}
\usepackage{euscript}
\usepackage{psfrag}
\usepackage[normalem]{ulem}

\usepackage{datetime}

\usepackage[nosort]{cite}
\usepackage{chngpage} 
\usepackage{setspace}
\usepackage{tensor}

\usepackage{tensor}

\usepackage{mciteplus}

\usepackage[colorlinks=true,      linkcolor=blue,      urlcolor=blue,      
            filecolor=blue,      citecolor=blue,       pdfstartview=FitH,     
						pdfpagemode=UseNone,      bookmarksopen=true]{hyperref}  
\usepackage[all]{hypcap}     

\definecolor{cardinal}{rgb}{0.6,0,0}
\definecolor{darkgreen}{rgb}{0,0.4,0}
\definecolor{golden}{rgb}{0.92, 0.7, 0}
\definecolor{midnight}{rgb}{0, 0, 0.5}
\definecolor{darkblue}{rgb}{0, 0, 0.7}
\definecolor{purple}{rgb}{0.5, 0, 0.5}

\newcommand{\AdS}{\mathrm{AdS}}

\def\nBPS#1{$\frac{1}{#1}$-BPS}

\def\oneone{\rlap 1\mkern4mu{\rm l}}
\def\IR{\mathbb{R}}

\def\IZ{\mathbb{Z}}

\def\coeff#1#2{\relax{\textstyle {#1 \over #2}}\displaystyle}

\def\IR{\mathbb{R}}

\def\IZ{\mathbb{Z}}

\def\cA{{\cal A}}

\def\cH{{\cal H}}

\def\cL{{\cal L}}

\def\cN{{\cal N}}

\def\cU{{\cal U}}

\def\nBPS#1{$\frac{1}{#1}$-BPS}

\numberwithin{equation}{section}

\begin{document}

\phantom{AAA}
\vspace{-10mm}

\begin{flushright}
%
%
\end{flushright}

\vspace{0.19cm}

\begin{center}

{\huge {\bf   Scaling Brane Intersections: }}\\
{\huge {\bf \vspace*{.25cm}  }}
{\huge {\bf  CFT's from Multi-dimensional Spikes }}\\
{\huge {\bf \vspace*{.25cm}  }}

\vspace{1cm}

{\large{\bf { Iosif Bena$^{1}$, Rapha\"el Dulac$^{1}$, Dimitrios Toulikas$^{2}$\\ and  Nicholas P. Warner$^{1,3,4}$}}}
 
\vspace{1cm}

$^1$Institut de Physique Th\'eorique, \\
Universit\'e Paris Saclay, CEA, CNRS,\\
Orme des Merisiers, Gif sur Yvette, 91191 CEDEX, France \\[12pt]

$^2$Department of Physics, \\ 
Ben-Gurion University of the Negev, \\
Beer Sheva 84105, Israel \\ [12pt]

\centerline{$^2$Department of Physics and Astronomy}
\centerline{and $^3$Department of Mathematics,}
\centerline{University of Southern California,} 
\centerline{Los Angeles, CA 90089, USA}

\vspace{10mm} 
{\footnotesize\upshape\ttfamily iosif.bena @ ipht.fr,  raphael.dulac @ ipht.fr, toulikas @ post.bgu.ac.il, warner @ usc.edu} \\

\vspace{1.2cm}
 
\textsc{Abstract}
 
\end{center}

\begin{adjustwidth}{3mm}{3mm} 

\vspace{-1.9mm}
\noindent
We reveal the brane origin of an extensive range of $AdS_n\times S^p\times S^q\times \Sigma$ solutions, where $\Sigma$ is a Riemann surface, or a line.  This includes all the $AdS_n\times S^2\times S^{6-n}\times \Sigma$ and $AdS_2\times S^n\times S^{6-n}\times \Sigma$ solutions in ten dimensions as well as the eleven-dimensional $AdS_3\times S^3\times S^3\times \Sigma$ solutions and the Massive-Type-IIA $AdS_7\times S^2\times \{\rm Line\}$ and $AdS_2\times S^7\times \{\rm Line\}$ solutions. We show that all these solutions are obtained by zooming on certain scale-invariant regions of spikes formed by two or three types of intersecting branes, and show how every one of these solutions is governed by taking scaling limits of the same ``Monge-Amp\`ere-like'' equation that governs the M2-M5-M5' system. These solutions  preserve the same eight {Poincar\'e} supercharges as the original intersecting branes, and the relation between the brane coordinates and the $AdS$ coordinates is universal: the $AdS$ radial coordinate runs along the brane spikes, and the Riemann-surface coordinates parameterize the directions orthogonal to the spikes. We also show that the F1-D4-D4' system does not admit an $AdS_2 \times S^3 \times S^3 \times \Sigma$ 
scaling limit, while the D2-D4-NS5 system does not admit an $AdS_3 \times S^2 \times S^3 \times \Sigma$ scaling limit in
which both spheres realize R-symmetries.

\end{adjustwidth}

\thispagestyle{empty}
\newpage


\tableofcontents

\section{Introduction}
\label{sec:Intro}

Anti-de Sitter solutions of String Theory and M-theory provide some of the sharpest windows into the dynamics of strongly-coupled quantum field theories, conformal defects, interfaces and lower-dimensional conformal systems. In many of the best-understood examples, the emergence of an AdS factor can be traced directly to the near-horizon limit of a stack of branes. It is this microscopic picture that puts holography on firm footing, as it allows us to identify the weakly-coupled theories whose strong-coupling limit is dual to the AdS solution. 

For many highly-supersymmetric (AdS) solutions with internal sphere factors, this brane interpretation can be far from transparent. The best-known class of examples are the ten-dimensional Type-IIA or Type-IIB supergravity solutions of the form  $\AdS_{p+1} \times S^2 \times S^{5-p} \times \Sigma$ and $\AdS_2 \times S^q \times S^{6-q} \times \Sigma $, where $\Sigma$ is a nontrivial Riemann surface \cite{DHoker:2007hhe,DHoker:2007mci,DHoker:2007zhm,Gomis:2007fi,DHoker:2008lup,DHoker:2008rje,DHoker:2008wvd,Aharony:2011yc,DHoker:2016ujz,DHoker:2017mds,Corbino:2017tfl,Corbino:2018fwb}.

These geometries preserve eight supersymmetries and eight superconformal symmetries and are among the most symmetric and tractable solutions that are used for investigating holographic defects, interfaces and boundaries. They are usually described as warped products, with the warp factors and fluxes varying over a Riemann  surface, $\Sigma$. Many of these solutions have singular sources inside, or on the boundaries of $\Sigma$, and many of them have regions where the spheres contract and give rise to topologically non-trivial cycles threaded by RR or NS-NS fluxes. One can use these fluxes to guess the {\em types} of branes that may have given rise to these solutions, but the exact shapes and asymptotic behavior of these branes, as well as the mechanism that produces these solutions, remain elusive.

The purpose of this paper is to reveal the brane origin of all these solutions (and where applicable their M-theory uplifts), as well as the  massive Type-IIA $\AdS_7 \times S^2 \times \{\rm Line\}$ \cite{Imamura:2001cr,Apruzzi:2013yva,Bobev:2016phc,Macpherson:2016xwk} and $\AdS_2 \times S^7 \times \{\rm Line\}$ solutions \cite{Dibitetto:2018gbk,Lozano:2025ief}. They all arise by zooming into scale-invariant regions of brane spikes, or bulges, formed by several mutually supersymmetric stacks of branes that interact, intersect or pull on each other. The AdS factor is the geometric incarnation of the self-similar brane bending in the spikes: The radial direction of AdS runs along the spikes, while the two coordinates of the Riemann surface describe the transverse geometry. One parametrizes the distance between different spikes of the same kind, and the other corresponds to the angle between the planes in which different types of spikes lie. In this way, the Riemann surface controls the ``plumbing'' of the near-intersection region. The relation between brane coordinates and AdS$\times \Sigma$ coordinates is universal across the entire class of solutions.

There have, of course, been many earlier constructions of 8-supercharge $\AdS\times S \times S $ solutions, such as those in 
\cite{Boonstra:1998yu,deBoer:1999gea,Wulff:2017zbl,Lozano:2015bra,Dibitetto:2019nyz,Lozano:2021rmk, Conti:2024rwd, Conti:2024rqy, Lozano:2024idt}.
These papers simplify the problem  by smearing the brane system so that the solutions can be easily characterized in terms of harmonic functions.  This smearing obliterates most of the details of the brane intersections and spikes. Here there will be no such smearing and we will focus on the detailed structure of the intersections.  The price we will pay is that the general solutions  require the solution of a highly non-trivial, non-linear {\em master equation}. However, as we will demonstrate, this equation dramatically simplifies in the scaling, near-intersection limit.

These results fit into a broader lesson that emerged from the understanding of warped $AdS_3 \times S^3 \times S^3 \times \Sigma$ and $AdS_4 \times S^2\times S^2 \times \Sigma$ geometries as near-spike limits of solutions describing M2, or D3, branes ending on or intersecting M5, or D5, or NS5 branes \cite{Bena:2023rzm,Bena:2024dre,Bena:2025hxt,Bena:2026vlv}. In the D3-D5-NS5 system the weakly-coupled brane picture allows one to read off all the UV information about the field theory on the branes, which, in turn, allows one to derive all the infrared data of the conformal field theory/boundary/defect \cite{Gaiotto:2008sa,Gaiotto:2008ak,Assel:2011xz}. The fully back-reacted supergravity solution reorganizes this information geometrically: brane charges give rise to fluxes, the brane linking numbers give the slopes of spikes, and scale-invariant regions of bent branes give rise to anti-de Sitter throats.

In connecting the scaling solutions to  brane backgrounds, we will  show that exactly the same physics underpins all other known $AdS\times S \times S \times \Sigma$ solutions possessing eight supersymmetries. They are all governed by the same ``master'' differential equation, and emerge  from  zooming into the  spikes formed by branes or strings ending on other branes.  The spheres are the angular directions around the spikes, and the $AdS$ radius in Poincar\'e coordinates, is the direction along the spike. In this scaling limit, we show that the non-linear master equation simplifies and frequently gives rise to a linear system.

There are generically two classes of BPS branes that end on other branes while preserving eight supersymmetries:

\noindent $\bullet $ Dp branes that have $(p-1)$ common directions with a stack of D(p+2) branes. Such Dp branes end on a codimension-3 defect inside the  D(p+2) branes, forming a spike with an $S^2$ cross section. Such Dp and D(p+2) branes have 4 Neumann-Dirichlet directions and preserve 8 supercharges. Without breaking any more supersymmetry, one can also add NS5 branes that share the $(p-1)$ common directions, and extend along an orthogonal $\IR^{6-p}$. The Dp branes can also end on these NS5 branes and form spikes. Conversely, if one starts with the D(p+2) branes and the NS5 branes with $(p-1)$ common directions, these branes cannot avoid crossing each other, and when this happens  they create Dp branes via the Hanany-Witten effect \cite{Hanany:1996ie}. The $S^2$ factor in these brane intersection is universal, and these branes give rise to the $
AdS_{p+1} \times S^2 \times S^{5-p} \times \Sigma$ solutions. 

There are some limiting examples. When $p=5$, a D5 brane ends on an NS5 brane in a kink, which can be thought of as a radial direction times a zero-sphere. One can also  take $p=6$, to get D6-D8 spikes. There is now only one type of spike because D6 branes ending on NS5 branes do not form spikes \cite{Brunner:1997gk}.  The Riemann surface loses its angular direction that would normally rotate between the planes of different types of brane spikes, and the solution becomes $AdS_7 \times S^2 \times \{\rm Line\}$, where the line now parametrizes the direction orthogonal to the D6-D8 spikes \cite{Apruzzi:2013yva,Bobev:2016phc,Macpherson:2016xwk}.

\noindent $\bullet $ Stacks of D(q+1) and D(7-q) branes with 8 Neumann-Dirichlet directions, creating, by the Hanany-Witten effect \cite{Hanany:1996ie}, an orthogonal F1 string when they cross each other. Alternatively, one can consider semi-infinite stacks of F1 strings ending on these D-branes: These pull on the branes, creating spikes, and the cross-sections of the spikes are $S^{q}$ and $S^{6-q}$.  The near-horizon limit of most of these solutions gives rise to  $AdS_2 \times S^{q} \times S^{6-q} \times \Sigma$ solutions.

There are also limiting examples in this class.  First, the F1 strings can end on a D1 brane, forming a kink which, again, can be thought as a zero-sphere times a radial direction. The second limiting example is when the F1 strings end on a D0 brane, and do not form any spike. The Riemann surface loses a direction, and the solution is $AdS_2 \times S^7 \times \{\rm Line\}$, where the line is orthogonal to the F1-D8 spikes with $S^7$ cross-section.

Two of the solutions we consider have also a natural, and somewhat simpler, interpretation in M-theory. Both the D2-F1-D6 solution with an $AdS_2 \times S^1 \times S^5$ scaling limit, as well as the NS5-D4-D6 solution with an $AdS_5 \times S^1 \times S^2$ scaling limit can be uplifted to M-theory, where they describe an M2 or an M5 brane wrapping a holomorphic two-cycle in the Taub-NUT geometry generated by uplifting the D6 branes. A similar class of solutions appears in Type IIB String Theory from the scaling limit of D3 branes wrapping a holomorphic two-cycle in Taub-NUT.

Our analysis reveals a puzzle. We find that all the 8-supercharge solutions of the form $AdS_{p+1} \times S^2 \times S^{5-p} \times \Sigma$ and $AdS_2 \times S^{q} \times S^{6-q} \times \Sigma$ exist for all values of $1\leq p \leq 5$ and $0 \leq q \leq 3$, with two exceptions: $p=2$ and $q=3$. We will show how these two exceptions,  $AdS_2 \times S^3 \times S^3 \times \Sigma$ and $AdS_3 \times S^2 \times S^3 \times \Sigma$ are prohibited from appearing as a near-brane solutions preserving eight supercharges, excepts in certain special limits when the spheres decompactify and the superconformal symmetry becomes the small $\mathcal{N}=(4,4)$.

We start, in Section \ref{sec:GenRes}, by reviewing the general solution for M2-M5-M5' intersections. This gives rise to the non-linear {\em master equation} that ultimately underlies all the brane intersections considered in this paper. In Section \ref{sec:Tduals} we take a near-brane limit of the intersection and recover, all at once, the solutions of the form $AdS_{p+1} \times S^2 \times S^{5-p} \times \Sigma$. Section \ref{sec:AdS2branes} is devoted to recovering the other families of intersecting branes, which involve an F1 string and leads to geometries of the form $AdS_2 \times S^{q} \times S^{6-q} \times \Sigma$. 
We present some final comments in Section \ref{sec:Final}.

To streamline the flow of the paper and provide a clearer overview of our results, we have moved a lot of computational details and exposition into Appendices. These Appendices provide a richer and deeper exploration of some of the connections we have revealed in the main body of the paper.

Appendix \ref{sec:GammaToZero} shows that when one of the brane coordinates does not scale with the radial $AdS_3$ coordinate in M-theory, the large $\mathcal{N}=(4,4)$ super-algebra collapses to the small super-algebra. Depending on how the limit is taken, one of the spheres can either survive as the angular sphere of $\IR^4$ or decompactify. This Appendix also investigates how logarithmic scaling can arise when  naive scaling dimensions vanish. Appendix  \ref{sec:Aharony map} and Appendix \ref{sec:M5KKMM5p} focus on the D4-D6-NS5 system and its M-theory uplift to an M5-KKM-M5' system, or alternatively, an M5 wrapping a holomorphic curve in Taub-NUT. Appendix 
\ref{sec:D3} focuses on the D3-KKM-D3' system in Taub-NUT. Appendix \ref{sec:D5D7NS5-electrostatic} explains in detail how to obtain AdS$_6 \times S^2$ solutions from the scaling limit of the D5-D7-NS5 system. Appendix \ref{secD6D8NS5} and Appendix \ref{sec:D0D8F1} discuss massive-Type-IIA supergravity solutions that come from scaling limits of the D6-D8-NS5 and D0-F1-D8 systems.  
Appendix \ref{ss:Example} presents several examples of solutions to the M5-M5'-KKM equations, and links with several known solutions.

\section{M2-M5-M5' intersections}
\label{sec:GenRes}

 The M2-M5-M5'-system is, in a sense, the archetype of all the brane systems.  The configuration is laid out in Table~\ref{M2M5M5p}.   The supersymmetries can be defined in terms of the frames and $\Gamma$-matrices, and for the  M2 and M5 branes we take: 
\begin{equation}
 \Gamma^{012} \, \varepsilon  ~=~ - \varepsilon \,,   \qquad  \Gamma^{013456} \, \varepsilon  ~=~\varepsilon \,. 
 \label{projs1}
\end{equation}
Recalling that 
\begin{equation}
 \Gamma^{0123456789\,10}    ~=~ \oneone \,,  
 \label{prodgammas}
\end{equation}
one sees that \eqref{projs1} implies
\begin{equation}
 \Gamma^{01789\,10} \, \varepsilon  ~=~-\varepsilon \,,
 \label{projs2}
\end{equation}
and hence M5' branes do not break supersymmetry  any further.  There are thus eight supersymmetries and the brane system is \nBPS{4}.

\begin{table}[h!]
\centering
\renewcommand{\arraystretch}{1.5}
\setlength{\tabcolsep}{10pt}
\begin{tabular}{ |>{\centering\arraybackslash} p{1.5 cm}| | c | c | c | c | c | c | c | c | c | c | c |} 
 \hline
Brane & 0  & 1 & 2 & 3 & 4 & 5 & 6 & 7 & 8 & 9  & 10  \\ 
  \hline 
M2  & X & X& X & $\cdot$& $\cdot$ &  $\cdot$ &  $ \cdot$ &  $\cdot$ &  $\cdot$ &  $\cdot$ &  $\cdot$  \\ 
  \hline 
M5 & X & X  &  $\cdot$ & X & X & X & X &  $\cdot$ &  $\cdot$ &  $\cdot$ &  $\cdot$ \\ 
  \hline 
M5' & X & X &  $\cdot$ &  $\cdot$ &  $\cdot$ &  $\cdot$ &  $\cdot$  & X & X & X& X \\ 
 \hline
\end{tabular}
\caption{The M2-M5-M5' brane configuration: X denotes the wrapped directions and $\cdot$ denotes the directions in which the brane is pointlike. The directions $(x^3, x^4, x^5,x^6) \equiv \vec u$ and $(x^7, x^8, x^9,x^{10}) \equiv \vec v$.  The M-theory direction will be $x^6 =u_4$. }
 \label{M2M5M5p} 
\end{table}

In an operational sense, this supersymmetry analysis encapsulates the Hanany-Witten effect.  Given two species of brane, one can take the product of the  $\Gamma$-matrices in their projectors, and this can be used to make a projector for a new, third brane that is compatible with the supersymmetries of the original branes. Two of these branes are dual to a system of D-branes with 8 Neumann-Dirichlet directions, that give rise to an F1 string when when crossing each other.

This M-theory system is the archetype of what happens in all other brane systems, and will be related to them through smearing, compactifications, T-dualities and S-dualities. The existence of three sets of branes, the eight supersymmetries, the Hanany-Witten effect and the structure of the BPS equations that govern all solutions are preserved by the dualities and the compactification. The only thing that changes are the codimensions of the intersections and the cross-sections of the brane spikes, which can be related to different patterns of smearing or un-smearing some of the branes throughout the duality chain.

\subsection{The metric and supersymmetries}
\label{ss:metric}

Here we summarize and re-formulate some of the results in  \cite{Lunin:2007mj,Bena:2023rzm}. The standard form of the M2-M5-M5' eleven-dimensional metric is:
\begin{equation}
\begin{aligned}
ds_{11}^2 ~=~  e^{2  A_0}\, \bigg[ -dt^2 &~+~ dq^2 ~+~ e^{-3  A_0} \, (-\partial_z w )^{-\frac{1}{2}}\, d \vec u \cdot d \vec u  ~+~ e^{-3  A_0} \, (-\partial_z w )^{\frac{1}{2}}\, d \vec v \cdot d \vec v \,    \\
  &  ~+~  (-\partial_z w ) \, \Big( dz ~+~(\partial_z w )^{-1}\,  \big (\vec \nabla_{\vec u} \, w \big)  \cdot  d \vec u \Big)^2  \bigg]\,,
\end{aligned}
 \label{11metric}
\end{equation}
which is  conformally flat along $(t,q) \in \IR^{(1,1)}$,  $\vec u \in \IR^4$ and  $\vec v \in \IR^4$.  The metric involves a non-trivial fibration of the M2-direction, $z$, over the internal  $\IR^4$ of the  M5 brane, parametrized by coordinates, $\vec u$.  The functions, $A_0(\vec u, \vec v, z)$ and $w(\vec u, \vec v, z)$ will be defined below and, for obvious reasons, we require $\partial_z w <0$.

The set of frames used in the analysis of the supersymmetries is:
\begin{equation}
\begin{aligned}
e^0 ~=~  & e^{A_0}\, dt \,, \qquad e^1~=~  e^{A_0}\, dq \,,  \qquad e^2 ~=~   e^{A_0}\,  (-\partial_z w )^{\frac{1}{2}} \, \Big( dz ~+~(\partial_z w )^{-1}\,  \big (\vec \nabla_{\vec u} \, w \big)  \cdot  d \vec u \Big) \,, \\
e^{i+2}~=~  & e^{- \frac{1}{2} A_0} \, (-\partial_z w )^{-\frac{1}{4}}\,  du_i \,, \qquad e^{i+6} ~=~  e^{- \frac{1}{2} A_0} \, (-\partial_z w )^{\frac{1}{4}}\,  dv_i\,,   \qquad {i = 1,2,3,4}   \,.
\end{aligned}
 \label{11frames}
\end{equation}
The three-form vector potential is :
\begin{equation}
C^{(3)} ~=~   - e^0 \wedge e^1 \wedge e^2 ~+~ \frac{1}{3!}\, \epsilon_{ijk\ell} \,  \Big((\partial_z w )^{-1}\, (\partial_{u_\ell} w) \,  du^i \wedge du^j \wedge du^k ~-~ (\partial_{v_\ell} w)  \, dv^i \wedge dv^j \wedge dv^k  \Big)  \,,
 \label{C3gen}
\end{equation}
where $\epsilon_{ijk\ell}$ is the $\epsilon$-symbol on $\IR^4$. 

As discussed extensively in \cite{Lunin:2007mj,Bena:2023rzm}, despite appearances, there is complete democracy between the $\vec u$ and $\vec v$ directions.  Specifically, one can flip the fibration and the structure of $C^{(3)}$ by performing a Legendre transformation in which $w$ becomes a coordinate and $z$ becomes a non-trivial function of $(u,v,w)$. This change in perspective becomes very important in the discussion of spikes: the $z$ fibration over $u$ defines the M2-M5 spikes while  the $w$ fibration over $v$ defines the M2-M5' spikes.  In discussing the scaling of spikes we will regularly flip these perspectives.

Starting from the configuration above, the goal is to solve
\begin{equation}
\delta \psi_\mu ~\equiv~ \nabla_\mu \, \epsilon ~+~ \coeff{1}{288}\,
\Big({\Gamma_\mu}^{\nu \rho \lambda \sigma} ~-~ 8\, \delta_\mu^\nu  \, 
\Gamma^{\rho \lambda \sigma} \Big)\, F_{\nu \rho \lambda \sigma}~\epsilon ~=~ 0 \,,
\label{11dgravvar}
\end{equation}
subject to the foregoing projection conditions.  Often, solving this system guarantees a solution to the equations of motion. However, sometimes one must supplement these BPS equations with information coming from the equations of motion in order to obtain a complete solution.

\subsection{The master function}
\label{ss:master}

Denote the Laplacians on each $\IR^4$ via:
\begin{equation}
{\cal L}_{u} ~\equiv~  \nabla_{\vec u} \cdot \nabla_{\vec u} \,, \qquad {\cal L}_{v} ~\equiv~  \nabla_{\vec v} \cdot \nabla_{\vec v} \,,
 \label{Laps}
\end{equation}
and suppose that $G_0(\vec u, \vec v, z)$ is a solution to the ``master equation:''
\begin{equation}
 {\cal L}_{v} G_0 ~=~  ({\cal L}_{u} G_0)\,(\partial_z \partial_z G_0) ~-~ ( \nabla_{\vec u} \partial_z G_0)\cdot  (  \nabla_{\vec u} \partial_z G_0)\,.
 \label{master}
\end{equation}
One then finds that there are eight solutions to the BPS equations, \eqref{11dgravvar}, provided one determines $w$ and $A_0$ via:
\begin{equation}
w ~=~ \partial_z G_0  \,, \qquad  e^{-3  A_0} \, (-\partial_z w )^{\frac{1}{2}} ~=~ {\cal L}_{v}  G_0 \,.
 \label{solfns}
\end{equation}
One can also verify that these equations along with \eqref{master} imply:
\begin{equation}
  {\cal L}_{u}  G_0  ~=~   - e^{-3  A_0} \, (-\partial_z w )^{-\frac{1}{2}} ~+~ (\partial_z w )^{-1} \, (\nabla_{\vec u} \,w )\cdot  (\nabla_{\vec u} \, w ) \,.
 \label{reln1}
\end{equation}
One finds that the supersymmetry relations are solved if one takes (see Appendix A of \cite{Bena:2023rzm}):
\begin{equation}
\cL_v w   ~=~ \partial_z \Big[ (-\partial_z  w)^{\frac{1}{2}} \,e^{-3   A_0} \Big]\,, \qquad  \cL_u w   ~=~ \partial_z \Big[ -  (-\partial_z  w)^{-\frac{1}{2}} \,e^{-3   A_0}~+~  (\partial_z  w)^{-1} \,  (\nabla_{\vec u} \, w )^2 \Big]  \,.
 \label{susyeqns1}
\end{equation}
The equations of motion actually imply a slightly stronger condition.  One must require: 
\begin{equation}
\cL_u \Big[ (-\partial_z  w)^{\frac{1}{2}} \,e^{-3   A_0} \Big]   ~+~\cL_v \Big[    (-\partial_z  w)^{-\frac{1}{2}} \,e^{-3   A_0}~-~  (\partial_z  w)^{-1} \,  (\nabla_{\vec u} \, w )^2 \Big]  ~=~ 0\,.
 \label{susyeqns0}
\end{equation}
The $z$-derivative of this equation is a consequence of \eqref{susyeqns1}. The first equation in \eqref{susyeqns1} leads to the definition of $G_0$, while the second, together with \eqref{susyeqns0}, leads to \eqref{master}.  

Solving the master equation \eqref{master} can be impossibly hard.  In \cite{Lunin:2007mj} (Sections 4.5 and 5.1) it was argued, using perturbation theory, that once one has specified a  brane distribution through boundary conditions and sources, there is a unique solution to this equation. 

Experience with non-linear Monge-Amp\`ere-like equations reveals that if one can reduce the system to functions of two variables, then the equations usually simplify dramatically, and often become linear. Here, we will reduce to two variables, first by imposing spherical symmetry so that everything is a function of $u =|\vec u|$,  $v =|\vec v|$ and $z$, and then by imposing a scale invariance in a near-intersection limit.  We will show how this leads to a vastly simpler system of equations that often reduces to a linear system.  

Indeed, it was shown in  \cite{Bena:2023rzm,Bena:2024dre,Bena:2025hxt}, precisely how such a scale invariance can reduce the supersymmetry analysis above to a much simpler, linear system that describes the AdS$_3 \times S^3 \times S^3 \times \Sigma$ solutions of  \cite{Bachas:2013vza,Bena:2026vlv}.    We now generalize that reduction procedure in a manner that will extend it to other brane systems.

\subsection{Scaling behavior}
\label{ss:scaling}

We write the metric on the flat $\IR^4$'s in terms of some flat Cartesian coordinates on $\IR^{(3 - n_j)}$, with $0 \le n_j \le 3$:
\begin{equation}
 d\sigma_j ^2~=~   \sum_{a=1}^{ 3- n_j} \, \big(d \xi_{(j)}^a)^2   \,,
 \label{flatmets}
\end{equation}
and write the metrics on the complementary $\IR^{n_j +1}$ in terms of radial coordinates, $(u,v)$, and some $n_j$-dimensional spheres, $S^{n_j}_j$. Here $j=1,2$ labels the $\vec u$- and $\vec v$-spaces, respectively.

We will assume that solutions only depend on $(u,v,z)$ and we seek solutions in which these coordinates, as well as the function $w$, depend on a scale, $\mu$, and some Riemann-surface
coordinates, $(x,y)$, in the following manner:
\begin{equation}
u ~=~ \mu^{\alpha_1} \, h_1(x,y) \,, \qquad v ~=~ \mu^{\alpha_2} \, h_2(x,y) \,, \qquad z ~=~ \mu^{\alpha_3} \, h_3(x,y) \,, \qquad w ~=~ \mu^{\alpha_4} \, h_4(x,y)   \,.
 \label{coordscales}
\end{equation}
We also require the other metric function to decompose as:
\begin{equation}
e^{2  A_0}~=~  \mu^{\frac{8}{3}(\delta_0 +1)} \, e^{\frac{8}{3}P_0(x,y)} \,,
 \label{metfnA0}
\end{equation}
and it is convenient to define:
\begin{equation}
e^\Phi ~=~  (-\partial_z w )^{-\frac{1}{2}}~=~ \mu^{\frac{1}{2}(\alpha_3 - \alpha_4) } \,e^{\phi(x,y)}    \,,
 \label{phidefn}
\end{equation}
where $\phi(x,y)$ is scale invariant.

The metric \eqref{11metric} thus takes the form:
\begin{equation}
\begin{aligned}
ds_{11}^2 ~=~  &  \mu^{\frac{2}{3}(4\,\delta_0 +1)} \, e^{\frac{8}{3}P_0(x,y)}  \, \bigg[ \mu^2 \,\big( -dt^2 ~+~ dq^2 \big) ~+~\mu^2 \, e^{-2\,\Phi}  \, \, \Big( dz ~+~(\partial_z w )^{-1}   \big (\partial_u w \big)  d u \Big)^2  \bigg] \\ 
  &+~ \mu^{-\frac{4}{3}(\delta_0 +1)} \, e^{-\frac{4}{3}P_0(x,y)}  \,  \, \bigg[ e^\Phi \, \big( du^2+  u^2 d \Omega_1^2 + d\sigma_1^2  \big) ~+~ e^{-\Phi}  \, \big( dv^2+  v^2 d \Omega_2^2 + d\sigma_2^2  \big) \,\bigg] \,.   
\end{aligned}
 \label{11metric-a}
\end{equation}

The goal is to make the entire metric scale invariant under 
$\mu   \to  \lambda \,\mu$, which  means that the Cartesian coordinates must scale as:
\begin{equation}
(t,q) ~\to~  \lambda^{-1} (t,q)   \,, \qquad  \xi_{(1)}^a ~\to~   \lambda^{\alpha_1} \,\xi_{(1)}^a\,, \qquad  \xi_{(2)}^a ~\to~  \lambda^{\alpha_2} \,\xi_{(2)}^a   \,,
 \label{scaling1}
\end{equation}
In particular, we require the five-dimensional metric defined by $dt$, $dq$, $du$, $dv$ and $dz$ to map onto  a conformal  AdS$_3$ metric times the metric on a Riemann surface spanned by $(x,y)$: 
\begin{equation}
\begin{aligned}
ds^2_{11} ~=~  &  \mu^{\frac{2}{3}(4\,\delta_0 +1)} \, e^{\frac{8}{3}P_0(x,y)}  \, \bigg[\bigg(\frac{d\mu}{\mu}\bigg)^2~+~  \mu^2 \,\big( -dt^2 ~+~ dq^2 \big) ~+~e^{2 P_1(x,y)}  \, \big(dx^2 + dy^2 \big)  \bigg]\\ 
  & ~+~ \mu^{-\frac{4}{3}(\delta_0 +1)} \, e^{-\frac{4}{3}P_0(x,y)}  \,  \, \bigg[ e^\Phi \, \big( u^2 d \Omega_1^2 + d\sigma_1^2  \big) ~+~ e^{-\Phi}  \, \big(  v^2 d \Omega_2^2 + d\sigma_2^2  \big) \,\bigg]  \,,
\end{aligned}
 \label{scal11metric1}
\end{equation}
where $P_1(x,y)$ is to be determined.  

The scaling of the Riemann surface metric is set by the scale invariance of 
\begin{equation}
\begin{aligned}
ds^2_{3}&~=~ \bigg(\frac{d\mu}{\mu}\bigg)^2~+~ e^{2 P_1(x,y)}  \, \big(dx^2 + dy^2 \big) \\
&~=~  \mu^{-2(2\,\delta_0 +1)} \, e^{-4\,P_0}  \,   \bigg[ e^\Phi \,d u^2 ~+~ e^{-\Phi}  \,  dv^2  \bigg]~+~\mu^2 \, e^{-2\,\Phi}  \,\Big( dz ~+~(\partial_z w )^{-1}  \big (\partial_u w \big)  d u \Big)^2  
\end{aligned}
 \label{3metric1}
\end{equation}
It is convenient to introduce the scale-invariant fibration function:
\begin{equation}
b(x,y) ~\equiv~    \mu^{\alpha_1 - \alpha_3 } \, \frac{\partial_u w }{\partial_z w }\,
 \label{bdefn}
\end{equation}
and write \eqref{3metric1} in manifestly scale invariant form:
\begin{equation}
\begin{aligned}
& \bigg(\frac{d\mu}{\mu}\bigg)^2~+~ e^{2 P_1(x,y)}  \, \big(dx^2 + dy^2 \big) \\
&~=~  e^{-4\,P_0}  \,   \bigg[ e^\phi \, \mu^{- 2 \alpha_1} \,d u^2 ~+~ e^{-\phi}  \,  \mu^{- 2 \alpha_2} \,dv^2  \bigg]~+~ e^{-2\,\phi}  \,\Big( \mu^{-  \alpha_3} \, dz ~+~ b(x,y)\,\mu^{-\alpha_1} \, d u \Big)^2  \,
\end{aligned}
 \label{3metric2}
\end{equation}
This equality requires that  the exponents be related via:
\begin{equation}
\delta_0 ~=~  \frac{1}{4}\,(\alpha_1 + \alpha_2 -2)   \,, \qquad \alpha_3 ~=~  \alpha_2 - \alpha_1  -1 \,, \qquad  \alpha_4 ~=~  \alpha_1 - \alpha_2  -1\,.
 \label{exponents}
\end{equation}
 One therefore finds:
\begin{equation}
e^\Phi ~=~  (-\partial_z w )^{-\frac{1}{2}}~=~ \mu^{-(\alpha_1 - \alpha_2) } \,e^{\phi(x,y)}    \,,
 \label{phiscaling}
\end{equation}
and that the eleven-dimensional metric \eqref{scal11metric1} may be written 
\begin{equation}
\begin{aligned}
ds^2_{11} ~=~&    \mu^{\frac{2}{3}(\alpha_1 + \alpha_2 -1)} \, \bigg\{ \, e^{\frac{8}{3}P_0(x,y)}  \, \bigg[\bigg(\frac{d\mu}{\mu}\bigg)^2~+~  \mu^2 \,\big( -dt^2 ~+~ dq^2 \big) ~+~e^{2 P_1(x,y)}  \, \big(dx^2 + dy^2 \big)  \bigg]\\ 
  & \qquad \qquad \qquad +   e^{-\frac{4}{3}P_0(x,y)}  \ \bigg[\mu^{-2 \alpha_1}  e^\phi \, \big( u^2 d \Omega_1^2 + d\sigma_1^2  \big) + \mu^{-2 \alpha_2}   e^{-\phi}  \, \big(  v^2 d \Omega_2^2 + d\sigma_2^2  \big) \,\bigg]  \bigg\}\,.
\end{aligned}
 \label{scal11metric2}
\end{equation}
Scale invariance of the eleven-dimensional metric is then guaranteed if  
\begin{equation}
\alpha_2 ~=~ 1~-~ \alpha_1  \,.
 \label{scal0}
\end{equation}

Note that condition \eqref{scal0} is needed only for the eleven-dimensional metric itself. In the ten-dimensional duality frames of Sections~\ref{sec:Tduals} and \ref{sec:AdS2branes} the metric differs from \eqref{scal11metric2} by powers of $e^{A_0}$ and $(-\partial_z w)$, which carry their own scaling weights, so scale invariance imposes a different linear condition on $\alpha_1$ and $\alpha_2$. Since the analysis of Sections~\ref{ss:metmapping} and \ref{ss:completesol} does not use \eqref{scal0}, we keep $\alpha_1$ and $\alpha_2$ independent, and non-zero, in what follows.

The first, and most non-trivial, question is whether there is a change of variables of the form \eqref{coordscales} that can map a metric of the form given by the right-hand side of \eqref{3metric2} onto the form specified by the left-hand side given that $\phi$ and $b$ are determined by \eqref{phidefn} and \eqref{bdefn}.

\subsection{Mapping the three-dimensional metric}
\label{ss:metmapping}

 The algorithm we adopt is to use the coordinates $(u,v,z)$ as specified in (\ref{coordscales}) to write the derivatives $\partial_u, \partial_v$ and $\partial_z$ in terms of $\partial_x, \partial_y$ and $\partial_\mu$, and the functions $h_1, h_2$ and $h_3$.  We then evaluate $\phi$ and $b$ in terms of all the $h_j$, $j=1,\dots,4$, using (\ref{coordscales}), (\ref{phidefn}) and (\ref{bdefn}). Equating the six independent metric coefficients determines  $P_0$ and $P_1$ in terms of the $h_j$ and their first derivatives, and gives rise to four (non-linear) equations that interrelate  the $h_j$ and their first derivatives.  There are thus, in principle, exactly the number of equations needed to determine all the functions, and the $h_j$ in particular.
 
 One expects these expressions to be impossibly complicated, but there is something  of a miracle created by using the explicit expressions for $\phi$ and $b$. The polynomial equations for $h_j$, $\partial_x h_j$ and $\partial_y h_j$ factorize into simple equations that are linear in $\partial_x h_j$ and $\partial_y h_j$.  One is then led to four possible branches of solutions; however three of the branches collapse to degenerate metrics, and only one branch survives. Remarkably, this branch is completely viable, and generates rich families of non-trivial metrics for all values of $\alpha_1$ and $\alpha_2$.

By following this procedure we find that if the $h_j$ satisfy a first-order system, one  can solve for $P_0$ and $P_1$ and achieve the mapping in (\ref{3metric2}). 
Defining the scale invariant  functions
\begin{equation}
\hat h_3  ~\equiv~  u^{-\frac{\alpha_3}{\alpha_1}}\, z  ~=~ h_1^{-\frac{\alpha_3}{\alpha_1}} \, h_3     ~=~ h_1^{\frac{1+ \alpha_1 - \alpha_2}{\alpha_1}} \, h_3        \,, \qquad
\hat h_4   ~\equiv~  v^{-\frac{\alpha_4}{\alpha_2}}\, w ~=~ h_2^{-\frac{\alpha_4}{\alpha_2}} \, h_4     ~=~ h_2^{\frac{1- \alpha_1 + \alpha_2}{\alpha_2}} \, h_4     \,,
 \label{hhatdefn}
\end{equation}
the first-order system can be written as
\begin{equation}
\begin{aligned}
\alpha_1 \, \partial_x  \hat h_3  ~=~ & h_1^{\frac{1- \alpha_2}{\alpha_1}} \,    \partial_y  h_2  \,, \qquad  \alpha_1 \, \partial_y  \hat h_3  ~=~ - h_1^{\frac{1- \alpha_2}{\alpha_1}}  \,    \partial_x  h_2  \,,   \\
\alpha_2 \, \partial_x  \hat h_4  ~=~ & h_2^{\frac{1- \alpha_1}{\alpha_2}} \,    \partial_y  h_1  \,, \qquad  \alpha_2 \, \partial_y  \hat h_4  ~=~ - h_2^{\frac{1- \alpha_1}{\alpha_2}}  \,    \partial_x  h_1  \,.
\end{aligned}
 \label{firstorder1}
\end{equation}
Cross-elimination leads to the second-order equations:
\begin{equation}
 \partial_x \bigg( h_2^{\frac{1- \alpha_1}{\alpha_2}}  \,    \partial_x  h_1\bigg)  ~+~  \partial_y \bigg( h_2^{\frac{1- \alpha_1}{\alpha_2}} \,    \partial_y  h_1 \bigg) ~=~ 0 \,,   \qquad 
 \partial_x \bigg( h_1^{\frac{1- \alpha_2}{\alpha_1}}  \,    \partial_x  h_2\bigg)  ~+~  \partial_y \bigg( h_1^{\frac{1- \alpha_2}{\alpha_1}} \,    \partial_y  h_2 \bigg) ~=~ 0  \,,
 \label{secondorder1a}
\end{equation}
or
\begin{equation}
\begin{aligned}
( \partial_x^2    ~+~&   \partial_y^2)\,  h_1 ~+~ \frac{1- \alpha_1}{\alpha_2} \, \frac{ \big(\partial_x  h_1 \,  \partial_x  h_2  + \partial_y h_1 \,  \partial_y  h_2\big)}{h_2}   ~=~ 0 \,,   \\ 
(\partial_x^2  ~+~ &  \partial_y^2 ) \, h_2 ~+~ \frac{1- \alpha_2}{\alpha_1} \, \frac{ \big(\partial_x  h_1 \,  \partial_x  h_2  + \partial_y h_1 \,  \partial_y  h_2\big)}{h_1}   ~=~ 0  \,.
 \end{aligned}
 \label{secondorder1b}
\end{equation}
In general, this is a non-linear system, but for certain values of $\alpha_1$ and $\alpha_2$ it can be recast as a linear system.  These are:

\bigskip
\noindent\underline{$\alpha_1 =1$  or $\alpha_2 =1$}
\bigskip

Assume without loss of generality, $\alpha_2 =1$.  Then the equations tells us that $h_2$ is harmonic, and there are elementary solutions.  Given $h_2$, the equation for $h_1$ is linear.

\bigskip
\noindent\underline{$\alpha_2 =1 - \alpha_1$ or $\alpha_2 = - \alpha_1$}
\bigskip

If either of these conditions is satisfied, then it is elementary to show that 
\begin{equation}
( \partial_x^2    ~+~   \partial_y^2)\,  (h_1 \,h_2 )    ~=~ 0  \, ,
\label{secondorder2a}
\end{equation}
and, if $\alpha_2 =1 - \alpha_1$, then the second  equation can be reduced to:
\begin{equation}
 \partial_x \bigg( (h_1 h_2)  \,  \partial_x \bigg(  \log \frac{h_1}{h_2} \bigg) \bigg) ~+~ \partial_y \bigg( (h_1 h_2)  \,  \partial_y  \bigg( \log \frac{h_1}{h_2} \bigg)\bigg)     ~=~ 0  \,.
 \label{secondorder2b}
\end{equation}
This is the  M2-M5-M5' solution.

If $\alpha_2 = - \alpha_1$ then we have:
\begin{equation}
\begin{aligned}
( \partial_x^2    ~+~&   \partial_y^2)\,  h_1 ~+~\bigg(1- \frac{1}{\alpha_1} \bigg)\, \frac{ \big(\partial_x  h_1 \,  \partial_x  h_2  + \partial_y h_1 \,  \partial_y  h_2\big)}{h_2}   ~=~ 0 \,,   \\ 
(\partial_x^2  ~+~ &  \partial_y^2 ) \, h_2 ~+~\bigg(1+ \frac{1}{\alpha_1} \bigg)\, \, \frac{ \big(\partial_x  h_1 \,  \partial_x  h_2  + \partial_y h_1 \,  \partial_y  h_2\big)}{h_1}   ~=~ 0  \,.
 \end{aligned}
 \label{secondorder1c}
\end{equation}

One can then show that this (or, more directly,  (\ref{secondorder1a})) implies:
\begin{equation}
 \partial_x \bigg( (h_1 h_2)^{1- \frac{1}{\alpha_1} }  \,  \partial_x \Big( h_1^\frac{1}{\alpha_1}  \Big)  \bigg)    ~+~ \partial_y \bigg( (h_1 h_2)^{1- \frac{1}{\alpha_1} }  \  \,  \partial_y   \Big( h_1^\frac{1}{\alpha_1}  \Big) \bigg)     ~=~ 0  \,, \label{secondorder2c}
\end{equation}
and
\begin{equation}
\partial_x \bigg( (h_1 h_2)^{1+ \frac{1}{\alpha_1} }  \,  \partial_x \bigg( h_2^{-\frac{1}{\alpha_1} } \bigg) \bigg)    ~+~ \partial_y \bigg( (h_1 h_2)^{1+ \frac{1}{\alpha_1} }  \  \,  \partial_y   \bigg( h_2^{-\frac{1}{\alpha_1} } \bigg) \bigg)     ~=~ 0  \,. \label{secondorder2d}
\end{equation}
Since $h_1 h_2$ is known from (\ref{secondorder2a}), we have a linear system.

\subsection{Completing the solution}
\label{ss:completesol}

If we have a solution that satisfies the first-order system (\ref{firstorder1}), then we have shown that the general form of the metric (\ref{11metric}) can be mapped onto the ``scaling AdS" form of the metric (\ref{scal11metric2}).  However, we must still check that we do indeed have a solution to the BPS equations (\ref{susyeqns1}).

As we remarked earlier, we can determine $P_0$ and $P_1$, and we find:
\begin{equation}
\begin{aligned}
 e^{4\,P_0+ \phi}   ~=~  & \alpha_2^2 \, h_2^2 ~-~ \frac{\alpha_1\alpha_2 \, h_1\, h_2 \, \big(  (\partial_x h_2)^2  +  (\partial_y h_2)^2   \big)}{ \big(  (\partial_x h_1) \,  (\partial_x h_2)   +  (\partial_y h_1) \,  (\partial_y h_2)   \big)} \,,   \\ 
 e^{2\,P_1}   ~=~ & \frac{\big(  (\partial_x h_1) \,  (\partial_y h_3)  -  (\partial_y h_1) \,  (\partial_x h_3)   \big) }{ \alpha_2 \, h_2}   \,,
 \end{aligned}
 \label{P0P1sol}
\end{equation}
where one should recall that (\ref{phidefn}) and (\ref{exponents}) imply:
\begin{equation}
 e^{\phi(x,y)}  ~=~   \mu^{(\alpha_1 - \alpha_2) }  (-\partial_z w )^{-\frac{1}{2}}  \,.
 \label{phidefn2}
\end{equation}
It follows that:
\begin{equation}
e^{-4 \,P_0 - \phi} ~ =~  \mu^{2\,( \alpha_2 +1) } \, e^{-3 A_0}\,  (-\partial_z w )^{\frac{1}{2}} \,.
 \label{metfnA0-2}
\end{equation}

We can thus read off the metric function $e^{3 A_0}$ in terms of the $h_j$, while $\partial_u w$ and $\partial_z w$ can be determined directly from (\ref{coordscales}).  One then finds that the supersymmetry conditions (\ref{susyeqns1}), as well as the additional condition \eqref{susyeqns0}, are indeed satisfied provided that one takes: 
\begin{equation}
{\cal L}_{u} F ~=~  \frac{1}{u^{\beta_1}}  \, \frac{\partial}{\partial u} \bigg( \, u^{\beta_1} \, \frac{\partial F}{\partial u} \,\bigg) \,,  \qquad {\cal L}_{v} F ~=~  \frac{1}{v^{\beta_2}}  \, \frac{\partial}{\partial v} \bigg( \, v^{\beta_2} \, \frac{\partial F}{\partial v} \,\bigg) \,,
 \label{Laps2}
\end{equation}
where
\begin{equation}
\beta_1 ~=~   2 + \frac{(1- \alpha_2)}{\alpha_1} ~=~1 ~-~  \frac{\alpha_3}{\alpha_1} \,,  \qquad \beta_2 ~=~ 2 + \frac{(1- \alpha_1)}{\alpha_2} ~=~1 ~-~  \frac{\alpha_4}{\alpha_2} \,.
 \label{betares}
\end{equation}
Thus the parameters $\alpha_1$ and $\alpha_2$ must also set the dimensionality of the Laplacians:
\begin{equation}
\alpha_1  ~=~  \frac{( \beta_2 - 3 )}{(\beta_1 - 2)\,(\beta_2 - 2)-1}   \,,  \qquad \alpha_2  ~=~  \frac{( \beta_1 - 3 )}{(\beta_1 - 2)\,(\beta_2 - 2)-1}  \,.
 \label{betainv}
\end{equation}
and if $\alpha_2 = (1-\alpha_1)$ then $\beta_1 =\beta_2 =3$.  This is the M2-M5-M5's solution.

It is also rather revealing to compare the exponents, $\beta_1$ and  $\beta_2$,  to the powers in the scale free coordinates in (\ref{hhatdefn}).  This matches the expectation that constant values of the scale-free coordinates correspond to solutions with harmonic behavior in the $u$ and $v$ directions, which are sourced by brane spikes.

We have thus shown that the BPS conditions, and hence the master equation, collapse to the system of equations defined by \eqref{hhatdefn}--\eqref{secondorder1b} with the proviso that the $\beta_j$ defined by  \eqref{betares} correctly match the dimensionalities of the relevant Laplacians, ${\cal L}_u$ and ${\cal L}_v$.

\section{A taxonomy of spikes - part I}
\label{sec:Tduals}

Our purpose here is to classify a range of spikes created by brane intersections by assuming that  the M2-M5-M5' solution of Section \ref{sec:GenRes} is  independent of one of the $u$-directions, and compactifying to IIA supergravity.  We then investigate all possible T-dualities in the $q$ and $\vec v$ directions. If the configuration is in (massless) IIA supergravity,  we can also uplift it to M-theory. Despite the compactification to ten dimensions and the T-dualities,  we will seek  solutions that depend radially  on the complete set of available $u$ and $v$ directions.  That is, we take:
\begin{equation}
u ~=~ \bigg( \sum_{i=1}^{m_1}  \, u_i^2\,\bigg)^{\frac{1}{2}}\,, \qquad v ~=~ \bigg( \sum_{i=1}^{m_2} \, v_i^2\,\bigg)^{\frac{1}{2}}  \,,
 \label{v-def}
\end{equation}
where $m_1$ and $m_2$ count the directions entering the respective radial coordinates in each duality frame. For $m_2= 0$ there is no residual $v$-coordinate. We then seek scaling solutions created by spikes, and this leads to several families of solutions based on AdS$_p \times S^{6-p} \times S^2   \times \Sigma$ in 10 dimensions and AdS$_3 \times S^{3} \times S^3   \times \Sigma$ in M theory.   The degenerate $v$-independent ($m_2= 0$)  solution comes from  T-dualizing on all four $v$-directions and, as we will see,  this yields a D6-D8-NS5 solution in massive Type-IIA supergravity.

One could have simplified this process by starting with the solution sourced by M2-M5-M5' branes smeared along the M2 direction orthogonal to the M5 and M5' branes, obtained in \cite{Boonstra:1998yu, deBoer:1999gea}, which has a near-horizon AdS$_3 \times S^{3} \times S^3   \times S^1 \times \IR^1$ limit. Different chains of dualities acting on these solutions and on these smeared brane systems can give solutions with AdS and sphere factors akin to those we discuss, but with the Riemann-surface replaced by $S^1 \times \IR^1$ 

\cite{Boonstra:1998yu,deBoer:1999gea,Wulff:2017zbl,Lozano:2015bra,Dibitetto:2019nyz,Lozano:2021rmk, Conti:2024rwd, Conti:2024rqy, Lozano:2024idt}.  The crucial difference with our solution is that the smearing of the branes along the M2-M5 spike direction, $z$ (which in Hanany-Witten language is the brane-creation direction), erases all the details of the intersections  and all the spike structure.

Our purpose here is exactly the opposite: we want to {\em reveal} the intersection structure and so we will not smear branes along directions in which they are spiking, or pulling on one another, or creating branes by  Hanany-Witten moves. Hence we are going to allow smearing and T-duality only along the directions $\xi_{(j)}^a$ introduced in Section \ref{ss:scaling}, as well as T-duality along $q$, but retain all the details of the spiking in the residual $(u,v,z)$ directions. Hence, our smearing is simply a technical tool to allow us to write solutions corresponding to spiking branes in various ten-dimensional duality frames. The M5$'$ and D3$'$ branes in Tables~\ref{M5KKMM5p} and~\ref{tab:D3D3KKM} remain smeared along $u_4$ and $\psi$, respectively

The starting point in this section is to assume that the solution is independent of $u_4$ and compactify it to Type-IIA supergravity. Reducing the general eleven-dimensional metric \eqref{11metric} along $u_4$ in the usual manner
\begin{equation}
ds_{11}^2 ~=~ e^{4\,\Phi/3}\,  du_4^2 ~+~  e^{-2\,\Phi/3}\,  ds_{\text {IIA,S}}^2  \,,
 \label{dim-red-metr}
\end{equation}
gives the Type-IIA string-frame metric
\begin{equation}
\begin{aligned}
    ds_{\text {IIA,S}}^2 ~=~ & e^{\frac{3}{2} A_0}\,  (-\partial_z w )^{-\frac{1}{4}} \,  \Big[ -dt^2 +  dq^2  + (-\partial_z w ) \, \big( dz + (\partial_z w )^{-1}\,  \big (\partial_u w \big)\,  d u \big)^2 \Big]  \\
& + ~  e^{-\frac{3}{2} A_0}\,  \,\Big[   (-\partial_z w )^{-\frac{3}{4}}\, \big( d u^2  +  u^2  d\Omega_2^2 \big) + (-\partial_z w )^{\frac{1}{4}}\,  \big( d v_1^2  +  d v_2^2 +d v_3^2  +  d v_4^2) \big)\Big] \,,\label{IIAstring-met1a}
\end{aligned}
\end{equation}
 with the dilaton:
\begin{equation}
\begin{aligned}
e^{\Phi } ~=~    e^{-\frac{3}{4} A_0}\,  (-\partial_z w )^{-\frac{3}{8}} ~=~   \mu^{-\frac{1}{2}(2\alpha_1 -\alpha_2 +1)} \, e^{-P_0 + \frac{3}{4} \phi(x,y)}   \,.
\end{aligned}
 \label{IIAdil3}
\end{equation}
Substituting the scaling ansatz, or equivalently reducing the scaling form \eqref{scal11metric2} gives
\begin{equation}
\begin{aligned}  ds^2_{\text{IIA,S}}=&\mu^{(\alpha_2 -1)} \, \bigg\{ e^{\frac{1}{2}(4 P_0 + \phi)} \,   \bigg[\bigg(\frac{d\mu}{\mu}\bigg)^2~+~  \mu^2 \,\big( -dt^2 ~+~ dq^2 \big) ~+~e^{2 P_1(x,y)}  \, \big(dx^2 + dy^2 \big)  \bigg] \\
& \qquad \qquad+ ~    e^{-\frac{1}{2}(4P_0-\phi)} \,\Big[  \mu^{-2 \alpha_1 } \,e^{\phi} \,  u^2  d\Omega_1^2 +   \mu^{-2 \alpha_2 }  \,e^{-\phi} \,  \big(     v^2\,d\Omega_2^2 +  d\sigma_2 ^2  \big)\Big]\bigg\} \,.
 \label{IIAstring-met1b}
\end{aligned}
\end{equation}

The Einstein metric then scales as:
\begin{equation}
  ds_{\text {IIA,E}}^2  ~=~ e^{-\Phi/2} \, ds_{\text {IIA,S}}^2 ~\sim~ \mu^{\frac{1}{4}(2\alpha_1 + 3 \alpha_2 -3 )} \,.
\end{equation}

We will call this solution the {\em Type-IIA fundamental solution}, and we will use it to derive all the other 10-dimensional intersecting-brane metrics whose scaling limits give rise to AdS$_p \times S^{6-p} \times S^2   \times \Sigma$ solutions.

One should note that, in the string metric (\ref{IIAstring-met1a}), the metric coefficient of the Poincar\'e sections, $(t,q)$, is the inverse of the metric coefficient of the $v$-directions. Hence, if one assumes the solution to be independent of $n$ of these $v$-directions and T-dualizes along them, the resulting metric will have an overall warped $\IR^{1,n+1}$ factor, and will have the corresponding Lorentz invariance.

In this section we will simply enumerate   all these T-dual metrics, seeking out the scale invariant, ``near-intersection'' limits. As we have shown, the system has two independent scaling parameters, $\alpha_1$ and $\alpha_2$, and we will see that one linear combination is fixed by imposing scale invariance, while the remaining parameter controls the scaling of the dilaton in ten dimensions.  This parameter is most naturally fixed by requiring that the Laplacians (\ref{Laps2}) have the correct form for the flat directions along the branes, that is, the $\beta_j$'s (\ref{betares}) take the appropriate value for the brane system.  As we will see, making this choice usually results in a scale-free dilaton.

\subsection{AdS$_3 \times S^3 \times S^3 \times \Sigma $ in M theory: M2-M5-M5'}
\label{ss:Tdual0} 

We include this example for completeness. We take a step back and do not smear on the $u_4$ direction, but simply start from the original metric  (\ref{scal11metric2}) with the constraint
\begin{equation}
\alpha_2 ~=~ 1~-~ \alpha_1  \,.
 \label{scal0a}
\end{equation}
As we noted earlier this implies
\begin{equation}
( \partial_x^2    ~+~   \partial_y^2)\,  (h_1 \,h_2 )    ~=~ 0  \,,
\label{secondorder0a}
\end{equation}
with
\begin{equation}
 \partial_x \bigg( (h_1 h_2)  \,  \partial_x \bigg(  \log \frac{h_1}{h_2} \bigg) \bigg) ~+~ \partial_y \bigg( (h_1 h_2)  \,  \partial_y  \bigg( \log \frac{h_1}{h_2} \bigg)\bigg)     ~=~ 0  \,,\label{secondorder0b}
\end{equation}
and 
\begin{equation}
{\cal L}_{u} F ~=~  \frac{1}{u^{3}}  \, \frac{\partial}{\partial u} \bigg( \, u^{3} \, \frac{\partial F}{\partial u} \,\bigg) \,,  \qquad {\cal L}_{v} F ~=~  \frac{1}{v^{3}}  \, \frac{\partial}{\partial v} \bigg( \, v^{3} \, \frac{\partial F}{\partial v} \,\bigg) \,,
 \label{Laps0}
\end{equation}
which is consistent with the $\IR^4\times \IR^4$ factors in (\ref{11metric-a}).

This is the family of solutions investigated in 
\cite{Bena:2023rzm,Bena:2024dre,Bachas:2013vza,Lunin:2007ab,DHoker:2008lup,DHoker:2008rje,DHoker:2008wvd,DHoker:2009lky,Conti:2024rqy, DHoker:2009wlx,Bobev:2013yra,Dulac:2026hry}. The spikes have $\alpha_3=-2 \alpha_1$, so they correspond to M2-M5 spikes with $z\sim 1/u^2$.

\subsection{A mystery: The scaling limit of the D2-D4-NS5 system}
\label{ss:Tdual1.5}

By taking the M-theory circle, $u_4$, along the M5 branes and transverse to the M2 and M5' branes, the M2-M5-M5$'$ system can be reduced to the D2-D4-NS5 system in type IIA String Theory,  and it is natural to ask whether this also has a scaling limit. The branes once again share a $(1+1)$-dimensional common world-volume, and the D2 branes stretched between NS5 branes host a $(1+1)$-dimensional $\mathcal{N}=(4,4)$ gauge theory. Adding D4 branes corresponds to adding fundamental hypermultiplets (flavors) to this theory. 

When the number of flavors is large enough, the D2 branes can break on the D4 branes, and the theory has a Higgs branch, parameterized by the positions of the D2-brane segments stretched between two D4 branes away from the NS5 branes. These segments move along the three directions of the D4 branes that are transverse to the D2 branes, and the Wilson line of the gauge field along each segment provides a fourth coordinate. When uplifted to M theory, this Wilson line corresponds to the position of the M2 brane along the M-theory circle. In the absence of Fayet-Iliopoulos parameters the Higgs branch is a non-compact hyper-K\"ahler cone. 

In two dimensions {infrared fluctuations prevent the classical scalar moduli from labeling a continuous family of quantum vacua \cite{Coleman:1973ci}. The sigma model on the Higgs branch can nevertheless flow to an $\mathcal{N}=(4,4)$ SCFT distinct from that of the Coulomb branch \cite{Witten:1997yu,Diaconescu:1997gu,Aharony:1999dw}. When the gauge group is completely broken at a generic point of the Higgs branch, the central charge of the Higgs-branch CFT}, $c=6\,(n_H-n_V)$, is six times the quaternionic dimension of the Higgs branch \cite{Witten:1997yu}. Moreover, much as in \cite{Bena:2026vlv}, we expect each set of ordered D4 and NS5 linking numbers for which the system has a conformal infrared to give rise to a different IR CFT.

This plethora of 8-supercharge IR CFTs would be natural candidates for the duals of Type IIA AdS$_3 \times S^3 \times S^2 \times \Sigma$ solutions, in which $S^3$ is the sphere in the four directions along the NS5 branes and transverse to the D2 and D4 branes, and $S^2$ is the sphere in the three directions along the D4 branes and transverse to the D2 and NS5 branes. However, supergravity seems to abhor a scaling limit of the D2-D4-NS5 system that produces such a solution with both spheres realizing R-symmetries. Indeed, from (\ref{IIAdil3}) and (\ref{IIAstring-met1b}), such a scaling limit requires:
\begin{equation}
\alpha_1 ~=~  0  \,, \qquad  \alpha_2 ~=~  1   \,,
 \label{degenalpha}
\end{equation}
which, as we will describe in Appendix \ref{sec:GammaToZero}, is a degenerate limit. At finite $u$, the $S^2$ can survive as the angular sphere of the remaining $\IR^3$ after reduction along $u_4$. Decompactification of the corresponding M-theory $S^3$ requires taking $u\sim 1/\alpha_1$ as $\alpha_1\to 0$. In either limit one of the two $SU(2)$ factors of each $D(2,1;\gamma)$ drops out of the anticommutators of the supercharges, and the superconformal algebra becomes the small $\mathcal{N}=(4,4)$ algebra, with only the $S^3$ in the $\vec v$ directions realizing the R-symmetry \cite{Conti:2024rqy}.

It appears quite likely that supergravity is right, and the resulting IR CFTs of the D2-D4-NS5 system do not have the right properties to be described by AdS$_3 \times S^3 \times S^2 \times \Sigma$ solutions in which both spheres realize R-symmetries. Indeed, the superconformal algebra of these CFTs is the small $\mathcal{N}=(4,4)$ algebra. The R-symmetry of the Higgs-branch CFT is the $SO(4)$ that rotates the scalars of the vector multiplets (corresponding to rotations along the  $S^3$ inside the NS5 worldvolume), and acts trivially on the Higgs branch \cite{Witten:1997yu}. The $SU(2)$ that rotates the scalars of the hypermultiplets (corresponding to rotations along the $S^2$ inside the D4 worldvolume) acts on the coordinates of the Higgs branch; since a symmetry that rotates the scalar fields parameterizing the Higgs branch cannot be separated into left- and right-moving currents \cite{Witten:1997yu}, it cannot be an R-symmetry of the infrared CFT, and it acts on the supercharges only as an outer automorphism. Moreover, the Higgs branch of these theories is non-compact,  and hence the corresponding IR CFTs have a continuous spectrum,  which can also contain a continuum of ``throat'' states localized  near the singularities of the Higgs branch \cite{Aharony:1999dw}.  Such a continuum cannot be accounted for by the Kaluza-Klein  spectrum of a smooth compact internal space with a regular  warp factor.

In a gravity dual of such a CFT only the $S^3$ in the $\vec v$ directions can be an R-symmetry sphere. The second three-sphere in M-theory can either decompactify to $\IR^3$ or survive as the angular sphere of $\IR^4$. These two possibilities are realized in the two classes of AdS$_3$ solutions of eleven-dimensional supergravity with small $\mathcal{N}=(4,4)$ supersymmetry \cite{Conti:2024rqy}. In the latter class, one can relax the spherical symmetry in $\IR^4$ and impose instead translation invariance along $u_4$ and spherical symmetry in the remaining three $u$-directions. Upon reduction, the $S^2$ then appears as the angular sphere of $\IR^3$. We will see in Appendix~\ref{sec:GammaToZero} how a generalization of our scaling limits gives rise to both classes of solutions.

\subsection{AdS$_2 \times S^4 \times S^2 \times \Sigma $ in IIB supergravity: D1-D3-NS5}
\label{ss:Tdual1} 

One can T-dualize the fundamental solution (\ref{IIAstring-met1a}),   along the common brane direction, $q$.  The brane configuration is given in Table~\ref{D1D3NS5} and, in the Einstein frame, the IIB dilaton and metric  are:
\begin{equation}
e^{\Phi } ~=~    e^{-\frac{3}{2} A_0}\,  (-\partial_z w )^{-\frac{1}{4}}   \,, 
 \label{IIBdil1}
\end{equation}
\begin{equation}
\begin{aligned}
  ds_{\text {IIB,E}}^2 ~=~ & e^{\frac{9}{4} A_0}\,  (-\partial_z w )^{-\frac{1}{8}} \,  \Big[ -dt^2   + (-\partial_z w ) \, \big( dz + (\partial_z w )^{-1}\,  \big (\partial_u w \big)\,  d u \big)^2\Big]  \\
 + & e^{-\frac{3}{4} A_0}   \Big[\,   (-\partial_z w )^{-\frac{5}{8}}\, \big( d u_1^2  +  d u_2^2 +d u_3^2  \big) +   (-\partial_z w )^{\frac{3}{8}}\,  \big( d v_1^2  +  d v_2^2 +d v_3^2  +  d v_4^2 +  d v_5^2 ) \big)\Big ]  \,,
 \end{aligned}
 \label{IIBEin-met1}
\end{equation}
where $v_5 \equiv  \tilde q$. 

Note that the dilaton has a scaling dimension of:
\begin{equation}
\alpha_{dil} ~=~  - (\alpha_1+1)   \,.
 \label{dil-scal-1}
\end{equation}
%

\begin{table}[h!]
\centering
\renewcommand{\arraystretch}{1.5}
\setlength{\tabcolsep}{10pt}
\begin{tabular}{ |>{\centering\arraybackslash} p{1.5 cm}| | c | c | c | c | c | c | c | c | c | c | c |} 
 \hline
Brane & 0  & 1 & 2 & 3 & 4 & 5 & 7 & 8 & 9  & 10  \\ 
  \hline 
D1  & X & $\cdot$& X & $\cdot$& $\cdot$ &  $\cdot$ &    $\cdot$ &  $\cdot$ &  $\cdot$ &  $\cdot$  \\ 
  \hline 
D3 & X & $\cdot$  &  $\cdot$ & X & X & X &  $\cdot$ &  $\cdot$ &  $\cdot$ &  $\cdot$ \\ 
  \hline 
NS5 & X & X &  $\cdot$ &  $\cdot$ &  $\cdot$ &  $\cdot$ & X & X & X& X \\ 
 \hline
\end{tabular}
\caption{ The original M-branes of Section \ref{sec:GenRes} have been compactified on $x^6 = u_4$ and T-dualized on $x^1 =q$. The underlying brane system is D1-D3-NS5.}
 \label{D1D3NS5} 
\end{table}

The Einstein metric becomes scale invariant if 
\begin{equation}
\alpha_2 ~=~ \frac{1}{2}\, (1~-~ \alpha_1)  \,.
 \label{scal1a}
\end{equation}
Using this in  (\ref{betares}) leads to:
\begin{equation}
\beta_1 ~=~   2 + \frac{(1+ \alpha_1)}{2\, \alpha_1}  \,,  \qquad \beta_2 ~=~ 4 \,.
 \label{betares1}
\end{equation}
This is consistent with a dependence on $v$ where $v^2= \sum_{i=1}^5 v_i^2$.    Similarly, consistency requires $\beta_1 = 0,1,2$, and hence $\alpha_1 = -\frac{1}{5},  -\frac{1}{3}, -1$.  

The  last choice, $\alpha_1 = -1$, gives a scale-invariant dilaton and the correct Laplacian, ${\cal L}_u$, on $\IR^3$. It also implies that  $\alpha_2 = 1$ and  the equations,  (\ref{secondorder1b}), for the $h_j$ yield:
\begin{equation}
h_2 \,( \partial_x^2    ~+~   \partial_y^2)\,  h_1 ~+~2 \,   \big(\partial_x  h_1 \,  \partial_x  h_2  + \partial_y h_1 \,  \partial_y  h_2\big)    ~=~ 0 \,, \qquad
(\partial_x^2  ~+~    \partial_y^2 ) \, h_2~=~ 0  \,,
 \label{secondorder2-1a}
\end{equation}
which is equivalent to:
\begin{equation}
( \partial_x^2    ~+~   \partial_y^2)\,  (h_1\,  h_2)   ~=~ 0 \,, \qquad (\partial_x^2  ~+~    \partial_y^2 ) \, h_2~=~ 0  \,.
 \label{secondorder2-1b}
\end{equation}
Thus the solutions are characterized by two harmonic functions on $\Sigma$.  

The spikes have $\alpha_3=- \alpha_1=1$, so they correspond to D1-D3 spikes with $z\sim1/u$, and have  $\alpha_4=-3,~~ \alpha_2=1$, so they correspond to D1-NS5 spikes with $w \sim 1/v^3$.

This family is S-dual to that of \cite{DHoker:2007mci}. An explicit D1-D3-NS5 example is given in \cite{Dibitetto:2019nyz}. Related symmetric solutions with AdS$_2\times S^4\times S^2\times T^2$ geometry were studied in \cite{Figueroa-OFarrill:2012whx}.

One should note that we have finessed a minor point in the discussion above.  {\it A priori}, we have assumed that the solution is independent of the Poincar\'e coordinate, $q$, and hence the solution one obtains from T-duality must be independent of $v_5$.  This is inconsistent with the assumption of spherical symmetry in $\IR^5$ and the five-dimensional Laplacian, ${\cal L}_v$, with $\beta_2 =4$. Nevertheless, given the $SO(5)$ symmetry after T-duality, we feel justified in making the leap and claiming that we have indeed captured the rotationally invariant BPS solutions for this system by simply replacing in the master equation the four-dimensional $v$-Laplacian \eqref{Laps} with the five-dimensional one.

It is also interesting to note that for $(\alpha_1,\alpha_2) = (-\frac{1}{3},\frac{2}{3})$, one has $\beta_1 =1,\beta_2 =4$ and $\alpha_{dil} = -\frac{2}{3}$, while the $h_j$  satisfy: 
\begin{equation}
 \partial_x \big( h_2^2  \,    \partial_x  h_1\big)  ~+~  \partial_y \big( h_2^2 \,    \partial_y  h_1 \big) ~=~ 0 \,,   \qquad 
 \partial_x \big( h_1^{-1}  \,    \partial_x  h_2\big)  ~+~  \partial_y \big( h_1^{-1} \,    \partial_y  h_2 \big) ~=~ 0  \,.
 \label{secondorder1-1a}
\end{equation}
Similarly, for  $(\alpha_1,\alpha_2) = (-\frac{1}{5},\frac{3}{5})$ one has $\beta_1 =0,\beta_2 =4$ and $\alpha_{dil} = -\frac{4}{5}$, while the $h_j$  satisfy: 
\begin{equation}
 \partial_x \big( h_2^2  \,    \partial_x  h_1\big)  ~+~  \partial_y \big( h_2^2 \,    \partial_y  h_1 \big) ~=~ 0 \,,   \qquad 
 \partial_x \big( h_1^{-2}  \,    \partial_x  h_2\big)  ~+~  \partial_y \big( h_1^{-2} \,    \partial_y  h_2 \big) ~=~ 0  \,.
 \label{secondorder1-1b}
\end{equation}
These two families of scaling solutions could provide interesting generalizations of 
the $(\alpha_1,\alpha_2)=(-1,1)$ solution, but now with a 
scaling dilaton. They require smearing along one and two 
$u$-directions, respectively, and the $\mu$-dependence of the 
dilaton breaks the full AdS$_2$ symmetry. However, 
\eqref{secondorder1-1a} and \eqref{secondorder1-1b} are 
non-linear and so finding their general solution appears to 
be rather challenging. There may nevertheless be interesting 
special solutions.

Note that these two scaling solutions could still correspond to scaling limits of D1-NS5 spikes. Since the dilaton is now a function of $\mu$, the ratio between the D1 and NS5 tensions is also a function of $\mu$, and this could give rise to the more unusual scalings corresponding to the values of $\beta_1$ and $\beta_2$ above.

\subsection{AdS$_4 \times S^2 \times S^2 \times \Sigma $ in IIB supergravity: D3-D5-NS5}
\label{ss:Tdual2} 
This subsection reproduces the analysis of \cite{Bena:2026vlv}. We assume that the Type IIA fundamental solution (\ref{IIAstring-met1a}) is independent of $v_4$ and T-dualize  along that direction. The brane configuration is given in Table~\ref{D3D5NS5} and
the IIB dilaton and the Einstein  metric are then:
\begin{equation}
e^{\Phi } ~=~    (-\partial_z w )^{-\frac{1}{2}}   \,, 
 \label{IIBdil2}
\end{equation}
\begin{equation}
\begin{aligned}
  ds_{\text {IIB,E}}^2 ~=~ e^{\frac{3}{2} A_0}\,    \bigg[ & -dt^2   +  dq^2  +  d\tilde v_4^2  + (-\partial_z w ) \, \big( dz + (\partial_z w )^{-1}\,  \big (\partial_u w \big)\,  d u \big)^2  \\
&  +  e^{-3 A_0}   \,   (-\partial_z w )^{-\frac{1}{2}}\, \big( d u_1^2  +  d u_2^2 +d u_3^2  \big) +    e^{-3 A_0}   \,   (-\partial_z w )^{\frac{1}{2}}\,  \big( d v_1^2  +  d v_2^2 +d v_3^2 \big)\bigg ]  \,.
 \end{aligned}
 \label{IIBEin-met2}
\end{equation}
Again, note that the dilaton has a scaling dimension of:
\begin{equation}
\alpha_{dil} ~=~  - (\alpha_1-\alpha_2)   \,.
 \label{dil-scal-2}
\end{equation}
%
\begin{table}[h!]
\centering
\renewcommand{\arraystretch}{1.5}
\setlength{\tabcolsep}{10pt}
\begin{tabular}{ |>{\centering\arraybackslash} p{1.5 cm}| | c | c | c | c | c | c | c | c | c | c | c |} 
 \hline
Brane & 0  & 1 & 2 & 3 & 4 & 5 & 7 & 8 & 9  & 10  \\ 
  \hline 
D3  & X & X & X & $\cdot$& $\cdot$ &  $\cdot$ &    $\cdot$ &  $\cdot$ &  $\cdot$ &  X  \\ 
  \hline 
D5 & X & X   &  $\cdot$ & X & X & X &  $\cdot$ &  $\cdot$ &  $\cdot$ &  X\\ 
  \hline 
NS5 & X & X &  $\cdot$ &  $\cdot$ &  $\cdot$ &  $\cdot$ & X & X & X& X \\ 
 \hline
\end{tabular}
\caption{ The original M-branes of Section \ref{sec:GenRes} have been compactified on $x^6 = u_4$ and T-dualized on $x^{10} =v_4$. The underlying brane system is D3-D5-NS5. }
 \label{D3D5NS5} 
\end{table}

The Einstein metric becomes scale invariant if 
\begin{equation}
\alpha_1 + \alpha_2 ~=~ 2 \,.
 \label{scal1b}
\end{equation}
Using this in  (\ref{betares}) leads to:
\begin{equation}
\beta_1 ~=~   3 - \frac{1}{\alpha_1} \,,  \qquad \beta_2  ~=~   3 - \frac{1}{\alpha_2} ~=~3 - \frac{1}{(2 - \alpha_1)}  \,.
 \label{betares2a}
\end{equation}
Consistency requires $\beta_1,\beta_2 = 0,1,2$, and the only such solution is  $\alpha_1 = \alpha_2=1$ with $\beta_1= \beta_2 = 2$.
Note that (\ref{dil-scal-2})  implies that  the dilaton is scale invariant in these solutions.

From (\ref{secondorder1b}), we see that the $h_j$ are harmonic 
\begin{equation}
( \partial_x^2    ~+~   \partial_y^2)\,  h_1 ~=~ 0 \,, \qquad (\partial_x^2  ~+~    \partial_y^2 ) \, h_2~=~ 0  \,.
 \label{secondorder3-1b}
\end{equation}

Once again, the solutions are characterized   by two harmonic functions on $\Sigma$.  The spikes have $\alpha_3=- \alpha_1=-1$, so they correspond to D3-D5 spikes with $z \sim 1/u$. And have  $\alpha_4=- \alpha_2=-1$, and so they also correspond to D3-NS5 spikes with $w \sim 1/v$. 

This reproduces the relation \cite{Bena:2026vlv} between D3-D5-NS5 brane solutions and the AdS$_4 \times S^2 \times S^2 \times \Sigma $ solutions constructed and studied extensively in \cite{DHoker:2007hhe,DHoker:2007zhm,Assel:2011xz, Aharony:2011yc}.

\subsection{AdS$_5 \times S^1 \times S^2 \times \Sigma $ in Type IIA:  D4-D6-NS5}
\label{ss:Tdual3} 

This time we assume that the Type-IIA fundamental solution \eqref{IIAstring-met1a} is independent of $v_3$ and $v_4$, and T-dualize along these two directions. The resulting brane system is the D4-D6-NS5 configuration shown in Table~\ref{D4D6NS5}. 
\begin{table}[h!]
\centering
\renewcommand{\arraystretch}{1.5}
\setlength{\tabcolsep}{10pt}
\begin{tabular}{ |>{\centering\arraybackslash} p{1.5 cm}| | c | c | c | c | c | c | c | c | c | c | c |} 
 \hline
Brane & 0  & 1 & 2 & 3 & 4 & 5 & 7 & 8 & 9  & 10  \\ 
  \hline 
D4  & X & X & X & $\cdot$& $\cdot$ &  $\cdot$ &    $\cdot$ &  $\cdot$ &    X   &  X  \\ 
  \hline 
D6 & X & X   &  $\cdot$ & X & X & X &  $\cdot$ &  $\cdot$ &   X   &  X\\ 
  \hline 
NS5 & X & X &  $\cdot$ &  $\cdot$ &  $\cdot$ &  $\cdot$ & X & X & X& X \\ 
 \hline
\end{tabular}
\caption{The IIA brane configuration. The original M-branes of Section \ref{sec:GenRes} have been compactified on $x^6 = u_4$ and T-dualized on $(x^{9},x^{10}) =(v_3, v_4)$. The original M5 branes become D6 branes, the M2 branes become D4 branes, and the M5' branes become NS5 branes.}
 \label{D4D6NS5} 
\end{table}

The Type-IIA string-frame metric is
\begin{equation}
\begin{aligned}
ds^2_{\mathrm{IIA},S}={}&
e^{\frac{3}{2}A_0}(-\partial_z w)^{-\frac14} \Big[ -dt^2+dq^2+d\tilde v_3^{\,2}+d\tilde v_4^{\,2} +(-\partial_z w) \left( dz+(\partial_z w)^{-1}(\partial_u w)\,du \right)^2 \Big]\\
&+e^{-\frac{3}{2}A_0} \Big[
(-\partial_z w)^{-\frac34}
\left(du^2+u^2d\Omega_2^2\right) 
+(-\partial_z w)^{\frac14}
\left(dv^2+v^2d\phi^2\right) \Big] \,.
\end{aligned}
\end{equation}
Scale invariance requires
\begin{equation}
\alpha_1 ~=~2 \,, 
 \label{scal1d}
\end{equation}
and then (\ref{betares}) leads to:
\begin{equation}
\beta_1 ~=~   2 + \frac{1}{2}\,(1-\alpha_2)  \,,  \qquad \beta_2 ~=~2  -  \frac{1}{\alpha_2} \,.
 \label{betares3}
\end{equation}

Consistency requires $\beta_1 = 0,1,2$ and $\beta_2 =0,1$, and the only such solution is  $\alpha_1 = 2$, $\alpha_2 = 1$ with $\beta_1=  2$ and  $\beta_2=  1$, which is consistent with the dimensionalities of the Laplacians.

As observed in  (\ref{secondorder1a}), we have two linear equations for $h_1$ and $h_2$:
\begin{equation}
(\partial_x^2  ~+~   \partial_y^2 ) \, h_2   ~=~ 0 \,, \qquad   \partial_x \Big(  h_2^{-1}   \,    \partial_x  h_1\Big)  ~+~  \partial_y \big( h_2^{-1} \,    \partial_y  h_1 \big) ~=~ 0    \,.
 \label{h2eqn1}
\end{equation}
The spikes have $\alpha_3=-2,  \alpha_1=2$, so they correspond to D4-D6 spikes with $z \sim 1/u$, while $\alpha_4=0$ is consistent with the logarithmic behavior $w\sim\log v$ expected for the codimension-two D4-NS5 spikes. 

The Type-IIA system obtained here is locally equivalent to  the electrostatic D4-D6-NS5 backgrounds of \cite{Reid-Edwards:2010vpm, Aharony:2012tz}. In Appendix \ref{sec:Aharony map}, we derive the complete dictionary between the two descriptions and explain how this system arises by reducing the $U(1)$-invariant sector of the Gaiotto-Maldacena solutions \cite{Gaiotto:2009gz}.

\begin{table}[h!]
\centering
\renewcommand{\arraystretch}{1.5}
\setlength{\tabcolsep}{10pt}
\begin{tabular}{ |>{\centering\arraybackslash} p{1.5 cm}| | c | c | c | c | c | c | c | c | c | c | c |} 
 \hline
Brane & 0  & 1 & 2 & 3 & 4 & 5 & 6 & 7 & 8 & 9  & 10  \\ 
  \hline 
M5  & X & X& X & $\cdot$& $\cdot$ &  $\cdot$ &  X  &  $\cdot$ &  $\cdot$ &  X & X  \\ 
  \hline 
KKM & X & X  &  $\cdot$ & X & X & X & $\star$ &  $\cdot$ &  $\cdot$ &  X &  X  \\ 
  \hline 
M5' & X & X &  $\cdot$ &  $\cdot$ &  $\cdot$ &  $\cdot$ &  $\approx$  & X & X & X& X \\ 
 \hline
\end{tabular}
\caption{The uplift of the D4-D6-NS5 system in Table 
\ref{D4D6NS5}. The uplifted D6 branes give rise to M-theory KK Monopoles whose ``special direction'' is the M-theory direction, $x^6 = u_4$, denoted by a $\star$ in the table.  The underlying brane system is thus M5-KKM-M5'.}
 \label{M5KKMM5p} 
\end{table}

One can uplift to M-theory to arrive at the M5-KKM-M5' system, sharing a common $\IR^{1,3}$, as laid out in Table~\ref{M5KKMM5p}.  In particular, two T-duals on $C^{(3)}$ generate the vector potential, $C_1$, to fiber the KKM over the remaining $v$-directions.  The metric has the form:
\begin{equation}
\begin{aligned}
d\tilde s_{11}^2 ~=~  e^{ A_0}\, (-\partial_z w )^{\frac{1}{6}}\, \Big[  &  \big( -dt^2 +  dq^2 + d \tilde v_3^2+ d \tilde v_4^2 \, \big)  + (-\partial_z w ) \, \big( dz + (\partial_z w )^{-1}\,  \big (\partial_u w \big)\,  d u \big)^2 \Big]  \\
& ~ +~ e^{ A_0}\,(-\partial_z w )^{-{\frac{5}{6}}} \,  (d \psi + C_1 \, d\varphi)^2 \\ 
 +~  e^{-  2A_0} \, (-\partial_z w & )^{\frac{1}{6}} \,\Big[  (-\partial_z w )^{-\frac{1}{2}}\, \big( d u^2  +  u^2  d\Omega_2^2  \big)  + (-\partial_z w )^{\frac{1}{2}}\,  \big( d v^2  +  v^2  d \varphi^2  \big)\Big]  \,.
\end{aligned}
 \label{11metric3a}
\end{equation}
%

We return to this uplift in Appendix \ref{sec:M5KKMM5p}, where we discuss the M5-KKM-M5' interpretation and give the eleven-dimensional fields in the scaling limit. Explicit solutions are studied in Appendix \ref{ss:Example}.

\subsection{AdS$_3\times S^3\times S^1\ltimes S^1\times\Sigma$ in IIB supergravity: D3-D3$'$-KKM}
\label{sec:D3D3KKM}

In Sections~\ref{ss:Tdual2} and~\ref{ss:Tdual3}, we have reduced along $x^6=u_4$, one of the directions along the M5 branes, to create  the fundamental Type-IIA solution \eqref{IIAstring-met1a} and then we have dualized on the $\vec v$ directions, which lie {\it transverse} to the original M5 branes. One can, of course, both reduce {\it and} dualize on directions within the M5 (or the M5$'$)  branes. Indeed, if one smears and reduces instead along the $\vec v$ directions, the M5 branes become NS5 branes in the IIA theory, and a single T-duality transverse to them (in a $\vec v$-direction) turns them into Kaluza-Klein monopoles. The M2 and M5$'$ branes reduce to D2 and D4 branes, both of which become D3 branes after the T-duality.  We thus arrive at a D3-D3$'$-KKM solution in ten dimensions, which can be thought of as the solution sourced by a D3 brane wrapping a holomorphic two-cycle in Taub-NUT.

We start from an eleven-dimensional solution of Section~\ref{sec:GenRes} that is independent of $v_3$ and $v_4$, we reduce along $x^{10}=v_4$ and T-dualize along $x^9=v_3$. We denote the coordinate T-dual to $v_3$ by  $\psi\equiv x^9$. The M2 branes become D3 branes wrapping $\psi$, the M5$'$ branes become D3$'$ branes, and the M5 branes become KK monopoles whose special direction is $\psi$. The brane configuration is laid out in Table~\ref{tab:D3D3KKM}.

\begin{table}[h!]
\centering
\renewcommand{\arraystretch}{1.5}
\setlength{\tabcolsep}{10pt}
\begin{tabular}{ |>{\centering\arraybackslash} p{1.5 cm}| | c | c | c | c | c | c | c | c | c | c | c |}
 \hline
Brane & 0  & 1 & 2 & 3 & 4 & 5 & 6 & 7 & 8  & 9  \\
  \hline
D3 & X & X & X & $\cdot$ & $\cdot$ & $\cdot$ & $\cdot$ & $\cdot$ & $\cdot$ & X \\
\hline
D3$'$ & X & X & $\cdot$ & $\cdot$ & $\cdot$ & $\cdot$ & $\cdot$ & X & X & $\approx$ \\
\hline
KKM & X & X & $\cdot$ & X & X & X & X & $\cdot$ & $\cdot$ & $\star$ \\
 \hline
\end{tabular}
\caption{The original M5 and M2-branes of Section~\ref{sec:GenRes} have been compactified on $v_4$ and T-dualized on $v_3$; $\psi\equiv x^9$ is the T-dual coordinate. The M2 branes become D3 branes wrapping $\psi$, the M5 branes become KK monopoles whose special direction, $\psi$, is denoted by a $\star$, and the M5$'$ branes become D3$'$ branes, smeared along $\psi$ (the smearing is denoted with $\approx$). The underlying brane system is D3-D3$'$-KKM, with $\vec u=(x^3,\dots,x^6)\in\mathbb R^4$ and $\vec v=(x^7,x^8)\in\mathbb R^2$.}
\label{tab:D3D3KKM}
\end{table}

The dilaton is, once again, constant, and the Type-IIB string-frame metric is
\begin{equation}\label{D3:metric}
\begin{aligned}
ds^2_{IIB}&=e^{\frac32 A_0}(-\partial_z w)^{\frac14}\Big[-dt^2+dq^2+(-\partial_z w)\big(dz+(\partial_z w)^{-1}(\partial_u w)\,du\big)^2\\
&\hspace{3.2cm}+(-\partial_z w)^{-1}\big(d\psi+C_1\,d\phi\big)^2\Big]\\
&\quad+e^{-\frac32 A_0}(-\partial_z w)^{-\frac14}\Big[du^2+u^2d\Omega_3^2+(-\partial_z w)\big(dv^2+v^2d\phi^2\big)\Big],
\end{aligned}
\end{equation}
where $(v,\phi)$ are polar coordinates on $\mathbb R^2$ and
\begin{equation}\label{D3:C1}
C_1=v\,\partial_v w
\end{equation}
defines the fibration of the KK monopoles. The only flux is the self-dual five-form $F^{(5)}=dC^{(4)}+*dC^{(4)}$, with
\begin{equation}\label{D3:C4}
\begin{aligned}
C^{(4)}&=-e^0\wedge e^1\wedge\big(e^2\wedge e^\psi+e^v\wedge e^\phi\big)\\
&=-e^{3A_0}(-\partial_z w)^{\frac12}\,dt\wedge dq\wedge\big(dz+(\partial_z w)^{-1}(\partial_u w)\,du\big)\wedge\big(d\psi+C_1d\phi\big)\\
&\quad+(\partial_z w)\,v\,dt\wedge dq\wedge dv\wedge d\phi ,
\end{aligned}
\end{equation}
where $e^0,e^1,e^2,e^\psi,e^v,e^\phi$ are the orthonormal frames of \eqref{D3:metric} along $dt$, $dq$, $dz+\dots$, $d\psi+\dots$, $dv$ and $v\,d\phi$. We derive these fields from the parent solution in Section~\ref{sec:D3}, where we also show that \eqref{D3:metric}--\eqref{D3:C4} solve the IIB equations of motion for every solution of the master equation \eqref{master} with ${\cal L}_u$ and ${\cal L}_v$ the Laplacians of $\mathbb R^4$ and $\mathbb R^2$. The function $e^{-3A_0}(-\partial_z w)^{-1/2}$ is the warp factor of the D3 branes, and $-\partial_z w$ the harmonic function of the Taub-NUT space. 

To understand this solution more intuitively, we can see that, far from the D3 branes, $w=-z-\ell\log\big(z+\sqrt{z^2+v^2}\big)$ gives $-\partial_z w=1+\ell/\rho$, $\rho^2=z^2+v^2$, and $C_1=-\ell(1-z/\rho)$: this is the Taub-NUT space sourced by $k$ coincident KK monopoles, provided $\psi\sim\psi+4\pi\ell/k$. The D3 branes wrap the cigar $\{v=0,\,z>0\}\times S^1_\psi$, which caps off at the nut with a $\mathbb Z_k$ conical singularity.

Substituting the scaling ansatz \eqref{coordscales}--\eqref{phidefn} and using \eqref{exponents}, one finds that, up to functions on $\Sigma$,
\begin{equation}\label{D3:Hscal}
e^{-3A_0}(-\partial_z w)^{-\frac12}\,\propto\,\mu^{-4(\delta_0+1)-(\alpha_1-\alpha_2)}=\mu^{-2(\alpha_1+1)} ,\qquad -\partial_z w\,\propto\,\mu^{2(\alpha_1-\alpha_2)} .
\end{equation}

The coefficient of $(-dt^2+dq^2)$ in \eqref{D3:metric} is the inverse square root of the warp factor of the D3 branes, and so it scales as $\mu^{\alpha_1+1}$. In the same way, all the other terms of \eqref{D3:metric}, except the one along the fiber $\psi$, are $\mu^{\alpha_1-1}$ times scale-invariant expressions. For the terms along $(t,q,u,v,z)$, which are those of \eqref{11metric} multiplied by $e^{-\frac12A_0}(-\partial_z w)^{\frac14}$, this follows from \eqref{scal11metric1}; for $u^2d\Omega_3^2$ and $v^2d\phi^2$ it follows from \eqref{D3:Hscal}, because $\mu^{-\alpha_1}u$ and $\mu^{-\alpha_2}v$ are scale invariant. 

Since the dilaton is constant, there is no distinction between the string and the Einstein frame, and the metric has an AdS$_3$ factor, $\mu^{-2}d\mu^2+\mu^2(-dt^2+dq^2)$ with a warp factor that depends only on $\Sigma$, only if the dilatation $(t,q)\to\lambda^{-1}(t,q)$, $\mu\to\lambda\mu$ is an isometry. This requires
\begin{equation}\label{D3:alpha1}
\alpha_1=1 .
\end{equation}
Moreover, the fiber, $\psi$, of the KK monopoles has a fixed period, and so it cannot scale. Since the coefficient of $d\psi^2$ scales as $\mu^{2-2(\alpha_1-\alpha_2)}$, this requires
\begin{equation}\label{D3:alpha2}
\alpha_2=0 .
\end{equation}
The exponents \eqref{exponents} are then $\alpha_3=-2$ and $\alpha_4=0$. Hence the solution describes spikes formed by D3 branes ending on Kaluza-Klein monopoles. Since the worldvolume of these monopoles in IIB is $\mathbb R^4$, and the D3 end is a point in this worldvolume, the profile of the spikes is  $z\sim1/u^2$.

The D3-D3' spikes are more subtle: aside from the common D3-D3' direction ($x_1$) the D3 wraps the compact direction $\psi$, so behaves like a string ending on a point in the 7-8 plane. Thus it creates a logarithmic spike with $w\sim\log v$. 

As we will see in  Section~\ref{sec:D3}, the geometry of the scaling solutions is  AdS$_3\times S^3\times S^1\ltimes S^1\times\Sigma$ and these solutions are, locally, the $U(1)$-invariant sector of the bubbling geometries of half-BPS surface operators in $\mathcal N=4$ super-Yang-Mills \cite{Gomis:2007fi}.

\subsection{AdS$_6    \times S^2 \times \Sigma $ in IIB supergravity: D5-D7-NS5}
\label{ss:Tdual4}

This time we T-dualize three times,   along $v_2, v_3, v_4$ and relabel $v_1 =v$.  The brane configuration is laid out in Table~\ref{D5D7NS5}, and 
the  dilaton and IIB Einstein  metric are then:
\begin{equation}
e^{\Phi } ~=~    (-\partial_z w )^{-\frac{3}{4}} \, e^{\frac{3}{2} A_0}\,  \,, 
 \label{IIBdil3}
\end{equation}
\begin{equation}
\begin{aligned}
  ds_{\text {IIB,E}}^2 ~=~ e^{\frac{3}{4}A_0}
    \left(-\partial_z w\right)^{\frac{1}{8}}\,    \bigg[ & -dt^2   +  dq^2  +  d\tilde v_2^2+  d\tilde v_3^2+  d\tilde v_4^2  + (-\partial_z w ) \, \big( dz + (\partial_z w )^{-1}\,  \big (\partial_u w \big)\,  d u \big)^2  \\
&  +  e^{-3 A_0}   \,   (-\partial_z w )^{-\frac{1}{2}}\, \big( d u_1^2  +  d u_2^2 +d u_3^2  \big) +    e^{-3 A_0}   \,   (-\partial_z w )^{\frac{1}{2}}\,d v^2 \,\bigg ]  \,.
 \end{aligned}
 \label{IIBEin-met3}
\end{equation}
Here the dilaton has a scaling dimension:
\begin{equation}
\alpha_{dil} ~=~  - (\alpha_1-2\, \alpha_2-1)   \,.
 \label{dil-scal-3}
\end{equation}
%
\begin{table}[h!]
\centering
\renewcommand{\arraystretch}{1.5}
\setlength{\tabcolsep}{10pt}
\begin{tabular}{ |>{\centering\arraybackslash} p{1.5 cm}| | c | c | c | c | c | c | c | c | c | c | c |} 
 \hline
Brane & 0  & 1 & 2 & 3 & 4 & 5 & 7 & 8 & 9  & 10  \\ 
  \hline 
D5  & X & X & X & $\cdot$& $\cdot$ &  $\cdot$ &    $\cdot$ &  X &  X  &  X  \\ 
  \hline 
D7 & X & X   &  $\cdot$ & X & X & X &  $\cdot$ & X  &  X &  X\\ 
  \hline 
NS5 & X & X &  $\cdot$ &  $\cdot$ &  $\cdot$ &  $\cdot$ & X & X & X& X \\ 
 \hline
\end{tabular}
\caption{ The original M-branes of Section \ref{sec:GenRes} have been compactified on $x^6 = u_4$ and T-dualized on $(x^{8},x^{9},x^{10}) =(v_2, v_3, v_4)$. The underlying brane system is D5-D7-NS5. }
 \label{D5D7NS5} 
\end{table}

The Einstein metric becomes scale invariant if 
\begin{equation}
\alpha_1  ~=~ 3 \,.
 \label{scal1c}
\end{equation}
Using this in  (\ref{betares}) leads to:
\begin{equation}
\beta_1 ~=~   2 + \frac{1}{3}\, (1 -\alpha_2)  \,,  \qquad \beta_2  ~=~   2 - \frac{2}{\alpha_2}  \,.
 \label{betares4}
\end{equation}
Consistency requires $\beta_2 =0$, and thus we have  $\alpha_1 = 3$, $\alpha_2 = 1$ with $\beta_1 = 2$ and $\beta_2 = 0$.

From (\ref{secondorder1a}), we see that $h_1$ and $h_2$ satisfy the linear equations: 
\begin{equation}
( \partial_x^2    ~+~   \partial_y^2)\,  h_2 ~=~ 0 \,, \qquad \partial_x \Big( h_2^{-2}  \,    \partial_x  h_1\Big)  ~+~  \partial_y \Big( h_2^{-2}  \,    \partial_y  h_1 \Big) ~=~ 0 \,.
 \label{secondorder4-1b}
\end{equation}
The underlying brane system is D5-D7-NS5, and yet again,  (\ref{dil-scal-3})  implies that  the dilaton is scale invariant in these solutions.   The spikes have $\alpha_3=- 3, \alpha_1=3$, so they correspond to D5-D7 spikes with $z \sim 1/u$, and have  $\alpha_4=1,  \alpha_2=1$, so they correspond to D5-NS5 kinks (codimensions-1 spikes) with $w\sim v$. 

The general AdS$_6\times S^2\times\Sigma$ solutions were constructed in \cite{DHoker:2016ujz} in terms of two holomorphic functions. Global solutions describing $(p,q)$ five-brane webs, as well as extensions involving
seven-brane monodromies, were subsequently developed in \cite{DHoker:2017mds,DHoker:2017zwj}. The Type-IIB system obtained here is equivalent to the electrostatic formulation of \cite{DHoker:2016ujz} given in \cite{Legramandi:2021uds}. In Appendix~\ref{sec:D5D7NS5-electrostatic}, we derive the complete dictionary between the two descriptions and show how \eqref{secondorder4-1b} is mapped to the electrostatic equation.

\subsection{D6-D8-NS5 in massive IIA supergravity}
\label{ss:Tdual5}

Finally, we assume that the metric, dilaton and gauge-invariant field strengths of the Type-IIA fundamental solution are independent of all four $v_i$ directions. We T-dualize four times, along $(v_1,v_2,v_3,v_4)$, obtaining the D6-D8-NS5 configuration shown in Table ~\ref{D6D8NS5}. There is, however, an important qualification: translation invariance of the field strengths does not require translation invariance of the gauge potentials. In particular, we retain a $\vec v$-dependent contribution to $C^{(3)}$ that gives a uniform four-form flux along the four directions being dualized.

\begin{table}[h!]
\centering
\renewcommand{\arraystretch}{1.5}
\setlength{\tabcolsep}{10pt}
\begin{tabular}{ |>{\centering\arraybackslash} p{1.5 cm}| | c | c | c | c | c | c | c | c | c | c | c |} 
 \hline
Brane & 0  & 1 & 2 & 3 & 4 & 5 & 7 & 8 & 9  & 10  \\ 
  \hline 
D6  & X & X & X & $\cdot$& $\cdot$ &  $\cdot$ &   X&  X &  X  &  X  \\ 
  \hline 
D8 & X & X   &  $\cdot$ & X & X & X &  X & X  &  X &  X\\ 
  \hline 
NS5 & X & X &  $\cdot$ &  $\cdot$ &  $\cdot$ &  $\cdot$ & X & X & X& X \\ 
 \hline
\end{tabular}
\caption{ The original M-branes of Section \ref{sec:GenRes} have been compactified on $x^6 = u_4$ and T-dualized on $(x^{7},x^{8},x^{9},x^{10}) = \vec v$. The underlying brane system is D6-D8-NS5. }
 \label{D6D8NS5} 
\end{table}

More explicitly, we take the parent function to have the form
\begin{equation}
    w(u,\vec v,z) ~=~ W(u,z) + \omega(\vec v) \,, \qquad \omega(\vec v) ~=~ \frac{m}{8}\,|\vec v|^2 \,, \qquad {\cal L}_v \omega ~=~ m \,.
\end{equation}
The metric depends on $\partial_z w$ and $\partial_u w$, and hence only on $W$. The $\vec v$-dependent part of $C^{(3)}$, on the other hand, gives
\begin{equation}
    \left. F^{(4)} \right|_{\vec v} ~=~ m\,dv_1\wedge dv_2\wedge dv_3\wedge dv_4 \quad \longrightarrow \quad F^{(0)} ~=~ m
\end{equation}
under the four T-dualities. Thus the resulting background belongs to massive Type-IIA supergravity. The parameter $m$ is constant in each source-free region, while D8-branes separate regions with different values of $m$.

After the dualities, it is convenient to exchange $z$ with $W(u,z)$, denote the latter coordinate by $w$, and regard $z$ as a function of $(u,w)$. Defining
\begin{equation}
    K ~\equiv~ -\partial_w z \,, \qquad H ~\equiv~ e^{-3A_0}K^{-\frac12} \,, \qquad ds^2_{\mathbb{R}^{1,5}} ~=~ -dt^2+dq^2+\sum_{i=1}^{4}d\tilde v_i^2 \,,
\end{equation}
the string-frame metric and dilaton become
\begin{equation}
\begin{aligned}
    ds^2_{\mathrm{IIA},S} ~= &~ H^{-\frac12}ds^2_{\mathbb{R}^{1,5}} +K H^{-\frac12}dw^2 +K H^{\frac12}\bigl(du^2+u^2d\Omega_2^2\bigr) \,, \\
    e^\Phi ~=&~ K^{\frac12}H^{-\frac34} \,.
\end{aligned}
\end{equation}
The BPS equations \eqref{susyeqns1} can be written as
\begin{equation}
    \partial_w H ~=~ -mK \,, \qquad {\cal L}_u H +\frac12\,\partial_w^2(H^2) ~=~ 0 \,, \qquad {\cal L}_u = \frac{1}{u^2}\,\partial_u\bigl(u^2\partial_u\bigr) \,.
\end{equation}
For $m\neq0$, the first equation determines $K$ in terms of $H$. The massless configuration must be treated separately.

The string-frame metric becomes scale invariant if
\begin{equation}
    \alpha_2=1 \,.
\end{equation}
The dilaton has scaling dimension
\begin{equation}
    \alpha_{\rm dil} = \frac{1}{2}\left(-2\alpha_1+5\alpha_2+3\right) \,,
\end{equation}
and hence requiring the dilaton to be scale invariant gives
\begin{equation}
    \alpha_1=4 \, .
\end{equation}
Using \eqref{exponents}, we then have
\begin{equation}
    \alpha_3=-4 \,, \qquad \alpha_4=2 \,.
\end{equation}
The $u$-space is three-dimensional, and hence $\beta_1=2$. There is no residual transverse $v$-coordinate, so $\beta_2$ no longer labels a second radial Laplacian in the reduced system.

Unlike the preceding examples, the scaling limit therefore leaves one remaining coordinate, which we denote by $\alpha$. We write
\begin{equation}
    u ~=~ \mu^4 h_1(\alpha) \,, \qquad z ~=~ \mu^{-4} h_3(\alpha) \,, \qquad w ~=~ \mu^2 h_4(\alpha) \,, 
\end{equation}
together with
\begin{equation}
    H ~=~ \mu^{-4}{\cal H}(\alpha) \,, \qquad  K ~=~ \mu^{-6}{\cal K}(\alpha) \,. 
\end{equation}
The requirement that the mixed $d\mu\,d\alpha$ term vanish, and that the radial and Poincare coefficients combine into an $AdS_7$ metric, gives
\begin{equation}
    h_4 h_4' + 2{\cal H}h_1h_1' ~=~ 0 \,, \qquad {\cal K}\bigl(4h_4^2+16{\cal H}h_1^2\bigr) ~=~ 1 \,,
\end{equation}
where a prime denotes differentiation with respect to $\alpha$. Together with the BPS equations, these conditions reduce the problem to ordinary differential equations on the remaining interval. The resulting geometry is a warped $AdS_7\times S^2\times I$, with a scale-invariant dilaton. At fixed $\alpha$, the scaling gives $z\sim 1/u$, corresponding to the D6-D8 spike.

An explicit supersymmetric D6-D8-NS5 solution was constructed in \cite{Janssen:1999sa}, and the more general supersymmetric system was analyzed in \cite{Imamura:2001cr}. The supersymmetric $AdS_7$ solutions of Type-II supergravity were subsequently classified in \cite{Apruzzi:2013yva}. Their recovery from \cite{Imamura:2001cr} was demonstrated in \cite{Bobev:2016phc,Macpherson:2016xwk}. In Section~\ref{secD6D8NS5}, we derive the complete fields and BPS equations from the parent master equation, give the precise dictionary to Imamura's variables, and implement the $AdS_7$ scaling limit. We also discuss the massless limit and its M-theory uplift.

\section{A taxonomy of spikes - part II}
\label{sec:AdS2branes}

Instead of compactifying the eleven-dimensional solution on one of the $u$-directions, one can reduce to IIA on the common $q$-direction of the M2-M5-M5' system. The result is an intersecting F1-D4-D4 system laid out in Table~\ref{F1D4D4p}. 


\begin{table}[h!]
\centering
\renewcommand{\arraystretch}{1.5}
\setlength{\tabcolsep}{10pt}
\begin{tabular}{ |>{\centering\arraybackslash} p{1.5 cm}| | c | c | c | c | c | c | c | c | c | c | c |} 
 \hline
Brane & 0  & 2 & 3 & 4 & 5 & 6 & 7 & 8 & 9  & 10  \\ 
  \hline 
F1  & X & X & $\cdot$& $\cdot$ &  $\cdot$ &  $ \cdot$ &  $\cdot$ &  $\cdot$ &  $\cdot$ &  $\cdot$  \\ 
  \hline 
D4 & X  &  $\cdot$ & X & X & X & X &  $\cdot$ &  $\cdot$ &  $\cdot$ &  $\cdot$ \\ 
  \hline 
D4' & X &  $\cdot$ &  $\cdot$ &  $\cdot$ &  $\cdot$ &  $\cdot$  & X & X & X& X \\ 
 \hline
\end{tabular}
\caption{The F1-D4-D4' brane configuration: X denotes the wrapped directions and $\cdot$ denotes the directions in which the brane is point-like. The directions $(x^3, x^4, x^5,x^6) \equiv \vec u$ and $(x^7, x^8, x^9,x^{10}) \equiv \vec v$.  The M-theory direction, $x^1 =q$, is not depicted.}
 \label{F1D4D4p} 
\end{table}

The corresponding IIA string metric is then:
\begin{equation}
\begin{aligned}
  ds_{\text {IIA,S}}^2 ~=~ & e^{3\,A_0}\,  \Big[ -dt^2 +   (-\partial_z w ) \, \big( dz + (\partial_z w )^{-1}\,  \big (\partial_u w \big)\,  d u \big)^2 \Big]  \\
& + ~   (-\partial_z w )^{-\frac{1}{2}}\, \big( d u_1^2  +  d u_2^2 +d u_3^2  +  d u_4^2\big) + (-\partial_z w )^{\frac{1}{2}}\,  \big( d v_1^2  +  d v_2^2 +d v_3^2  +  d v_4^2) \big)   \,.
 \end{aligned}
 \label{IIAstring-met2}
\end{equation}
and the IIA dilaton is:
\begin{equation}
\begin{aligned}
e^{\Phi } ~=~    e^{\frac{3}{2} A_0}   \,.
\end{aligned}
 \label{IIAdil4}
\end{equation}

One can smear and T-dualize along $k$ of the $v$-directions, and the duality simply flips them into $u$-directions\footnote{Similarly, one can flip $u$-directions into $v$-directions by T-duality and the result would be equivalent, modulo handling the fibration.}.  The result is a solution describing a smeared  F1-D(4+$k$)-D(4-$k$)'   system in the IIB theory, for $k$ odd, and in the IIA theory for $k$ even. 
The corresponding string metric is:
\begin{equation}
\begin{aligned}
  ds_{\text {II,S}}^2 ~=~ & e^{3 A_0} \,  \Big[ -dt^2 +   (-\partial_z w ) \, \big( dz + (\partial_z w )^{-1}\,  \big (\partial_u w \big)\,  d u \big)^2 \Big]  \\
& + ~   (-\partial_z w )^{-\frac{1}{2}}\, \bigg( d u_1^2  +  d u_2^2 +d u_3^2  +  d u_4^2+ \sum_{j=1}^k d \tilde v_j^2 \bigg) + (-\partial_z w )^{\frac{1}{2}}\,  \bigg(  \sum_{j=k+1}^4 d v_j^2 \bigg)   \,,
 \end{aligned}
 \label{IIstring-met2}
\end{equation}
with the dilaton
\begin{equation}
\begin{aligned}
e^{\Phi } ~=~    e^{\frac{3}{2} A_0} \, (-\partial_z w )^{-\frac{1}{4} k}\,    \,.
\end{aligned}
 \label{IIAdil5}
\end{equation}
The corresponding Einstein metrics are:
\begin{equation}
\begin{aligned}
  ds_{\text {II,E}}^2 ~=~ & e^{-\frac{1}{2} \Phi }    ds_{\text {II,S}}^2 \\
  ~=~ & e^{\frac{9}{4} A_0}\,  (-\partial_z w )^{ \frac{1}{8}k} \,  \Big[ -dt^2 +   (-\partial_z w ) \, \big( dz + (\partial_z w )^{-1}\,  \big (\partial_u w \big)\,  d u \big)^2 \Big]  \\
& + ~ e^{-\frac{3}{4} A_0} \,  \bigg[ (-\partial_z w )^{-\frac{1}{2}+\frac{1}{8}k} \, \bigg(\sum_{\ell=1}^4 d u_\ell^2 + \sum_{j=1}^k d \tilde v_j^2 \bigg) + (-\partial_z w )^{\frac{1}{2}+\frac{1}{8}k}\,  \bigg(  \sum_{j=k+1}^4 d v_j^2 \bigg)\bigg]   \,.
 \end{aligned}
 \label{II-Ein-met1}
\end{equation}

From (\ref{exponents}) and (\ref{metfnA0}) we have: 
\begin{equation}
e^{ A_0}~\sim~ \mu^{\frac{1}{3}\,(\alpha_1+  \alpha_2+ 2) } \,, \qquad (-\partial_z w )~\sim~ \mu^{2\,(\alpha_1 - \alpha_2) } \,.
\end{equation}
and hence 
\begin{equation}
e^{\Phi } ~\sim~ \mu^{\frac{1}{2}\,((1-k) \alpha_1+  (1+k) \alpha_2+ 2)} \,
\label{dilscal}
\end{equation}

Once again, the solutions obtained by T-duality are independent  of the directions on which we T-dualized, $\tilde v_j$.  Nevertheless, as in Section \ref{ss:Tdual1}, we will use the manifest symmetry of all the $u$ directions to argue that the solutions can be un-smeared by simply promoting the 4-dimensional Laplacian ${\cal L}_{u}$ in \eqref{Laps} to the $4+k$ dimensional Laplacian in the space spanned by the four coordinates $u_i$ and the $k$ coordinates $\tilde v_j $. When $SO(4+k)$ spherical symmetry is imposed, the new Laplacian, $\cL_u$ is given by \eqref{Laps2}, with $\beta_1=3+k$.

\subsection{A scale invariant dilaton}
\label{ss:ScalInvDil}

We require that the ten-dimensional metric have a warped AdS$_2$ factor and that the dilaton be scale invariant. The first requirement implies that the coefficient of $dt^2$ in the string-frame metic must scale as $\mu^2$, and hence that $e^{3A_0}\sim \mu^2$. Combining this with the scale invariance of \eqref{dilscal}, we obtain, for $k\neq 0$, 
\begin{equation}
\alpha_1 = - \alpha_2  ~=~ \frac{1}{k} \,,
\label{scalinvdil}
\end{equation}
where the second equality follows from the scale invariance of (\ref{dilscal}).

From (\ref{betares}) we get
\begin{equation}
\beta_1 ~=~   3 + k \,,  \qquad \beta_2 ~=~ 3-k\,,
 \label{betares2}
\end{equation}
which perfectly matches the dimensionality of the world-volumes of the D(4+$k$) and D(4-$k$)'  branes. The result is a metric of the form AdS$_2 \times S^{3+k} \times S^{3-k} \times \Sigma$ that describes the scaling limit of spikes of F1 strings ending on  D(4+$k$) and D(4-$k$) branes, or stretching between them.

Conversely, if one starts from  (\ref{betares2}), which is required to get the Laplacians in the correct number of dimensions, then  (\ref{betainv}) leads to (\ref{scalinvdil}).
 
As we noted earlier, in Section \ref{ss:metmapping}, the functions, $h_1$ and $h_2$ satisfy a linear system of equations:
\begin{equation}
( \partial_x^2    ~+~   \partial_y^2)\,  (h_1 \,h_2 )    ~=~ 0  \,,
\label{secondorder3}
\end{equation}
with
\begin{equation}
 \partial_x \bigg( (h_1 h_2)^{-(k-1)}  \,  \partial_x \big( h_1^k  \big)  \bigg)    ~+~ \partial_y \bigg( (h_1 h_2)^{-(k-1)}   \  \,  \partial_y   \big( h_1^k \big) \bigg)     ~=~ 0  \,, \label{secondorder2e}
\end{equation}
and
\begin{equation}
 \partial_x \bigg( (h_1 h_2)^{(k+1)}  \,  \partial_x \big( h_2^{-k}  \big)  \bigg)    ~+~ \partial_y \bigg( (h_1 h_2)^{(k+1)}   \  \,  \partial_y   \big(  h_2^{-k}   \big) \bigg)     ~=~ 0   \,. \label{secondorder2f}
\end{equation}

As we will now catalog, the spikes  behave exactly as one would expect.

\subsubsection{D3-F1-D5.}
For $k=1$ we have
\begin{equation}
    \alpha_1=-\alpha_2=1 \,, \qquad \alpha_3=-3 \,, \qquad \alpha_4=1,
\end{equation}
and $\beta_1=4$, $\beta_2=2$. The $(z,u)$ spikes therefore correspond to F1-D5 spikes, with
\begin{equation}
    z\sim \frac{1}{u^3} \,,
\end{equation}
and an angular $S^4$ surrounding the F1 endpoint on the D5 worldvolume. Similarly, the $(w,v)$ spikes correspond to F1-D3 spikes, with
\begin{equation}
    w\sim \frac{1}{v} \,,
\end{equation}
and an $S^2$ cross section. Their scaling limit gives an AdS$_2\times$ S$^4\times $ S$^2\times \Sigma$ geometry.

For $k=1$, equations \eqref{secondorder3}-\eqref{secondorder2f} reduce to
\begin{equation}
\left(\partial_x^2+\partial_y^2\right)h_1=0 \,, \qquad \left(\partial_x^2+\partial_y^2\right)(h_1h_2)=0 \,.
    \label{eq:D3F1D5-harmonic}
\end{equation}
Indeed, the remaining equation follows identically from \eqref{eq:D3F1D5-harmonic}. Thus, the two independent functions may be taken to be the two
harmonic functions $h_1$ and $h_1h_2$.

The supergravity solution capturing the near-horizon region of these spikes is the AdS$_2 \times S^{4} \times S^{2} \times \Sigma$ solution constructed in \cite{DHoker:2007mci} in terms of two real harmonic functions on $\Sigma$, which we denote here by $\mathfrak h_1$ and $\mathfrak h_2$ to distinguish them from our functions. The two descriptions are related by
\begin{equation}
    \mathfrak h_1=\frac{1}{2}h_1 \,, \qquad \mathfrak h_2=\frac{1}{2}h_1h_2 \,. 
    \label{eq:D3F1D5-dictionary}
\end{equation}
With this identification, the harmonic equations of
\cite{DHoker:2007mci} reproduce \eqref{eq:D3F1D5-harmonic}, and
direct substitution shows that the fields of the complete supergravity  solutions agree.

\subsubsection{D2-F1-D6}
\label{k=2}
For $k=2$ we have
\begin{equation}
    \alpha_1=-\alpha_2=\frac{1}{2} \,, \qquad \alpha_3=-2\,, \qquad \alpha_4=0 \,,
\end{equation}
and $\beta_1=5$, $\beta_2=1$. The $(z,u)$ spikes therefore correspond to F1-D6 spikes with
\begin{equation}
    z\sim \frac{1}{u^4} \,,
\end{equation}
and an angular $S^5$ surrounding the F1 endpoint on the D6 worldvolume. The $(w,v)$ spikes correspond to the codimension-two F1-D2 spikes, whose profile is logarithmic
\begin{equation}
    w\sim \log v \,,
\end{equation}
with an angular $S^1$ on the D2 worldvolume. Their scaling limit gives an AdS$_2\times$ S$^5\times$ S$^1\times\Sigma$ geometry.

It is useful to define
\begin{equation}
    H\equiv h_1h_2 \,, \qquad U\equiv h_1^2 \,.
\label{412def}
\end{equation}
Equations \eqref{secondorder3}-\eqref{secondorder2f} then reduce to
\begin{equation}
    \left(\partial_x^2+\partial_y^2\right)H=0 \,, \qquad \partial_x\!\left(H^{-1}\partial_x U\right) +
    \partial_y\!\left(H^{-1}\partial_y U\right)=0 \,.
\label{eq:D2F1D6-system}
\end{equation}
Thus the system is again linear, although, in contrast to the D3-F1-D5 system, the two independent functions are not both ordinary harmonic functions on $\Sigma$.

The D2-F1-D6 brane system has been studied previously in several contexts, but, to our knowledge, the AdS$_2\times$ S$^5\times$ S$^1\times\Sigma$ solutions have not been constructed directly in Type IIA in this form. A closely related description is provided by the eleven-dimensional AdS$_2\times$ S$^5$ solutions of Section~8 of \cite{Lunin:2007ab}. As we explain in Section~\ref{ss:M-Ads2}, our M-theory uplift maps to the sector of those solutions with an additional $U(1)$ isometry, and the Type-IIA backgrounds considered here are obtained by reduction along this isometry.

\subsubsection{D1-F1-D7}
For $k=3$ we have
\begin{equation}
    \alpha_1=-\alpha_2=\frac{1}{3} \,, \qquad \alpha_3=-\frac{5}{3} \,, \qquad \alpha_4=-\frac{1}{3} \,,
\end{equation}
and $\beta_1=6$, $\beta_2=0$. The $(z,u)$ spikes therefore
correspond to F1-D7 spikes with
\begin{equation}
    z\sim \frac{1}{u^5} \,,
\end{equation}
and an angular $S^6$ surrounding the F1 endpoint on the D7 worldvolume. The $(w,v)$ profiles correspond to F1-D1 kinks with
\begin{equation}
    w\sim v \,.
\end{equation}
Their scaling limit gives an AdS$_2\times$ S$^6\times\Sigma$ geometry.

Equations \eqref{secondorder3}-\eqref{secondorder2f} reduce to 
\begin{equation}
    \left(\partial_x^2+\partial_y^2\right)(h_1h_2)=0 \,, \qquad \partial_x \left((h_1h_2)^{-2}\partial_x (h_1^3)\right) +
    \partial_y \left((h_1h_2)^{-2}\partial_y (h_1^3)\right)=0 \,,
    \label{eq:D1F1D7-system}
\end{equation}
and the remaining equation follows from these two.

The general AdS$_2 \, \times$ S$^6\times\Sigma$ solutions were constructed in \cite{Corbino:2017tfl} in terms of two locally holomorphic functions $\mathcal{A}_\pm$ on $\Sigma$. The global properties of these solutions, including $(p,q)$-string asymptotics and other globally regular solutions, were investigated in \cite{Corbino:2018fwb}. Following their equation (4.36), we define
\begin{equation}
    \kappa^2
    =
    -|\partial\mathcal A_+|^2
    +|\partial\mathcal A_-|^2 ,
    \qquad
    \mathcal G
    =
    |\mathcal A_+|^2-|\mathcal A_-|^2
    +\mathcal B+\overline{\mathcal B},
\end{equation}
with
\begin{equation}
    \partial\mathcal B
    =
    \mathcal A_+\partial\mathcal A_-
    -
    \mathcal A_-\partial\mathcal A_+ ,
\end{equation}
and introduce the real harmonic function
\begin{equation}
    \mathcal H
    =
    \mathcal A_+-\mathcal A_-
    +\overline{\mathcal A}_+
    -\overline{\mathcal A}_- .
\end{equation}
Holomorphicity of $\mathcal{A}_{\pm}$ and equations (6.34) and (7.8) of \cite{Corbino:2017tfl} imply
\begin{equation}
    \Delta\mathcal H=0 \,, \qquad \Delta\mathcal G=-4\kappa^2 \,, \qquad
    \nabla\mathcal H\cdot\nabla\mathcal G = -2\mathcal H\kappa^2 \,,
\end{equation}
and hence
\begin{equation}
    \nabla\cdot \left(\mathcal H^{-2}\nabla\mathcal G\right)=0 \,.
\end{equation}
Our functions are therefore related to those of \cite{Corbino:2017tfl} by
\begin{equation}
    h_1^3=-2c^2\mathcal G \,, \qquad h_1h_2=c\,\mathcal H \,.
    \label{eq:D1F1D7-dictionary}
\end{equation}
We have chosen the $\mathfrak B_+$ branch of \cite{Corbino:2017tfl}, for which $\kappa^2>0$, $\mathcal G<0$ and $R<1$; the $\mathfrak B_-$ branch
is related to it by the involution discussed in their equations (7.5)-(7.6).

With the identification \eqref{eq:D1F1D7-dictionary}, the equations \eqref{eq:D1F1D7-system} are precisely reproduced, and direct substitution into equations (5.7), (5.9) and (5.15) of \cite{Corbino:2017tfl} shows that the metric, axion-dilaton and RR and NSNS fields agree.

\subsubsection{D0-F1-D8} 
\label{4.1.4}
For $k=4$ we have
\begin{equation}
    \alpha_1=-\alpha_2=\frac14 \,, \qquad \alpha_3=-\frac32 \,,  \qquad  \alpha_4=-\frac12\,,
\label{eq:D0taxonomyWeights}
\end{equation}
and $\beta_1=7$. The $(z,u)$ spikes therefore correspond to F1-D8 spikes with
\begin{equation}
    z\sim\frac{1}{u^6} \,,
 \label{eq:D0taxonomySpike}
\end{equation}
and an angular $S^7$ surrounding the F1 endpoint on the D8 worldvolume. There is no second family of spikes associated with F1 strings ending on the D0-branes.

We have T-dualized all four $v_i$ directions and, as in Section~\ref{ss:Tdual5}, a uniform RR four-form flux along these directions becomes the Romans mass $F^{(0)}=m$. There is no residual $v$-radial coordinate, so $\beta_2$ no longer labels a second radial Laplacian and the scaling limit leaves a single coordinate, which we denote by $\alpha$. Consequently, the two-dimensional equations \eqref{secondorder3}--\eqref{secondorder2f} cannot be applied directly at $k=4$. The corresponding AdS geometry is a warped $\mathrm{AdS}_2\times S^7\times \text{Line}$, with a scale-invariant dilaton.

After exchanging $z$ with the $\vec v$-independent part of the parent function, $w$, and denoting the latter coordinate by $w$, we write
\begin{equation}
    u=\mu^{1/4}h_1(\alpha)\,, \qquad  z=\mu^{-3/2}h_3(\alpha)\,,  \qquad w=\mu^{-1/2}h_4(\alpha) \,.
\label{eq:D0taxonomyCoordinates}
\end{equation}
Defining
\begin{equation}
    K\equiv-\partial_wz=\mu^{-1}\mathcal K(\alpha) \,  \qquad H\equiv e^{-3A_0}K^{-1/2}=\mu^{-3/2}\mathcal H(\alpha) \,,
\label{eq:D0taxonomyFunctions}
\end{equation}
the conditions that the mixed $d\mu\,d\alpha$ term vanish and that the radial and temporal terms combine into an $\mathrm{AdS}_2$ metric are
\begin{equation}
    \mathcal Hh_1h_1'-2h_4h_4'=0 \,, \qquad  \mathcal K\big(\mathcal Hh_1^2+4h_4^2\big)=16 \,.
\label{eq:D0taxonomyMatching}
\end{equation}
Here a prime denotes differentiation with respect to $\alpha$. Together with the reduced BPS equations, these metric-matching conditions reduce the full scaling problem to a system of ordinary differential equations on the line, rather than the two-dimensional system on $\Sigma$ encountered in the preceding examples. 

The supersymmetric D0-F1-D8 system was analyzed in \cite{Imamura:2001cr}, and its $\mathrm{AdS}_2\times S^7\times I$ scaling solutions were constructed in \cite{Dibitetto:2018gbk}. In Appendix~\ref{sec:D0D8F1} we derive the complete fields and reduced equations from the parent system, give the dictionary to the variables of \cite{Imamura:2001cr}, and implement the AdS scaling limit explicitly.

\subsubsection{AdS$_2 \times S^{3} \times S^{3} \times \Sigma$}

We obtained the AdS$_2\times S^{3+k}\times S^{3-k}\times\Sigma$ solutions for $k=1,2,3$ (and the warped AdS$_2\times S^7\times I$ for $k=4$), so it is natural to expect an AdS$_2\times S^3\times S^3\times\Sigma$ solution at $k=0$. However, \eqref{dilscal} has no solution at $k=0$. A string-frame AdS$_2$ factor requires the coefficient of $dt^2$ to scale as $\mu^2$, while a scale-invariant dilaton requires the exponent in $e^{\Phi}$ to vanish. This gives the incompatible conditions:
\begin{equation}
\alpha_1+\alpha_2=0\,,\qquad \alpha_1+\alpha_2=-2\,.
\end{equation}

At $k=0$ the matching conditions instead reduce to $\alpha_1+\alpha_2=1$, which is the M-theory condition \eqref{scal0}. The corresponding solutions are the AdS$_3\times S^3\times S^3\times\Sigma$ solutions of Section~\ref{ss:Tdual0}, reduced along the spatial Poincar\'e direction $q$ of AdS$_3$. They have a running dilaton, $e^\Phi\sim\mu^{3/2}$, and the string-frame metric is $\mu$ times the AdS$_2\times S^3\times S^3\times\Sigma$ metric. The type IIA background preserves the eight Poincar\'e supercharges but no conformal symmetry.

AdS$_2\times S^3\times S^3$ geometries with a constant dilaton do exist, but they require additional D0-brane charge. Adding a wave along the common direction of the M2-M5-M5$'$ intersection and reducing along it gives the D0-F1-D4-D4$'$ system. Its near-horizon geometry is AdS$_2\times S^3\times S^3\times E^2$ with a constant dilaton \cite{Boonstra:1998yu,Gauntlett:1998kc}. These solutions preserve eight supercharges, with superalgebra $D(2,1;\gamma)$ \cite{Gauntlett:1998kc}, half as many as for $k\ge1$. Since the momentum wave breaks the $(t,q)$ boost invariance of the eleven-dimensional ansatz \eqref{11metric}, they lie outside the class of solutions considered here. 

\subsection{An M-theory uplift}
\label{ss:M-Ads2}

The only new example that has an M-theory uplift comes from taking $k=2$, and hence:
\begin{equation}
\alpha_1 = - \alpha_2  ~=~ \frac{1}{2} \,,
\label{newMalphas}
\end{equation}
The IIA supergravity  configuration is shown in Table~\ref{F1D6D2p} and the M-theory uplift is shown in Table~\ref{M2KKMM2p}.

\begin{table}[h!]
\centering
\renewcommand{\arraystretch}{1.5}
\setlength{\tabcolsep}{10pt}
\begin{tabular}{ |>{\centering\arraybackslash} p{1.5 cm}| | c | c | c | c | c | c | c | c | c | c | c |} 
 \hline
Brane & 0  & 2 & 3 & 4 & 5 & 6 & 7 & 8 & 9  & 10  \\ 
  \hline 
F1  & X & X & $\cdot$& $\cdot$ &  $\cdot$ &  $ \cdot$ &  $\cdot$ &  $\cdot$ &  $\cdot$ &  $\cdot$  \\ 
  \hline 
D6 & X  &  $\cdot$ & X & X & X & X &  X &  X &  $\cdot$ &  $\cdot$ \\ 
  \hline 
D2' & X &  $\cdot$ &  $\cdot$ &  $\cdot$ &  $\cdot$ &  $\cdot$  & $\cdot$  & $\cdot$ & X& X \\ 
 \hline
\end{tabular}
\caption{The F1-D6-D2' brane configuration: X denotes the wrapped directions and $\cdot$ denotes the directions in which the brane is point-like. }
 \label{F1D6D2p} 
\end{table}

\begin{table}[h!]
\centering
\renewcommand{\arraystretch}{1.5}
\setlength{\tabcolsep}{10pt}
\begin{tabular}{ |>{\centering\arraybackslash} p{1.5 cm}| | c | c | c | c | c | c | c | c | c | c | c |} 
 \hline
Brane & 0  & 1  & 2 & 3 & 4 & 5 & 6 & 7 & 8 & 9  & 10  \\ 
  \hline 
M2  & X & X & X & $\cdot$& $\cdot$ &  $\cdot$ &  $ \cdot$ &  $\cdot$ &  $\cdot$ &  $\cdot$ &  $\cdot$  \\ 
  \hline 
KKM & X  & $\star$ &  $\cdot$ & X & X & X & X &  X &  X &  $\cdot$ &  $\cdot$ \\ 
  \hline 
M2' & X & $\approx $ &  $\cdot$ &  $\cdot$ &  $\cdot$ &  $\cdot$ &  $\cdot$  & $\cdot$  & $\cdot$ & X& X \\ 
 \hline
\end{tabular}
\caption{The M2-KKM-M2' brane configuration. The M-theory direction, $x^1 =q$, is the special direction of the KKM resulting from uplifting the D6 branes. Uplifting the D2' branes strings gives rise to M2' branes smeared along the M-theory  direction (the smearing is denoted with $\approx$). The F1 strings uplift to a set of M2 branes that wrap this direction.}
 \label{M2KKMM2p} 
\end{table}

The eleven-dimensional metric is:
\begin{equation}
\begin{aligned}
ds_{11}^2 ~=~  e^{2  A_0}\,  (-\partial_z w )^{\frac{1}{3}}\,\bigg[& -dt^2 +   (-\partial_z w ) \, \Big( dz + (\partial_z w )^{-1}\,  (\partial_u w) du \Big)^2   + (-\partial_z w )^{-1}\,(dx_1 + C_1)^2\\
 & +e^{-3  A_0} \,\Big( (-\partial_z w )^{-\frac{1}{2}}\, (d \vec u \cdot d \vec u+ d\tilde v_3^2+ d\tilde v_4^2)   + (-\partial_z w )^{\frac{1}{2}}\,  (d v_1^2+ d v_2^2 )\Big) \bigg]\,,
\end{aligned}
 \label{11metric4}
\end{equation}
where $C_1$ is the  vector field for the KKM \cite{Lunin:2007ab} and
$u^2=\vec u\cdot\vec u+\tilde v_3^2+\tilde v_4^2$.

In the scaling limit, the uplift maps to the solutions of Section~8 of \cite{Lunin:2007ab} with an additional $U(1)$ isometry. To exhibit the map, recall from \eqref{412def}-\eqref{eq:D2F1D6-system} that $H=h_1h_2$ is harmonic and $U=h_1^2$. On an 
interior patch where $dH\neq0$, we choose conformal coordinates $(x,\rho)$ with $\rho=H>0$. The first-order system \eqref{firstorder1} then gives
\begin{equation}
  dh_4=\frac{1}{\rho}\left(-U_\rho\,dx+U_x\,d\rho\right) \,.
\end{equation}

Writing Lunin's coordinates as $(x_1,x_2,y)=(X,Z,Y)$, the map is
\begin{equation}
  X=\frac{h_4}{4},\qquad Y=\frac{U}{4},\qquad
  Z=-\frac{\psi}{4},\qquad \chi=\phi,\qquad e^D=\rho^2 \,,
\end{equation}
where $\psi=x^1$ is the M-theory circle coordinate in \eqref{11metric4} and $\phi$ is the angular coordinate in the $(v_1,v_2)$ plane. Wherever $dU\neq0$, $(X,Y)$ are local coordinates on $\Sigma$. In these coordinates $D$ is independent of $Z$, and the map gives
\begin{equation}
  D_X\,dY-(e^D)_Y\,dX=2\,dx \,.
\end{equation}
Taking an exterior derivative yields Lunin's reduced Toda equation, $D_{XX}+\partial_Y^2 e^D=0$.

Direct substitution into (8.3) of \cite{Lunin:2007ab} reproduces the eleven-dimensional metric and four-form of our scaling solution.\footnote{There appears to be a factor-of-two typo in (8.3) of \cite{Lunin:2007ab}. The expression for $\widetilde F$ should be multiplied by $1/2$: evaluating the printed expression on the $\mathrm{AdS}_4\times S^7$ solution (8.22)-(8.23) gives twice the magnitude of the flux in (3.1) of the same reference.} Reduction along the additional Killing direction, $Z$, gives the Type-IIA D2-F1-D6 solution of Section~4.1.2.

There are some striking similarities with the AdS$_5 \times S^2 \times S^1  \ltimes S^1 \times \Sigma $ solutions sourced by the  M5-KKM-M5' system and discussed in Section 
\ref{ss:Tdual3} and with the AdS$_3\times S^3\times S^1\ltimes S^1\times\Sigma$ solutions sourced by the D3-KKM-D3' system and discussed in Section \ref{sec:D3D3KKM}: all these systems have log spikes  $w \sim \log(v)$. We will expand on this further in Appendix~\ref{sec:M5KKMM5p} and Appendix~\ref{sec:D3}.

\section{Final comments}
\label{sec:Final}

The only 16-supercharge branes whose near-horizon limit hosts an AdS factor are D3 branes, M2 branes and M5 branes. In this paper we have shown that in 8-supercharge brane intersections, AdS factors are much more common. All 8-supercharge AdS $\times  S\times S \times \Sigma$ solutions come from near-brane limit of such intersections. Conversely, all 8-supercharge Hanany-Witten-type brane intersections except D4-F1-D4 and D4-D2-NS5 have scaling limits in which such  AdS $\times  S\times S \times \Sigma$ solutions emerge and the rich structure of spikes these intersections can have translate to a rich structure of singularities in the Riemann surface $\Sigma$.

There exists of course a large body of work \cite{Boonstra:1998yu,deBoer:1999gea,Wulff:2017zbl,Lozano:2015bra,Dibitetto:2019nyz,Lozano:2021rmk, Conti:2024rwd, Conti:2024rqy, Lozano:2024idt}
constructing AdS $\times  S\times S \times \Sigma$ solutions sourced by 8-supercharge branes smeared on various cycles, which transforms $\Sigma$ into a torus. The smearing erases much of the detail of the intersections, simplifying the equations, and reducing solutions to essentially harmonic functions.  In this paper, we started from the complete and unsmeared M2-M5-M5' system and judiciously chose the T-dualities so as to retain most, if not all, of the details of the dual brane intersections. Perhaps the most remarkable feature of our analysis is that we showed how the BPS equations and solutions for a large range of near-intersection brane geometries emerge from different scaling limits of a single master equation that governs the M2-M5-M5' system.  Indeed, this approach enabled us to derive the BPS equations for eleven distinct and non-trivial classes of  AdS $\times  S\times S \times \Sigma$ solutions. 

As was evident from the results in \cite{Bena:2026vlv}, it can be very useful to know the brane configurations that underlie the AdS $\times  S\times S \times \Sigma$ geometries. In particular, for holographic flows, such knowledge clarifies the encoding of UV data and allows one to determine which portions of the branes dominate the physics of the IR. It also illuminates how the Riemann surface encodes the interconnections and scaling regions of the branes.  We therefore expect that the results presented here will prove similarly useful in probing the physics of much larger classes of AdS geometries. 

The fact that the master equation of the M2-M5-M5' system has many distinct scaling limits, the majority of which reduce to simple linear systems, also raises some interesting questions about the extended range of validity of such solutions. As we saw in Section \ref{ss:metric}, the scaling solutions all have two free parameters, $\alpha_1$ and $\alpha_2$.  In each duality frame, a combination of $\alpha_1$ and $\alpha_2$ is fixed from the requirement that the metric be scale invariant. Another combination  of $\alpha_1$ and $\alpha_2$ is then fixed by requiring the Laplacian operators (\ref{Laps2}) have a form that coincided with the flat Laplacians on the branes in each duality frame. This constraint also typically made the dilaton scale invariant.  If one is simply interested in building solutions, neither of these constraints is necessary: any choice  of $\alpha_1$ and $\alpha_2$ gives rise to cohomogeneity-two supergravity solutions in every duality frame.  The question is whether such solutions are physically interesting. Scale invariance of the metric is certainly natural, but there may be contexts in which one wants the dilaton to scale and one might tolerate deformed Laplacians.

More broadly, we have forced the geometries to have a scaling AdS factor. There are almost certainly classes of scaling geometries that simply have a linear dilaton\footnote{We are grateful to C.~Bachas for suggesting this possibility.}, or other non-AdS scaling, and our paper gives a recipe to solve the Monge-Amp\`ere master equation and construct these scaling geometries explicitly. Furthermore, our analysis reveals that many of our AdS$\times S \times S$ solutions describe conformal defects and conformal boundaries that should exist in non-conformal theories on various branes. The existence of conformal defects and boundaries in non-conformal theories is a rather unusual phenomenon, and describing it holographically would be fascinating.

As we noted in Section \ref{ss:Tdual3}, there also exist AdS$\times S \times S$ solutions, like those of \cite{Gaiotto:2009gz,Lunin:2007mj, Gomis:2007fi}\footnote{These are all analytic continuations of LLM geometries \cite{Lin:2004nb}.} that depend on more than two variables. There should therefore exist larger classes of scaling limits of the master equation that give rise to these solutions, which should allow us to recover these solutions, and it would be extremely interesting to see whether there exist hitherto unknown classes of such  scaling solutions.   We will investigate this possibility in more detail elsewhere.

Going beyond the 8-supercharge brane solutions explored here, there are many physically interesting 4-supercharge brane intersections.  Indeed, as has been observed in \cite{Bena:2023fjx,Bena:2024qed}, it is relatively straightforward to add momentum waves to the M2-M5-M5' system. One can also imagine replacing the $\IR^4$'s by hyper-K\"ahler manifolds.  There are also multiple superposed brane systems which are expected to give rise to AdS geometries.  It would be extremely interesting to extend the analysis here to systems with less supersymmetry \cite{Bena:companion}.

Based on the work presented here, we believe that the unification of supersymmetric AdS $\times  S\times S \times \Sigma$ solutions through the analysis of the complete underlying brane systems will provide powerful new insights into  conformal field theories, conformal boundaries and conformal interfaces. Our methodology certainly has extensive and interesting generalizations. One might also hope that focus on these systems will stimulate new mathematical developments in the solution of the non-linear master equation, (\ref{master}): There is good evidence that solutions can be constructed perturbatively \cite{Lunin:2007mj}, and it would be very interesting to flesh out these ideas both at the mathematical level, in terms of existence, uniqueness and convergence, and at the physical level with some non-trivial examples.



\vspace{.5cm}\noindent {\bf Acknowledgments:} 
We would like to thank Costas Bachas, Nikolay Bobev, Antoine Bourget, Andrea Conti, Andreas Karch, Niall Macpherson, Emil Martinec and Alessandro Tomassielo for helpful comments and interesting discussions. The work of IB and NW was supported in part by the ERC Grant 787320 - QBH Structure. The work of IB and RD was also supported by the John Templeton Foundation Grant 63845\footnote{The opinions expressed in this publication are those of the authors and do not necessarily reflect the views of the John Templeton Foundation.}, and by the ANR Grant BEYONDSUGRA (doi.org/10.67599/ANR-26-CE57-3203). The work of DT is supported by an Azrieli Fellowship awarded by the Azrieli Foundation, by the German Research Foundation through a German-Israeli Project Cooperation (DIP) grant “Holography and the Swampland”, by Carole and Marcus Weinstein through the BGU Presidential Faculty Recruitment Fund, by the VATAT Research Hub in the Field of quantum computing, and by the ERC starting Grant dSHologQI (project number 101117338). The work of NW was also supported in part by the DOE grant DE-SC0011687.  

\appendix

\section{{Degenerate} limits of AdS$_3 \times S^3 \times S^3 \times \Sigma $}
\label{sec:GammaToZero}

In this Appendix we examine  degenerate limits of the scaling  solutions we obtained in 
Sections~\ref{sec:GenRes} and \ref{ss:Tdual0}. In particular, we explore the possibility that when one, or more, of the $\alpha_j$ vanish, the strict scaling behavior  (\ref {coordscales}) may be too restrictive in that one can also allow logarithmic shifts in  the variables and functions with vanishing scaling dimension.

As we will see, the degenerate limits of scaling  solutions will also lead to an interesting connection between the dual CFTs: the large and small $\cN =(4,4)$ superconformal theories in $(1+1)$ dimensions.  

\subsection{The strict scaling limit $(\alpha_1,\alpha_2)=(0,1)$}
\label{sec:Decomp}

We begin by focusing on the strict limit of the M-theory solutions with $\alpha_1=0$ and $\alpha_2=1$ (or vice versa). By strict scaling we mean the power laws in \eqref{coordscales}, so a coordinate of weight zero is invariant under dilatations. This requires  separate analysis because the general treatment of Section~\ref{sec:GenRes} implicitly assumed that the $\alpha_j$ are non-zero. In the scaling limit that would ordinarily yield AdS$_3 \times S^3 \times S^3 \times \Sigma$ with superalgebra $D(2,1; \gamma) \oplus D(2,1; \gamma)$ \cite{Bachas:2013vza}, the limit $\alpha_1 \to 0$ corresponds to $\gamma \to 0$ \cite{Bena:2025hxt}. {Here we keep $u$ finite. In the rotationally invariant solution the second $S^3$ survives as the angular sphere of $\IR^4_{\vec u}$. Section~\ref{ss:ushift} instead takes $u\sim1/\alpha_1$ and realizes the $SO(4)\to ISO(3)$ contraction described in \cite{Bachas:2013vza}. Similarly, the limit $\alpha_1 \to 1$ and $\alpha_2 \to 0$ corresponds to $\gamma \to \infty$ with the roles of the two spheres exchanged.}

Following the scaling analysis of Section~\ref{sec:GenRes} with $\alpha_1 = 0$ and $\alpha_2 =  1$, one immediately finds that $\alpha_3=0,\,\alpha_4=-2$, and $\delta_0=-\frac{1}{4}$.  This means that $(u,z)$ do not scale, and $v$ is the only one of the brane coordinates $(u,v,z)$ that scales.

The metric matching process gives rise to a range of identities.  First one finds:
\begin{equation}
\partial_x h_2~=~ \partial_yh_2~=~ 0\,,
\end{equation}
which means that $h_2$ is a constant. By rescaling the coordinates we can assume without loss of generality that: 
\begin{equation}
h_2~=~1 \quad \Rightarrow \quad v \equiv \mu \,.
\label{h2degen}
\end{equation}
One also obtains:  
\begin{equation}
\label{eq:SolveQh4}
4P_0+\phi=\log(h_2^2) \,, \qquad 
\partial_x h_4 =-\frac{\partial_y h_1}{h_2}\,,\quad \partial_y h_4=\frac{\partial_x h_1}{h_2}\,,\qquad e^{2 P_1(x,y)}=\frac{\partial_xh_3\partial_yh_1-\partial_xh_1\partial_yh_3}{h_2}\,.
\end{equation}
Using (\ref{h2degen}), one obtains:
\begin{equation}
4P_0+\phi~=~0  \,, \qquad 
\partial_x h_4 =-\partial_y h_1 \,,\quad \partial_y h_4= \partial_x h_1 \,,\qquad e^{2 P_1(x,y)}= \partial_xh_3\partial_yh_1-\partial_xh_1\partial_yh_3 \,.
\label{Cauchy-Riemann}
\end{equation}
Thus, the functions $h_1,h_4$ obey the Cauchy-Riemann equations. The scaling (\ref{coordscales}) reduces to
\begin{equation}
u ~=~ h_1(x,y) \,, \qquad v ~\equiv~ \mu  \,, \qquad z ~=~  h_3(x,y) \,, \qquad w ~=~ \mu^{-2} \, h_4(x,y)   \,.
 \label{eq:coordscalesGamma0}
\end{equation}
Complete matching of the metric functions then leads to:
\begin{align} 
    e^{3A_0}&~=~\mu^3\sqrt{\frac{(\partial_xh_1)^2+(\partial_yh_1)^2}{-\partial_x h_1~\partial_y h_3+\partial_xh_3~\partial_y h_1}}\, \label{eq:alpha1 0 eq1} \,, \\
    \partial_u w &~=~~\frac{1}{\mu^2}\left(\frac{\partial_xh_1 \, \partial_xh_3+ \partial_yh_1\,\partial_yh_3}{\partial_xh_3\, \partial_y h_1-\partial_x h_1\, \partial_y h_3}\right)\,, \label{eq:alpha1 0 eq2}\\
    -\partial_z w &~=~\frac{1}{\mu^2}\left(\frac{(\partial_xh_1)^2+(\partial_yh_1)^2}{-\partial_x h_1\partial_y h_3+\partial_xh_3~\partial_y h_1}\right)\,, \label{eq:alpha1 0 eq3}\\
    \partial_v w &~=~- \frac{2\,  h_4( x,y)}{\mu^3}~=~-\frac{2\, w}{v}  \label{eq:alpha1 0 eq4}\,.
\end{align}
It is useful to note that $(u,z)$ do not depend on $\mu$ so that $e^{-2\phi}=-\mu^2\partial_z w=-\partial_z h_4$ and $b= \frac{\partial_u w }{\partial_z w }$ are  $\mu$-independent, and therefore  $\frac{\partial_u w }{\partial_z w }=\frac{\partial_u h_4 }{\partial_z h_4 }$. Hence
\begin{align}
 \label{eq:s5square}
e^{2\phi}   \,d u^2 ~+~ e^{-2\,\phi}  \,\left(   dz ~+~ \frac{\partial_u w }{\partial_z w } du \right)^2
&~=~ \frac{1}{(-   \partial_z h_4)} \,   \,d u^2 ~+~(-   \partial_z h_4) \,\left(   dz ~+~  \frac{\partial_u h_4 }{\partial_z h_4 } \, d u \right)^2  \\
&~=~ \frac{1}{(-   \partial_z h_4)} \, \left(  \,d u^2 ~+~  d h_4^2  \, \right)  \,.\nonumber
\end{align}
Using \eqref{Cauchy-Riemann} and the fact that $h_1$ and $h_4$ are functions of $(x,y)$ obeying the Cauchy-Riemann equations, the matching condition becomes
\begin{equation}
    e^{2 P_1}  \, \left(dx^2 + dy^2 \right)=\left(\partial_xh_3\, \partial_y h_1-\partial_x h_1\, \partial_y h_3  \right)\left(dx^2 + dy^2 \right)\,.
\end{equation}
Rather than solving this matching solution, it is simpler to solve the Monge-Amp\`ere equation directly. Indeed, by the definition $\frac{h_4}{v^2}=w=\partial_zG_0$ and  as a consequence of $(-\partial_z  w)^{\frac{1}{2}} \,e^{-3   A_0}={\cal L}_vG_0=\frac{1}{v^4}$, the BPS equations read: 
\begin{equation}
\partial_z G_0 ~=~ \frac{h_4}{v^2}   \,, \qquad  \mathcal{L}_{v}  G_0  ~=~\frac{1}{v^4}  \,,
 \label{eq:S5BPS}
\end{equation}
for which the general solution is
\begin{equation}
    G_0~=~-\frac{\log v}{2\,v^2}~+~\frac{1}{ v^2}\, A(u, z)~+~B(u)\,, \qquad  h_4 ~=~ \partial_z  A \,,
     \label{eq:s5G0}
\end{equation}
with arbitrary $(A,B)$ at this point, which should solve the Monge-Amp\`ere equation with $\mathcal{L}_u$ the spherically symmetric Laplacian:

\begin{equation}
 0 ~=~    \frac{1}{v^4} \,\left(-1+ ({\cal L}_{u} A)\,(\partial_z^2 A) ~-~ ( \partial_{ u}\, \partial_z A)\cdot  (  \partial_{ u}\, \partial_z A) \right) ~+~ \frac{1}{v^2} \, ({\cal L}_{u} B)\,(\partial_z^2 A) \,.
 \label{eq:S5MongeAmpere}
\end{equation}
Since the two terms scale differently with $\mu=v$, they must vanish independently. By construction $\partial_{zz}A=\partial_z h_4\ne0$ so that $\mathcal{L}_uB=0$, and $B$ is a harmonic function of $u$, which is a gauge artifact and can be set to zero. All the physics is hidden in the function $A$ which solves a two-variable Monge-Amp\`ere equation in the non-scaling coordinates:
\begin{equation}
    1= ({\cal L}_{u} A)\,(\partial_z^2 A) ~-~ ( \partial_{ u}\, \partial_z A)\cdot  (  \partial_{ u}\, \partial_z A) \,.
\end{equation}

Equation \eqref{eq:s5square} suggests using $(h_1,h_4)=(x,y)$ as local coordinateson $\Sigma$, which is equivalent to the observation that we can use $(u,v,w)$ as coordinates instead of $(u,v,z)$. We therefore define the Legendre transform of $A$:
\begin{equation}
p\equiv \partial_z A=h_4\,,\quad\widetilde A ( u, p) ~\equiv~  A ( u, z) ~-~ p \, z \,.
\end{equation}  
Differentiating once more, and using $\partial_p = (\partial_z^2 A)^{-1} \partial_z$ at fixed $\vec u$, one obtains:
\begin{equation}
 \partial_p^2 \widetilde A   ~=~ - \frac{1}{\partial_z^2 A} \,, \qquad   {\cal L}_{u}  \widetilde A \big|_p  ~=~   {\cal L}_{u}  A    ~-~ \frac{( \partial_u \partial_z A)^2}{\partial_z^2 A}   ~=~ \frac{1}{\partial_z^2 A}  \,,
 \label{eq:s5Legendre2}
\end{equation}
where the last equality is the Monge-Amp\`ere equation.  Adding these two equations we find that $\widetilde A$ is harmonic on $\IR^5=\IR^4_u\times \IR$ parametrized by cylindrical coordinates $(u,p)$:
\begin{equation}
\big(   {\cal L}_{u}  ~+~ \partial_p^2 \big) \, \widetilde A  ~=~   0 \,.
 \label{eq:s5Laplace1}
\end{equation}

The function that appears in the metric is
\begin{equation}
\cH (\vec u, p) ~\equiv~   \partial_p^2  \widetilde A   ~=~- \frac{\partial z}{\partial p} \bigg|_{\vec u} ~=~ \frac{1}{(- \partial_z h_4)} ~=~ \frac{1}{v^2 \,(- \partial_z w)}    ~>~ 0   \,,
 \label{eq:s5Hdefn}
\end{equation}
and, since it is a derivative of a harmonic function with respect to a Cartesian coordinate, it is also harmonic:
\begin{equation}
\big(   {\cal L}_{u}  ~+~ \partial_p^2 \big) \, \cH  ~=~   0 \,.
 \label{eq:s5Laplace2}
\end{equation}
Conversely, given a positive harmonic function, $\cH$, on $\IR^5$, one integrates $\partial_p^2  \widetilde A  = \cH$ twice with respect to $p$, fixing the two integration functions of $\vec u$ so that $\widetilde A$ is harmonic.  The solution in the original brane coordinates is then given by $z  = - \partial_p \widetilde A (\vec u, p)$ and $w = p/v^2$.

 The complete map for the metric functions \eqref{11metric} reads, using \eqref{eq:alpha1 0 eq1},  \eqref{eq:alpha1 0 eq3} and \eqref{eq:s5Hdefn}:
\begin{equation}
e^{2A_0} \,=\, v^2 \, \cH^{-\frac{1}{3}} \,, \quad   -\partial_z w \,=\, \frac{1}{v^2 \, \cH} \,, \quad   e^{-A_0}\, (-\partial_z w)^{-\frac{1}{2}}\,=\,   \cH^{\frac{2}{3}} \,, \quad   e^{-A_0}\, (-\partial_z w)^{\frac{1}{2}}\,=\, \frac{1}{v^2} \,  \cH^{-\frac{1}{3}} \,,
 \label{eq:s5metfns}
\end{equation}
so that the metric takes the simple form: 
\begin{equation}
ds_{11}^2 ~=~   \cH^{-\frac{1}{3}} \, \bigg[\,  \frac{dv^2}{v^2} ~+~ v^2 \, \big( -dt^2 + dq^2 \big)  ~+~ d \Omega_3^2 \, \bigg]  ~+~  \cH^{\frac{2}{3}} \, \Big[\,  d \vec u \cdot d \vec u ~+~ dp^2 \, \Big] \,, \qquad \big(   {\cal L}_{u}  + \partial_p^2 \big) \, \cH  ~=~   0 \,,
 \label{eq:s5metric}
\end{equation}
where $d \Omega_3^2$ is the metric on the unit $S^3$ in the $\vec v$ directions. These solutions generalize the smeared solutions of \cite{Boonstra:1998yu,deBoer:1999gea}, which are recovered when $\cH$ is independent of $p$. For these solutions the M2- and M5-branes are taken in their common near-horizon limit, giving rise to the $\AdS_3\times S^3$ factor. The M2-brane harmonic function depends only on the coordinates of $\IR_v^4$, while the M5$'$-brane harmonic function depends only on $\IR_u^4$. The three terms in the potential  \eqref{C3gen} are easily evaluated and lead to: 
\begin{equation}
C^{(3)} ~=~    v^2 \, dt \wedge dq \wedge dp ~+~ 2 \,p \,{\rm Vol}(S^3)  ~-~ \frac{1}{3!}\, \epsilon_{ijk\ell} \,  (\partial_{u_\ell} z) \,  du^i \wedge du^j \wedge du^k \,,
 \label{eq:s5C3}
\end{equation}
and, using $\partial_p z = - \cH$ and ${\cal L}_u z  = \partial_p \cH$, one obtains
\begin{equation}
F^{(4)} ~=~    2\,  dp  \wedge \Big( {\rm Vol}(S^3)  ~-~ {\rm Vol}({\rm AdS}_3) \Big)   ~+~ \star_5 \, d \cH  \,,
 \label{eq:s5F4}
\end{equation}
where $\star_5$ is the Hodge dual for the flat metric on $\IR^4_{\vec u}\times\IR_p$ defined by: 
\begin{equation}
 \star_5 \, d \cH  ~\equiv~  \frac{1}{3!}\, \epsilon_{ijk\ell} \,  (\partial_{u_\ell} \cH) \,  dp \wedge du^i \wedge du^j \wedge du^k  ~+~   (\partial_{p} \cH) \,  du^1 \wedge du^2 \wedge du^3 \wedge du^4\,.
 \label{eq:s5star5}
\end{equation}

The solution given in equations \eqref{eq:s5metric} to \eqref{eq:s5F4} is the first class of small $\cN=(4,4)$ solutions of  \cite{Conti:2024rqy} with a constant function $u_{CM}$.  The dictionary is:
\begin{equation}
u_{CM}  ~=~   1  \,, \qquad h_{CM}  ~=~  \cH  \,, \qquad \rho_{\rm \scriptscriptstyle CM} ~=~   p ~=~ v^2 \, w  \,, \qquad \IR^4_{\rm \scriptscriptstyle CM}  ~=~   \IR^4_{\vec u}  \,,
 \label{eq:s5dict1}
\end{equation}
where $u_{CM}$ and $h_{CM}$ denote the functions called $u$ and $h$ in  \cite{Conti:2024rqy}.

\subsection{Logarithmic scaling limits}
\label{ss:weightzero}

To understand the larger range of possible scaling solutions, one should remember that $G_0$ and $w = \partial_z G_0$ are pre-potentials and that the solutions are expressed in terms of derivatives of these functions.  This means that there are gauge transformations of $G_0$ and $w$ that do not change the solution.  Moreover, there are transformations of $G_0$ and $w$ that amount to simple coordinate transformations, which may also be viewed as pure gauge.  Thus a more general class of scaling supergravity solutions emerges if one imposes scale invariance on $G_0$ and $w$  {\it up to gauge transformations}.   As we will see, this allows additional logarithmic terms in the solutions.

Specifically,  setting $\alpha_1 = 0$ and $\alpha_2 =  1$ in  \eqref{exponents}  gives
\begin{equation}
\alpha_1 ~=~ 0 \,, \qquad \alpha_2 ~=~ 1 \,, \qquad \alpha_3~=~0\,, \qquad \alpha_4~=~-2\,, \qquad \delta_0~=~-\coeff{1}{4} \,.
 \label{eq:s6exponents}
\end{equation}
The strict ``non-scaling'' of $\vec u$ and $z$ can then be extended to include translations along these coordinates. Indeed, we will consider scalings of the form:
\begin{equation}
(t,q) \,\to\,  \lambda^{-1} (t,q)   \,, \quad  v \,\to\,   \lambda  \,v\,, \quad  w \,\to\,   \lambda^{-2}  \,w\,, \quad  z \,\to\, z \,+\, c \, \log \lambda \,,\quad  \vec u \,\to\, \vec u \,+\, \vec c_1 \, \log \lambda  \,,
 \label{eq:s6genscaling}
\end{equation}
for constant $c$ and $\vec c_1$.  We will see that there are two inequivalent classes of such invariance, and they produce all the solutions of \cite{Conti:2024rqy}.  For both scaling behaviors, the non-linear master equation \eqref{master} can be mapped to a linear equation.  

We start by noting  that the metric only depends on the quantities
\begin{equation}
 \nabla_{\vec u} \partial_z G_0\,, \qquad\partial_z^2 G_0\,, \qquad {\cal L}_{v} G_0\,,
 \label{eq:G0dep}
\end{equation}
which means that any shift of the form
\begin{equation}
G_0 ~\to~ G_0 ~+~  \frac{a \, z + b}{v^2} \,,
 \label{eq:G0gauge1}
\end{equation}
for constants $a$ and $b$, leaves the metric invariant.  One might note that the gauge potential (\ref{C3gen}) depends on   $\nabla_{\vec v} \partial_z G_0$, however the field strength only depends on the quantities in (\ref{eq:G0dep}).

There is a scale invariance of the master equation:
\begin{equation}
\vec u \to a^{-1} \vec u\,, \qquad G_0 \to a^{-2} \, G_0 \,,
 \label{eq:G0gauge2}
\end{equation}
that multiplies the metric by a constant and rescales $(t,q)$.

The master equation also has manifest translation invariance in $z$, $\vec u$ and $\vec v$  and a less obvious shear invariance:
\begin{equation}
 z ~\to~  z ~+~ f(\vec u)\,,
 \label{eq:shear}
\end{equation}
with $\mathcal{L}_uf=0$. The metric fibration $( dz + \nabla_{\vec u}w\cdot d\vec u)$ is invariant under this transformation, and the three-form potential (\ref{C3gen}) changes by a locally exact form.

We will continue to assume spherical symmetry in $\vec v$ but in terms of the scale, $\mu$, and the coordinates, $(x,y)$, the ansatz \eqref{coordscales} can be replaced by
\begin{equation}
\vec u \,=\,\vec c_1 \,  \log \mu \,+\, \vec h_1(x,y) \,, \quad v \,=\, \mu \, h_2(x,y) \,, \quad z \,=\,c \,  \log \mu \,+\,  h_3(x,y) \,, \quad w \,=\, \mu^{-2} \, h_4(x,y)   \,.
 \label{eq:s6gencoordscales}
\end{equation}
We  consider two families of scaling solutions:
\begin{itemize}
\item[] Type I scaling is defined by $\vec c_1 =0$, and $\vec u$ is strictly scale invariant.  We will allow $G_0$ to depend upon $\vec u$ and will not impose spherical symmetry.
\item[] Type II scaling has $\vec c_1 \ne 0$, and rather than impose spherical symmetry on  $\vec u$, we will seek solutions that only depend on $u_1$ and are independent of $(u_2,u_3, u_4)$.  
\end{itemize}

One could repeat the metric matching of Sections \ref{ss:metmapping} and \ref{sec:Decomp} with the newly proposed scaling behaviors I and II.  It is, however, much more efficient to start directly from the Monge-Amp\`ere equation. Observe that  $w = \partial_z G_0$ must be a function of weight $-2$, up to gauge transformations. Apart from anomalous terms that can create gauge transformations, this means that the master function must take the form $v^{-2} \tilde G_0$, where $\tilde G_0$ only depends on 
scale-invariant combinations of the coordinates. The reduced master equation involves five variables for unrestricted Type I scaling and two for Type II scaling. In both scaling limits it can be rewritten as a linear equation.  At the end we will identify the AdS$_3$ radial coordinate, $\mu$, and verify the form \eqref{scal11metric1} of the metric.

\subsection{Type I scaling}
\label{ss:zshift}

Here the scaling behavior is $v \to \lambda \, v$, $z \to z + c \log \lambda$, with the coordinates $\vec u$ being inert.  As in Section \ref{sec:Decomp}, there is no reason to impose any symmetry in the $\vec u$-directions, and we will allow the solution to depend non-trivially on all four of these directions.

The scale-invariant combinations of the coordinates are $\vec u$ and
\begin{equation}
\zeta ~\equiv~ z ~-~ c \, \log v \,.
 \label{eq:s6zeta}
\end{equation}
The most general function of weight $-2$ is $v^{-2}$ times a function of $(\vec u, \zeta)$.  However, we can also allow anomalous scaling terms that generate the gauge transformations (\ref{eq:G0gauge1}), which means we can take 
\begin{equation}
    G_0~=~-\frac{\kappa\, \log v}{2\,v^2}~+~\frac{1}{ v^2}\, \cA(\vec u, \zeta) \,, \quad  w ~=~ \frac{1}{ v^2}\,  \partial_\zeta  \cA \,.
     \label{eq:s6G0c}
\end{equation}
Substituting this ansatz into the master equation, one finds that all the terms scale as $v^{-4}$, as they must, and the Monge-Amp\'ere equation becomes
\begin{equation}
 \big({\cal L}_{u} \cA - c^2 \big)\,(\partial_\zeta^2 \cA) ~-~ ( \nabla_{\vec u}\, \partial_\zeta \cA)\cdot  (  \nabla_{\vec u}\, \partial_\zeta \cA)   ~=~    \kappa ~+~ 2 \, c \, \partial_\zeta  \cA  \,.
 \label{eq:s6MAc}
\end{equation}
For $c=0$, $\kappa =1$ this is the Monge-Amp\`ere equation of Section \ref{sec:Decomp}. We proceed exactly as in Section \ref{sec:Decomp}.  The scale-invariant function $v^2 w$ is used as a coordinate instead of $\zeta$, and we perform the corresponding Legendre transformation:
\begin{equation}
p ~\equiv~   \partial_\zeta \cA (\vec u, \zeta) ~=~ v^2 \, w  \,, \qquad \widetilde \cA (\vec u, p) ~\equiv~  \cA (\vec u, \zeta) ~-~ p \, \zeta   \,.
 \label{eq:s6Legendrec}
\end{equation}
Defining
\begin{equation}
\cU(p)  ~\equiv~ \kappa ~+~ 2 \, c \, p \,,
 \label{eq:s6Udefn}
\end{equation}
the master equation becomes the linear equation
\begin{equation}
   {\cal L}_{u} \widetilde \cA  ~+~ \cU(p) \,  \partial_p^2  \widetilde \cA     ~=~    c^2 \,.
 \label{eq:s6Laplacec1}
\end{equation}
For $c=0$ and $\kappa=1$ this is the Laplace equation \eqref{eq:s5Laplace1} on $\IR^5$.  For $c \ne 0$, the fifth direction, $p$, enters with a weight $\cU(p)$ that is linear in $p$. It is convenient to trade $\widetilde \cA$ for the function that will appear in the metric:
\begin{equation}
\cH (\vec u, p) ~\equiv~  \cU \,  \partial_p^2  \widetilde \cA ~-~ c^2  ~=~ -  {\cal L}_{u} \widetilde \cA    \,.
 \label{eq:s6Hdefnc}
\end{equation}
After straightforward manipulations, the Monge-Amp\`ere equation implies that $\cH$ satisfies:
\begin{equation}
\frac{1}{\cU(p)} \,  {\cal L}_{u}  \cH ~+~ \partial_p^2  \cH  ~=~   0 \,.
 \label{eq:s6Laplacec2}
\end{equation}

We can now reconstruct the metric \eqref{11metric}.  From  \eqref{eq:s6G0c} we obtain:
\begin{equation}
  -\partial_z w ~=~ \frac{1}{v^2}\, \frac{\cU}{\cH+ c^2} \,, \qquad    (-\partial_z  w)^{\frac{1}{2}} \,e^{-3   A_0} ~=~\frac{1}{v^4}\, \frac{\cU\, \cH}{\cH+ c^2} \,.
 \label{eq:s6metfnsc}
\end{equation}
Positivity of these two expressions requires $\cU >0$ and $\cH >0$.  Since $d \cU = 2 \, c\, dp$, it is convenient to define $\mu$, which will become the radial coordinate of AdS$_3$:
\begin{equation}
\frac{dv}{v}  ~-~ \frac{c}{\cU}\, dp ~=~ d \log v ~-~ \frac{1}{2}\, d \log \cU ~=~  \frac{d\mu}{\mu}  \,, \qquad  \mu  ~\equiv~ \frac{v}{\sqrt{\cU(p)}} \,.
 \label{eq:s6muc}
\end{equation}
The complete metric is then:
\begin{equation}
\begin{aligned}
ds_{11}^2 ~=~ &  \Delta^{\frac{1}{3}} \,  \frac{\cU^{\frac{2}{3}}}{\cH^{\frac{1}{3}}} \, \bigg[\,  \frac{d\mu^2}{\mu^2} ~+~ \mu^2 \, \big( -dt^2 + dq^2 \big)  ~+~ \frac{1}{\Delta} \, d \Omega_3^2 \, \bigg]  ~+~    \Delta^{\frac{1}{3}} \,  \frac{\cH^{\frac{2}{3}}}{\cU^{\frac{4}{3}}} \, \Big[\, dp^2 ~+~ \cU \,  d \vec u \cdot d \vec u \, \Big] \,, \\
 \Delta ~\equiv~ & 1 ~+~ \frac{c^2}{\cH} \,.
\end{aligned}
 \label{eq:s6metricc}
\end{equation}
{The ratio of the squared radii of $S^3$ and AdS$_3$ is $\Delta^{-1}$. The transverse metric is locally conformal to flat $\IR^5$, since setting $dr\equiv dp/\sqrt{\cU(p)}$ gives $dp^2+\cU(p)\,d\vec u\cdot d\vec u=\cU(p)\,(dr^2+d\vec u\cdot d\vec u)$.} The four-form fluxes are:
\begin{equation}
\begin{aligned}
F^{(4)} ~=~  &   {\rm Vol}({\rm AdS}_3) \wedge d \bigg( 2\, p + \frac{c\, \cU}{\cH}  \bigg)   ~-~ {\rm Vol}(S^3) \wedge d \bigg( 2\, p - \frac{c\, \cU}{\cH + c^2}  \bigg)   \\
& ~+~  \frac{1}{3!}\, \epsilon_{ijk\ell} \,  \frac{1}{\cU} \, (\partial_{u_\ell} \cH) \,  dp \wedge du^i \wedge du^j \wedge du^k  ~+~   (\partial_{p} \cH) \,  du^1 \wedge du^2 \wedge du^3 \wedge du^4 \,,
\end{aligned}
 \label{eq:s6F4c}
\end{equation}
where ${\rm Vol}({\rm AdS}_3)  = \mu\, d\mu \wedge dt \wedge dq$.

Up to the choice of orientations, \eqref{eq:s6metricc},  \eqref{eq:s6F4c} and \eqref{eq:s6Laplacec2} are exactly the metric, the flux and the equation of the first class of small $\cN=(4,4)$ solutions of  \cite{Conti:2024rqy}.  Denoting by $u_{CM}$ and $h_{CM}$ the functions called $u$ and $h$ in  \cite{Conti:2024rqy}, the dictionary is:
\begin{equation}
u_{CM}  ~=~   \cU ~=~ \kappa + 2 \, c \, p  \,, \qquad h_{CM}  ~=~  \cH  \,, \qquad \rho_{\rm \scriptscriptstyle CM} ~=~   p ~=~ v^2 \, w  \,, \qquad \Delta_1 ~=~ \Delta\,, \qquad u_{CM}'  ~=~    2 \, c  \,.
 \label{eq:s6dict1c}
\end{equation}
In \cite{Conti:2024rqy} the function $u_{CM}$ is required to be linear by supersymmetry.  Here we see the origin of this linear function: its slope is the amount by which one translates along the M2 direction when one performs a dilatation, and its constant part is the coefficient of the $v^{-2} \log v$ term in the master function.

\subsection{Type II scaling}
\label{ss:ushift}

Our purpose here is to explore the solutions in which one of the $S^3$'s decompactifies to give solutions based on  AdS$_3 \times S^3 \times T^3 \times \Sigma$.    We start by realizing this as the limit $\alpha_1 \to 0$ of the solutions of Section~\ref{sec:GenRes}, and derive the limiting equations.  We then verify the result by solving the Monge-Amp\`ere equation directly, give the solution and compare it with \cite{Conti:2024rqy}.

As was observed in \cite{Bachas:2013vza}, the limit $\alpha_1 \to 0$ corresponds to a limit in which the radius of one of the $S^3$'s goes to infinity, and the solution becomes independent of these directions.  Here we will describe this by taking the solution to be independent of  $\vec \xi=(u_2,u_3,u_4)$, compactifying these to a $T^3$ and replacing the ``spherically symmetric'' Laplacian by a simple second derivative $\mathcal{L}_u=\partial_{u_1}^2$.  

The appearance of the $\log \lambda$ term can be induced by adding a divergent constant to the function $h_1(x,y)$ so that 
\begin{equation}
h_1 ~=~ \frac{1}{\alpha_1} ~+~ k(x,y) +\mathcal{O}(\alpha_1)  \qquad \Rightarrow \qquad   u ~=~ \mu^{\alpha_1} \, h_1 ~=~ \frac{1}{\alpha_1} ~+~ \log \mu ~+~ k(x,y) ~+~ {\cal O} (\alpha_1) \,,
 \label{eq:s6h1limit}
\end{equation}
as $\alpha_1 \to 0$.  We are thus led to type II scaling with
\begin{equation}
 u_1 \,=\,c_1 \,  \log \mu \,+\, k(x,y) \,, \quad v \,=\, \mu \, h_2(x,y) \,, \quad z \,=\,c \,  \log \mu \,+\,  h_3(x,y) \,, \quad w \,=\, \mu^{-2} \, h_4(x,y)   \,.
 \label{eq:s6gencoordscales2}
\end{equation}
Given that $c_1 \ne 0$, we can use the shear transformation (\ref{eq:shear}), with $f(\vec u)  = - c u_1 /c_1$, to remove the translation along $z$: the new coordinate $z - \frac{c}{c_1} u_1$ is then invariant under \eqref{eq:s6genscaling}.  We can then use the rescaling (\ref{eq:G0gauge2}) to set $c_1 =1$ and so,  without loss of generality, we can take $c=0$ and $c_1 =1$.

Next we take the limit of the first-order system \eqref{firstorder1}.  For $\alpha_2 = 1 - \alpha_1$ the two exponents, $\frac{1-\alpha_2}{\alpha_1}$ and  $\frac{1-\alpha_1}{\alpha_2}$, are both equal to one, and \eqref{hhatdefn} gives $\hat h_3 = h_1^2 \, h_3$ and $\hat h_4 = h_2^2 \, h_4$.  The second line of \eqref{firstorder1} only involves derivatives of $h_1$, and $\partial h_1 = \partial k$, so its limit is immediate.  In the first line, we write  $\alpha_1 \, \partial  \hat h_3 = \alpha_1 \, h_1^2 \, \partial h_3 + 2\, \alpha_1 \, h_1\, h_3\, \partial k$ and divide by $h_1$:  since $\alpha_1 h_1 \to 1$ and $h_3$ stays finite, the first term gives $\partial h_3$ and the second term vanishes.  The system \eqref{firstorder1} therefore becomes
\begin{equation}
\begin{aligned}
  \partial_x    h_3  ~=~ &     \partial_y  h_2  \,, \qquad   \partial_y    h_3  ~=~ -     \partial_x  h_2  \,,   \\
  \partial_x  \hat h_4  ~=~ & h_2  \,    \partial_y  k  \,, \qquad  \partial_y  \hat h_4  ~=~ - h_2    \,    \partial_x  k \,, \qquad  \hat h_4 ~\equiv~ h_2^2 \, h_4 ~=~ v^2 \, w \,,
\end{aligned}
 \label{eq:s6firstorder}
\end{equation}
and the scaling \eqref{coordscales} becomes
\begin{equation}
u_1 ~=~   \log \mu ~+~  k(x,y) \,, \quad v ~=~ \mu \, h_2(x,y) \,, \quad z ~=~   h_3(x,y) \,, \quad w ~=~ \mu^{-2} \, h_4(x,y)   \,,
 \label{eq:s6coordscalesII}
\end{equation}
which is \eqref{eq:s6gencoordscales} with $c_1 =1$ and $c=0$.

The first line of  \eqref{eq:s6firstorder} states that $h_3 + i \, h_2$ is a holomorphic function of $x + i y$.  The integrability conditions of  \eqref{eq:s6firstorder}, which are also the limit of   \eqref{secondorder1b}, are
\begin{equation}
( \partial_x^2    ~+~   \partial_y^2)\,  h_2  ~=~ 0 \,,   \qquad
 \partial_x \big( h_2    \,    \partial_x  k \big)  ~+~  \partial_y \big( h_2  \,    \partial_y  k \big) ~=~ 0  \,.
 \label{eq:s6secondorder}
\end{equation}
We can therefore use $h_2$ and $h_3$ (which are harmonic conjugates) as the coordinates on $\Sigma$:
\begin{equation}
x ~=~ h_3 ~=~ z   \,,   \qquad  y ~=~ h_2 ~\equiv~ \frac{v}{\mu}  \,. \label{eq:s6coordsII}
\end{equation}
From now on we use the coordinates $(y, x)$ on $\Sigma$.  The second equation in \eqref{eq:s6secondorder} then becomes the axially symmetric Laplace equation in three dimensions, in which $y$ is the radial coordinate and $x$ is the coordinate along the axis:
\begin{equation}
\frac{1}{y} \, \partial_y \left( y    \,    \partial_y  k \right)  ~+~  \partial_x^2 \, k   ~=~ 0  \,,
 \label{eq:s6axisym}
\end{equation}
and the second line of \eqref{eq:s6firstorder} reads
\begin{equation}
 \partial_x  \hat h_4  ~=~  y \, \partial_y  k \,, \qquad  \partial_y  \hat h_4  ~=~ - y  \, \partial_x  k \,,
 \label{eq:s6h4hat}
\end{equation}
which determines $\hat h_4 = v^2 w$ in terms of $k$.  The solutions are thus governed by a single function, $k$, that obeys a linear equation.

Finally, we need the limit of the metric functions \eqref{P0P1sol}.  With $\alpha_1 h_1 \to 1$, $\alpha_2 \to 1$ and the coordinates \eqref{eq:s6coordsII}, one has $\nabla h_1 \cdot \nabla h_2 = \partial_y k$ and $|\nabla h_2|^2 =1$, and so
\begin{equation}
e^{4 P_0 + \phi} ~=~  \frac{y\, (1 - y \, \partial_y k)}{(- \partial_y k)} \,, \qquad e^{2 P_1}  ~=~  -\frac{ \partial_y k}{y} \,.
 \label{eq:s6P0P1limit}
\end{equation}
Positivity requires $\partial_y k <0$. 

We now recover the same system of equations directly from the Monge-Amp\`ere equation. As in the previous subsection it is useful to introduce the combinations of the coordinates that are invariant under $v \to \lambda v$, $u_1 \to u_1 + \log \lambda$. They are given by $z$ and:
\begin{equation}
s ~\equiv~  u_1 ~-~ \log v  \,,
\label{eq:s6sdefn}
\end{equation}
and so the master function of weight $-2$ is
\begin{equation}
G_0 ~=~ \frac{1}{v^2} \, g(s,z) \,, \qquad w ~=~ \frac{1}{v^2} \, \partial_z g  \,.
\label{eq:s6G0II}
\end{equation}
The Monge-Amp\`ere equation \eqref{master}  becomes:
\begin{equation}
(\partial_s^2 g)\,(\partial_z^2 g) ~-~ (\partial_s \partial_z g)^2   ~=~     \partial_s^2 g  ~+~ 2 \,  \partial_s g  \,.
 \label{eq:s6MAII}
\end{equation}
This is a Monge-Amp\`ere-like equation in the two variables $(s,z)$.  In Section \ref{ss:zshift} the equation was linearized by using $\partial_\zeta \cA$ as a coordinate, that is, the derivative of the master function with respect to the variable that carries the translation.  The same idea works here.  We define $\rho$ by
\begin{equation}
\rho^2 ~\equiv~ 2\, \partial_s g \,,
 \label{eq:s6hodograph}
\end{equation}
and we use $(\rho, z)$ as the independent variables, and  $s(\rho,z)$ as the unknown function.  Let $\hat h_4 \equiv \partial_z g = v^2 w$.  The identity $d(dg) =0$, with $ds = \partial_\rho s \, d\rho + \partial_z s \, dz$,  gives
\begin{equation}
\partial_\rho \hat h_4 ~=~ - \rho \, \partial_z s \,,
 \label{eq:s6int1}
\end{equation}
and the Monge-Amp\`ere equation then leads to
\begin{equation}
\partial_z \hat h_4 ~=~ 1 ~+~ \rho \, \partial_\rho s \,.
 \label{eq:s6int2}
\end{equation}
The compatibility condition of \eqref{eq:s6int1} and \eqref{eq:s6int2} is:
\begin{equation}
    \partial_\rho ( \rho \, \partial_\rho s) + \rho \, \partial_z^2 s =0\,.
\end{equation}
The function $s(\rho,z)$ obeys the axially symmetric Laplace equation. This reproduces the results obtained from the limit of the M-theory system with $\rho=y$.  Indeed, with $\rho = v/\mu$ and $u_1 = \log \mu + k$, one has
\begin{equation}
s ~=~  u_1 - \log v ~=~  k ~-~ \log \rho \,,
 \label{eq:s6sk}
\end{equation}
and since $\log \rho$ solves  \eqref{eq:s6axisym}, the function $k$ also obeys \eqref{eq:s6axisym}, while \eqref{eq:s6int1} and \eqref{eq:s6int2} become \eqref{eq:s6h4hat}.  One can also check that \eqref{solfns} gives $\mathcal{L}_v G_0=\mu^4(-\partial_{\rho}k)/\left( \rho (1-\rho \partial_{\rho}k \right)$, in agreement with \eqref{eq:s6P0II}. The scale-invariant metric  \eqref{scal11metric2} is:
\begin{equation}
ds_{11}^2 ~=~   e^{\frac{8}{3} P_0} \, \bigg[\,  \frac{d\mu^2}{\mu^2} ~+~ \mu^2 \, \big( -dt^2 + dq^2 \big) ~+~ e^{2 P_1}  \, \big(d\rho^2 + dz^2 \big) \, \bigg] ~+~   e^{-\frac{4}{3} P_0} \,\Big[\, e^{\phi} \, d \vec \xi \cdot d \vec \xi  ~+~ e^{-\phi} \, \rho^2 \, d \Omega_3^2 \, \Big]  \,,
 \label{eq:s6metricIIa}
\end{equation}
where the functions are derived from the pre-potential $G_0$:
\begin{align}
e^{-4 P_0 + \phi} ~=~ &  \frac{(- \partial_\rho k)}{\rho\left( (\partial_\rho k)^2 + (\partial_z k)^2\right) ~-~ \partial_\rho k} \,, \qquad e^{-4 P_0 - \phi} ~=~   \frac{(- \partial_\rho k)}{\rho\left( 1 - \rho \, \partial_\rho k\right)} \,.
 \label{eq:s6P0II}\\
b~=~  & \frac{\partial_{u_1} w }{\partial_z w } ~=~  - \frac{\rho\, \partial_z k}{\rho \left( (\partial_\rho k)^2 + (\partial_z k)^2\right) ~-~ \partial_\rho k}\,.
 \label{eq:s6phibII}\\
     e^{2 P_1}  ~=~ & -\frac{ \partial_\rho k}{\rho} \,,
 \label{eq:s6P1II}
\end{align}

To compare with the results of \cite{Conti:2024rqy}, we define
\begin{equation}
h_{CM}(\rho,z) ~\equiv~ \log \rho ~-~ k (\rho,z)  ~=~ - s ~=~ \log v ~-~ u_1 \,, \qquad \frac{1}{\rho} \, \partial_\rho \big( \rho    \,    \partial_\rho  h_{CM} \big)  ~+~  \partial_z^2 \, h_{CM}   ~=~ 0  \,,
 \label{eq:s6hfrak}
\end{equation}
and
\begin{equation}
\Lambda_0 ~=~ (\partial_z h_{CM})^2 +  (\partial_\rho h_{CM})^2 \,, \qquad \Lambda_1 ~=~  1 - \frac{\partial_\rho h_{CM}}{\rho \, \Lambda_0} \,, \qquad \Lambda_2 ~=~ \frac{\partial_\rho h_{CM}}{\rho \, \Lambda_0} \,, \qquad \Lambda_3 ~=~ \frac{\rho \,\partial_\rho h_{CM} - 1}{\rho^2 \, \Lambda_0} \,.
 \label{eq:s6Lambdas}
\end{equation}
The quantities that enter the metric are then:
\begin{equation}
e^{-4 P_0 + \phi} ~=~   \frac{\Lambda_3}{\Lambda_1} \,, \qquad \rho^2\, e^{-4 P_0 - \phi} ~=~   \frac{\Lambda_3}{\Lambda_2} \,, \qquad e^{2 P_1}  ~=~ \Lambda_0\, \Lambda_3\,, \qquad b ~=~  \frac{\partial_z h_{CM}}{\Lambda_0 \, \Lambda_1}  \,.
 \label{eq:s6dictII}
\end{equation}
The metric  \eqref{eq:s6metricIIa} becomes
\begin{equation}
\begin{aligned}
ds_{11}^2 ~=~ &  \rho^{\frac{2}{3}}\, \bigg(\frac{\Lambda_1 \Lambda_2}{\Lambda_3^2}\bigg)^{\frac{1}{3}}  \, \bigg[\,  \frac{d\mu^2}{\mu^2} ~+~ \mu^2 \, \big( -dt^2 + dq^2 \big) \, \bigg] ~+~  \rho^{\frac{2}{3}}\, \bigg(\frac{\Lambda_1 \Lambda_3}{\Lambda_2^2}\bigg)^{\frac{1}{3}}  \, d \Omega_3^2  \\
&~+~  \rho^{\frac{2}{3}}\, \bigg(\frac{\Lambda_2 \Lambda_3}{\Lambda_1^2}\bigg)^{\frac{1}{3}}  \,d \vec \xi \cdot d \vec \xi     ~+~  \rho^{\frac{2}{3}}\, \Lambda_0\, \big( \Lambda_1 \Lambda_2 \Lambda_3 \big)^{\frac{1}{3}}  \, \big(d\rho^2 + dz^2 \big)   \,,
\end{aligned}
 \label{eq:s6metricII}
\end{equation}
which is precisely the metric of the  AdS$_3 \times S^3 \times T^3 \times \Sigma$ class of  \cite{Conti:2024rqy}.  Positivity of the warp factors in the interior requires $\partial_\rho k <0$.

One finds the four-form fluxes:
\begin{equation}
\begin{aligned}
F^{(4)} ~=~  &   {\rm Vol}({\rm AdS}_3) \wedge \bigg[ \,d \bigg(  \frac{\partial_z h_{CM}}{\Lambda_0 \, \Lambda_3}  \bigg)  +2\,\rho\, \big( \partial_z h_{CM} \, d \rho - \partial_\rho h_{CM} \, d z \big) \bigg]   \\
& ~+~ {\rm Vol}(S^3) \wedge  \bigg[ \,d \bigg(  \frac{\partial_z h_{CM}}{\Lambda_0 \, \Lambda_2} -2\, z \bigg)  -2\,\rho\, \big( \partial_z h_{CM} \, d \rho - \partial_\rho h_{CM} \, d z \big) \bigg]  \\
& ~-~ d \bigg(  \frac{\partial_z h_{CM}}{\Lambda_0 \, \Lambda_1}  \bigg)  \wedge du^2 \wedge du^3 \wedge du^4\,,
\end{aligned}
 \label{eq:s6F4II}
\end{equation}
where ${\rm Vol}({\rm AdS}_3)  = \mu\, d\mu \wedge dt \wedge dq$ and where we recall that $\vec \xi=(u^2,u^3,u^4)$.  This agrees with the four-form of \cite{Conti:2024rqy} up to the choice of orientations of the three factors.  Note that the one-form $\rho\, ( \partial_z h_{CM} \, d \rho - \partial_\rho h_{CM} \, d z )$ is closed precisely because of the Laplace equation \eqref{eq:s6hfrak}.

The dictionary between the brane coordinates and the coordinates of \cite{Conti:2024rqy} is remarkably simple:
\begin{equation}
x_{\rm \scriptscriptstyle CM} ~=~   z \,, \qquad \rho_{\rm \scriptscriptstyle CM} ~=~   \frac{v}{\mu} \,, \qquad  h_{CM} ~=~ \log v ~-~ u_1 \,, \qquad T^3 ~=~ \{ \vec \xi \, \} \,.
 \label{eq:s6dict2}
\end{equation}

This shows that the  AdS$_3 \times S^3 \times T^3 \times \Sigma$ solutions of  \cite{Conti:2024rqy} are the decompactification limit, $\gamma \to 0$, of the scaling solutions of the M2-M5-M5' system.  This is consistent with the observation in  \cite{Conti:2024rqy}  that this class is a limit of the large $\cN=(4,4)$ solutions.


\section{The D4-D6-NS5 scaling solutions in electrostatic variables}
\label{sec:Aharony map}

Section \ref{ss:Tdual3} identified the scale-invariant branch of the D4-D6-NS5 system, characterized by
\begin{equation}
    \alpha_1=2\,, \qquad \alpha_2=1\,,
\end{equation}
and by the linear system
\begin{equation}
    \left(\partial_x^2+\partial_y^2\right)h_2=0\,,
    \qquad \partial_x\left(h_2^{-1}\partial_x h_1\right) + \partial_y\left(h_2^{-1}\partial_y h_1\right)=0\,.
\label{AdS5difeq}
\end{equation}
In this Appendix we show this system contains the AdS$_5$ solutions of \cite{Reid-Edwards:2010vpm, Aharony:2012tz}.  

Since $h_2$ is harmonic we may choose
\begin{equation}
    h_2=y\,.
\end{equation}
The second equation in \eqref{AdS5difeq} then becomes
\begin{equation}
    \partial_x\left(\frac{1}{y}\partial_xh_1\right) + \partial_y\left(\frac{1}{y}\partial_yh_1\right)=0\,.
\label{B2eq}
\end{equation}

For this scaling, one has $\alpha_3=-2$, $\alpha_4=0$,
$\hat h_3=h_1h_3$ and $\hat h_4=h_4$. The first-order equations
\eqref{firstorder1} therefore reduce to
\begin{align}
    2\partial_x(h_1h_3)&=1\,, \qquad \hspace{10pt}2\partial_y(h_1h_3)=0\,,
\label{eq:h3-AdS5}
\\
    \partial_xh_4&=\frac{1}{y}\partial_yh_1\,, \qquad
    \partial_yh_4=-\frac{1}{y}\partial_xh_1\,.
\label{eq:h4-AdS5}
\end{align}
After absorbing an integration constant into $x$,
\eqref{eq:h3-AdS5} gives
\begin{equation}
    x=2h_1h_3\,.
\label{eq:x-h1h3-AdS5}
\end{equation}
Equation \eqref{B2eq} implies that the one-form
\begin{equation}
    -\frac{2}{y}\partial_yh_1\,dx+\frac{2}{y}\partial_xh_1\,dy
     \end{equation}
is closed and therefore locally exact. We may thus define a function $W(x,y)$ through
\begin{equation}
    \partial_xW\equiv-\frac{2}{y}\partial_yh_1\,, \qquad \partial_yW\equiv\frac{2}{y}\partial_xh_1\,.
\label{eq:W-AdS5}
\end{equation}
The factor of two is chosen for later convenience.

The equality of the mixed derivatives of $h_1$ implies that $W$ satisfies the same axisymmetric Laplace equation as the electrostatic potential denoted by $V$ in \cite{Aharony:2012tz}. In general, however, $W$ is not the potential $V$ that reproduces the same supergravity solution. The correct identification is obtained by comparing the metric and dilaton.

Substituting the scaling ansatz into the string-frame metric of Section \ref{ss:Tdual3}, using the three-dimensional metric matching and \eqref{P0P1sol}, gives
\begin{equation}
\begin{aligned}
    ds^2_{\mathrm{IIA,S}}=e^{\frac12(4P_0+\phi)} \left[ds^2_{\mathrm{AdS}_5} -\frac{\partial_yh_1}{2yh_1}(dx^2+dy^2) +e^{-4P_0+\phi}h_1^2d\Omega_2^2+e^{-4P_0-\phi}y^2d\varphi^2 \right]\,,
\end{aligned}
\label{eq:IIA-AdS5-scaling-metric}
\end{equation}
where $P_0$ and $\phi$ are the functions defined in Section~\ref{sec:GenRes}, given explicitly for this system in \eqref{P0P1sol}, and
\begin{equation}
    ds^2_{\mathrm{AdS}_5} = \frac{d\mu^2}{\mu^2} +\mu^2\left( -dt^2+dq^2+d\tilde v_3^2+d\tilde v_4^2 \right)
\label{eq:unit-AdS5-IIA}
\end{equation}
is the unit-radius Poincar\'e metric. The Type-IIA dilaton after the two T-dualities is
\begin{equation}
    e^{\Phi_{\mathrm{IIA}}} = e^{\frac34A_0}(-\partial_z w)^{-\frac58} = e^{P_0+\frac54\phi}\,.
\label{eq:IIA-dilaton-AdS5}
\end{equation}

In the notation of \cite{Aharony:2012tz}, $\dot V\equiv\rho\partial_\rho V$ and $V'\equiv\partial_\eta V$, and the electrostatic equation is
\begin{equation}
    \ddot V+\rho^2V''=0\,.
\label{eq:ABB-Laplace}
\end{equation}
Comparison with the string-frame metric and dilaton in equations~(3.17)-(3.18) of \cite{Aharony:2012tz} gives the dictionary\footnote{%
We use units in which the normalization constant of \cite{Aharony:2012tz} satisfies $4\kappa^{2/3}=1$. Keeping $\kappa$ explicit, the corresponding normalized dictionary is
\begin{equation*}
    \rho=\frac{h_2}{4\kappa^{2/3}}\,, \qquad \eta=\frac{2h_1h_3}{4\kappa^{2/3}}\,, \qquad \dot V=\frac{h_1}{4\kappa}\,, \qquad V'=-\frac{h_4}{\kappa^{1/3}}\,.
\end{equation*}
}
\begin{equation}
    \rho=h_2=y\,, \qquad \eta=2h_1h_3=x\,, \qquad \dot V=2h_1\,, \qquad V'=W=-2h_4\,.
\label{eq:ABB-complete-map}
\end{equation}
The overall normalization of $V$, which drops out of the metric, is fixed by matching the dilaton. The identification $V'=W$ is consistent with \eqref{eq:W-AdS5} and \eqref{eq:ABB-Laplace}, which imply that $V'-W$ is constant; this constant can be removed by adding a term linear in $\eta$ to $V$. The circle angle $\varphi$ in \eqref{eq:IIA-AdS5-scaling-metric} is identified with the coordinate $\chi$ of \cite{Aharony:2012tz}. 

The derivatives appearing in the supergravity fields are mapped according to
\begin{equation}
\begin{aligned}
    \ddot V&=2y\partial_yh_1\,, \qquad \dot V'=2\partial_xh_1\,, \\
    V''&=\partial_xW =-2\partial_xh_4 =-\frac{2}{y}\partial_yh_1\,,
\end{aligned}
\label{eq:ABB-derivative-map}
\end{equation}
and therefore
\begin{equation}
\begin{aligned}
    \tilde\Delta &=(2\dot V-\ddot V)V''+(\dot V')^2 \\
    &=-4\left(2h_1-y\partial_yh_1\right)\partial_xh_4 +4\left(\partial_xh_1\right)^2\,.
\end{aligned}
\label{eq:ABB-Delta-map}
\end{equation}

Finally, the electrostatic potential itself can be reconstructed from the functions of the scaling solution. Using
\eqref{eq:ABB-complete-map}, one has
\begin{equation}
    dV = V'\,d\eta+\frac{\dot V}{\rho}\,d\rho = -2h_4\,dx+\frac{2h_1}{y}\,dy\,.
\label{eq:dV-hi}
\end{equation}
Therefore, we can write
\begin{equation}
    V(x,y) = V_0+ \int \left(-2h_4\,dx+\frac{2h_1}{y}\,dy\right) \,.
\label{eq:V-integrated}
\end{equation}
Direct substitution of the dictionary above into the Type-IIA supergravity fields of \cite{Aharony:2012tz} reproduces our string-frame metric and dilaton, as well as the RR one-form \eqref{C1field} and the RR three-form and NS-NS two-form contained in \eqref{C3uplift} through \eqref{standard-C3-uplift-M5KKM}.


The electrostatic system of \cite{Aharony:2012tz} arises from the Gaiotto-Maldacena class of eleven-dimensional warped AdS$_5$ solutions \cite{Gaiotto:2009gz}. The generic solutions in this class are governed by a function $D(x_1,x_2,y)$ satisfying the non-linear Toda equation
\begin{equation}
    \partial_{x_1}^2 D + \partial_{x_2}^2 D + \partial_y^2 e^D =0 \,.
\label{GMToda}
\end{equation}
Here $y$ is the coordinate of \cite{Gaiotto:2009gz}, equal to $\dot V = 2h_1$ in our variables, not the coordinate $y = h_2$ used above. 

Upon imposing a rotational $U(1)_\beta$ isometry in the $(x_1,x_2)$ plane, the Toda system can be mapped to the axisymmetric Laplace equation used above. Reduction along the $\beta$ circle then gives the massless Type-IIA D4-D6-NS5 system.

\subsection{The M-theory uplift of the D4-D6-NS5 system}
\label{sec:M5KKMM5p}

The D4-D6-NS5 backgrounds discussed above are solutions of massless
Type-IIA supergravity and therefore admit the standard eleven-dimensional
uplift
\begin{equation}
    d\widetilde s_{11}^{\,2}
    = e^{-\frac{2}{3}\Phi}\,ds_{10}^2
    + e^{\frac{4}{3}\Phi}\left(d\psi+C^{(1)}\right)^2\,,
    \label{standard-uplift}
\end{equation}
where $ds_{10}^2$ is the Type-IIA string-frame metric. In the
corresponding decomposition of the three-form potential one has
\begin{equation}
    \widetilde C^{(3)}=C^{(3)}+B^{(2)}\wedge d\psi\,.
    \label{standard-C3-uplift-M5KKM}
\end{equation}
The uplift circle $\psi$ corresponds to the Gaiotto-Maldacena
$U(1)_\beta$ circle, while the angle $\varphi$ corresponds to their
$U(1)_R$ coordinate $\chi$. More precisely, in the normalization
$4\kappa^{2/3}=1$ used here, the eleven-dimensional fields are matched
to (3.12) of \cite{Aharony:2012tz} by
\begin{equation}
    \beta=-2\psi\,,\qquad \chi=\varphi\,.
\end{equation}
Thus the uplift reconstructs the $U(1)_\beta$-invariant sector of the
Gaiotto-Maldacena class.

As illustrated in Table~\ref{M5KKMM5p}, the D6 branes uplift to KK monopoles defining a four-dimensional Taub-NUT space spanned by $(x^2,x^6,x^7,x^8)$, with $x^6$ the Taub-NUT fiber. The D4 branes uplift to M5 branes wrapping the $(x^2,x^6)$ directions, whereas the NS5 branes uplift to M5$'$ branes wrapping the $(x^7,x^8)$ directions. In principle, the latter can be localized along $x^6$, but in the $U(1)_\beta$-invariant uplift considered here they are smeared along this direction.

For the scaling $\alpha_1=2$, $\alpha_2=1$, the eleven-dimensional
metric becomes
\begin{equation}
    d\widetilde s_{11}^2
    = e^{\frac{1}{3}(4P_0-\phi)}
    \bigg[ ds^2_{\text{AdS}_5}
    + e^{-4P_0+\phi}\,h_1^2\,d\Omega_2^2
    + ds_4^2 \bigg]\,,
    \label{11metric5}
\end{equation}
where
\begin{equation}
    ds_4^2 =
    -\frac{\partial_y h_1}{2yh_1}\,(dx^2+dy^2)
    + e^{2\phi}\,(d\psi+C_1\,d\varphi)^2
    + e^{-4P_0-\phi}\,y^2\,d\varphi^2\,,
    \label{4metric1}
\end{equation}
and the RR one-form generated by the two T-dualities is
\begin{equation}
    C^{(1)}=C_1\,d\varphi
    =(v\,\partial_v w)\,d\varphi
    =-\frac{2h_1\,\partial_x h_1}{2h_1-y\,\partial_y h_1}\,
    d\varphi\,.
    \label{C1field}
\end{equation}
Note that for this scaling, $w$, and hence $C_1$, are independent of
$\mu$.

The complete eleven-dimensional three-form potential can then be
written as
\begin{equation}
    \widetilde C^{(3)}
    =\left(-2\,u^3\,e^{-3A_0}(-\partial_z w)^{-\frac12}\,d\varphi
    +(\partial_z w)^{-1}(u^2\partial_u w)\,d\psi\right)
    \wedge\sin\theta\,d\theta\wedge d\phi\,.
    \label{C3uplift}
\end{equation}
In deriving the first term, we compute the ten-dimensional Hodge dual
of the field strength $F^{(6)}$ generated by the two T-dualities and
use the scaling relations to integrate the resulting RR four-form
field strength. The compact expression \eqref{C3uplift} therefore
applies to the scaling sector.


\section{D3 branes in Taub-NUT: the unsmeared solution and its scaling limit}
\label{sec:D3}

The D3-D3$'$-KKM backgrounds of Section~\ref{sec:D3D3KKM} are solutions of Type-IIB supergravity with a constant dilaton and a single, self-dual, five-form flux. The KK monopoles are pure geometry already in ten dimensions, so this frame plays for the D3 branes the same role that the M-theory uplift of Appendix~\ref{sec:M5KKMM5p} plays for the D4 branes: The spikes simply become D3 branes wrapping holomorphic two-cycles in a Taub-NUT space with fiber $\psi$ and $\IR^3$ spanned by $(z,v_1,v_2)$. The D3 branes wrap $S^1_\psi$ and extend along the positive $z$ direction. The D3$'$ branes are smeared along $\psi$ and extend along $v_1$ and $v_2$.

In this section we first show how the ten-dimensional fields arise directly from the parent M2-M5-M5$'$ solution. We then write the unsmeared solution, in which the D3 and D3$'$ branes are parts of a single D3 brane wrapping a holomorphic curve in Taub-NUT. Finally, we analyze the scaling geometry, and show that it is, locally, the $U(1)$-invariant sector of the bubbling geometries of half-BPS surface operators in $\mathcal N=4$ super-Yang-Mills \cite{Gomis:2007fi}.

\subsection{The scaling limit}

The scaling limit that we need to take to arrive to the AdS$_3\times S^3 \times S^1 \ltimes S^1 \times \Sigma$ geometry is more subtle than the other scaling limits in Section \ref{sec:Tduals}. From \eqref{betares}, we find that $\beta_1=3$, consistent with the four-dimensional Laplacian ${\cal L}_u$, but $\beta_2$ is undetermined. {Here $\beta_2=1$, since the remaining $v$-space is two-dimensional.} As in Appendix~\ref{sec:GammaToZero}, $\alpha_2=0$ lies outside the general analysis of Section~\ref{sec:GenRes}, which implicitly assumes that the $\alpha_j$ are non-zero, and the master equation has to be reduced directly. Since $w$ has weight $\alpha_4=0$, it may shift under the scaling, as in the logarithmic scaling limits of Section~\ref{ss:weightzero}, and indeed only derivatives of $w$ enter \eqref{D3:metric}--\eqref{D3:C4}. The scaling is therefore
\begin{equation}\label{D3:scaling}
(t,q)\to\lambda^{-1}(t,q),\qquad u\to\lambda\,u,\qquad v\to v,\qquad z\to\lambda^{-2}z,\qquad w\to w+2\ell\log\lambda \,,
\end{equation}
where the coefficient of the shift has been fixed by matching to the Taub-NUT function along the D3 branes, $w\simeq-\ell\log(2z)$ for $v\ll z$.

The master function that transforms covariantly under \eqref{D3:scaling}, $G_0\to\lambda^{-2}(G_0+2\ell z\log\lambda)$ (the extra term is linear in $z$, so it only shifts $w$ by a constant, which does not affect the fields), is
\begin{equation}\label{D3:G0}
G_0=u^{-2}F(v,X)+2\ell\,z\log u ,\qquad X\equiv u^2z .
\end{equation}
Substituting into \eqref{master} one finds, identically,
\begin{equation}
u^2\Big[{\cal L}_vG_0-({\cal L}_uG_0)(\partial_z^2G_0)+(\partial_u\partial_zG_0)^2\Big]={\cal L}_vF+4\ell X\,\partial_X^2F+4\ell^2 ,
\end{equation}
so the master equation becomes the \emph{linear} equation
\begin{equation}\label{D3:lin}
{\cal L}_vF+4\ell X\,\partial_X^2F=-4\ell^2 ,
\end{equation}
and the fields are
\begin{gather}
w=\partial_XF+2\ell\log u,\qquad -\partial_z w=-u^2\partial_X^2F,\qquad C_1=v\,\partial_v\partial_XF,\nonumber\\
\frac{\partial_u w}{\partial_z w}=\frac{2X\partial_X^2F+2\ell}{u^3\,\partial_X^2F},\qquad e^{-3A_0}(-\partial_z w)^{-\frac12}=\frac{2\ell\,(2X\partial_X^2F+2\ell)}{u^4\,\partial_X^2F}.\label{D3:fieldsF}
\end{gather}
Introducing $(x,y)$ through $X=\ell x^2$, $v=y$, and writing $F=4\ell^2\tilde F(x,y)$, we define
\begin{equation}
\mathcal G\equiv\frac1x\,\partial_x\tilde F=\frac{\partial_XF}{2\ell} \,.
\end{equation}
Equation \eqref{D3:lin} then gives
\begin{equation}
    \left(\partial_y^2+\frac1y\partial_y\right)\tilde F=-1-x\,\partial_x\mathcal G\,.
\label{AppDextra1}
\end{equation}
Differentiating with respect to $x$ and using $\partial_x\tilde F=x\mathcal G$, we find that $\mathcal G$ obeys the Laplace equation on $\mathbb R^2\times\mathbb R^2$ for functions of the two radii $x$ and $y$:
\begin{equation}\label{D3:harm}
\partial_x^2\mathcal G+\frac1x\,\partial_x\mathcal G+\partial_y^2\mathcal G+\frac1y\,\partial_y\mathcal G=0 ,
\end{equation}
and only $\mathcal G$ enters the fields. In the notation \eqref{coordscales} the coordinates $(x,y)$ on $\Sigma$ are simply
\begin{equation}\label{D3:h}
h_1=2\ell x,\qquad h_2=y,\qquad h_3=\frac1{4\ell},\qquad h_4=2\ell\big(\mathcal G+\log2\ell x\big),\qquad w=h_4+2\ell\log\mu ,
\end{equation}
that is, $\mu=(4\ell z)^{-1/2}$ and $x=u\,(z/\ell)^{1/2}$: the curves of constant $x$  on $\Sigma$ are the spikes caused by D3 branes ending on a point in the $\IR^4$ KKM worldvolume, with profile $u^2z=$ constant.

Up to the exchange of $\vec u$ and $\vec v$, the exponents \eqref{D3:alpha1}-\eqref{D3:alpha2} are those of the decompactification limit we study in Appendix ~\ref{sec:GammaToZero}. In fact, \eqref{D3:scaling} is the image of the Type I scaling of Section~\ref{ss:zshift} ($\vec c_1=0$ in \eqref{eq:s6genscaling}) under the democracy between the $\vec u$ and $\vec v$ directions discussed below \eqref{C3gen}: the Legendre transformation in which $w$ becomes a coordinate, combined with the relabeling $(\vec u,z)\leftrightarrow(\vec v,w)$ and $G_0\to zw-G_0$, maps the master equation \eqref{master} to itself. In the D3-D3'-KKM solution it is therefore $w$, rather than $z$, that shifts, and the scale-invariant variable $X=u^2z$ plays the role of $p=v^2w$. Indeed, \eqref{D3:G0} is the image of the Legendre transform of \eqref{eq:s6G0c}, and \eqref{D3:lin} is \eqref{eq:s6Laplacec1} with ${\cal L}_u\to{\cal L}_v$, $p\to X$, $\widetilde\cA\to-F$, $c=2\ell$ and $\kappa=0$. Since the variable $X$ is built from $z$ (see equation \eqref{D3:G0}) on which $G_0$ depends, the linear equation arises here without a Legendre transformation.

As we will see in  Section~\ref{sec:D3GM}, the resulting AdS$_3\times S^3\times S^1\ltimes S^1\times\Sigma$ solutions are, locally, the $U(1)$-invariant sector of the bubbling geometries of half-BPS surface operators in $\mathcal N=4$ super-Yang-Mills \cite{Gomis:2007fi}.

\subsection{Mapping to D3-D3$'$-KKM}
\label{sec:D3map}

We start from the special form of \eqref{11metric} in which the solution is spherically symmetric in $\vec u\in\mathbb R^4$ and depends on $\vec v$ only through $v=(v_1^2+v_2^2)^{1/2}$:
\begin{equation}\label{D3:11d}
\begin{aligned}
ds^2_{11}&=e^{2A_0}\Big[-dt^2+dq^2+(-\partial_z w)\big(dz+(\partial_z w)^{-1}(\partial_u w)\,du\big)^2\Big]\\
&\quad+e^{-A_0}\Big[(-\partial_z w)^{-\frac12}\big(du^2+u^2d\Omega_3^2\big)+(-\partial_z w)^{\frac12}\big(dv^2+v^2d\phi^2+d\lambda_1^2+d\lambda_2^2\big)\Big],
\end{aligned}
\end{equation}
with $(\lambda_1,\lambda_2)\equiv(v_3,v_4)$, and with the three-form potential \eqref{C3gen},
\begin{equation}\label{D3:C3}
C^{(3)}=-e^0\wedge e^1\wedge e^2+(\partial_z w)^{-1}(u^3\partial_u w)\,{\rm vol}_{S^3}+(v\,\partial_v w)\,d\phi\wedge d\lambda_1\wedge d\lambda_2 ,
\end{equation}
where ${\rm vol}_{S^3}$ is the volume form of the unit three-sphere with the orientation induced by \eqref{C3gen}. We dimensionally reduce on $\lambda_2$, which gives the Type-IIA D2-NS5-D4 system
\begin{gather}
\begin{aligned}
ds^2_{IIA}&=e^{\frac32A_0}(-\partial_z w)^{\frac14}\Big[-dt^2+dq^2+(-\partial_z w)\big(dz+(\partial_z w)^{-1}(\partial_u w)\,du\big)^2\Big]\\
&\quad+e^{-\frac32A_0}(-\partial_z w)^{-\frac14}\Big[du^2+u^2d\Omega_3^2+(-\partial_z w)\big(dv^2+v^2d\phi^2+d\lambda_1^2\big)\Big],
\end{aligned}\nonumber\\[2pt]
e^\Phi=e^{-\frac34A_0}(-\partial_z w)^{\frac38},\qquad B^{(2)}=(v\,\partial_v w)\,d\phi\wedge d\lambda_1,\nonumber\\
C^{(3)}=-e^0\wedge e^1\wedge e^2+(\partial_z w)^{-1}(u^3\partial_u w)\,{\rm vol}_{S^3},\label{D3:IIA}
\end{gather}
 with $e^0,e^1,e^2$ the frames \eqref{11frames}. 

T-dualizing along $\lambda_1$, we obtain $e^{2\Phi_{\rm IIB}}=e^{2\Phi_{\rm IIA}}/g^{\rm IIA}_{\lambda_1\lambda_1}=1$. With the orientation of $\psi$ chosen as in \eqref{D3:metric}, the NSNS two-form gives the fiber one-form $d\psi+v\,\partial_v w\,d\phi$. The RR T-duality rule maps $dC^{(3)}_{\rm IIA}$ to the part of $F^{(5)}$ with a leg along this one-form. Self-duality then gives
\begin{equation}
    F^{(5)}
    =(1+\star_{10})\Big[(d\psi+v\,\partial_v w\,d\phi)
    \wedge dC^{(3)}_{\rm IIA}\Big]
    =(1+\star_{10})\,dC^{(4)}\,,
\end{equation}
where $C^{(4)}$ is given by \eqref{D3:C4}. The components of
$dC^{(4)}$ and $\star_{10}dC^{(4)}$ with a fiber leg come from the
electric term in $dC^{(3)}_{\rm IIA}$ and the magnetic term
$d(u^3\partial_u w/\partial_z w)\wedge{\rm vol}_{S^3}$, respectively.
This reproduces the fields of Section~\ref{sec:D3D3KKM}.

\subsection{The unsmeared solution: D3 branes on holomorphic curves in Taub-NUT}
\label{sec:D3unsmeared}

As in Appendix~\ref{sec:M5KKMM5p}, the D3 and D3$'$ branes of Table~\ref{tab:D3D3KKM} can be viewed as parts of a single D3 brane wrapping a holomorphic curve in Taub-NUT. To make this manifest, we use the democracy between the $\vec u$ and $\vec v$ directions discussed below \eqref{C3gen}: we Legendre-transform with respect to $z$, so that $w$ becomes a coordinate,
\begin{equation}\label{D3:Legendre}
\mathcal K(w,u,v)\equiv G_0-z\,w,\qquad \partial_w\mathcal K=-z,\qquad \partial_u\mathcal K=\partial_uG_0,\qquad \partial_v\mathcal K=\partial_vG_0 ,
\end{equation}
and we introduce the complex coordinates
\begin{equation}\label{D3:Z}
Z_1\equiv w-i\psi,\qquad Z_2\equiv v\,e^{i\phi}=v_1+iv_2 .
\end{equation}
In the coordinates $(w,u,v)$ the fibration $dz+(\partial_z w)^{-1}(\partial_u w)du$ has no component along $du$ and the solution \eqref{D3:metric}--\eqref{D3:C4} takes the form
\begin{gather}
ds^2_{IIB}=H^{-\frac12}\Big[-dt^2+dq^2+h_{m\bar n}\,dZ^m d\bar Z^{n}\Big]+H^{\frac12}\big(du^2+u^2d\Omega_3^2\big),\label{D3:Kmetric}\\
C^{(4)}=H^{-1}\,dt\wedge dq\wedge J,\qquad J=-\tfrac i2\,h_{m\bar n}\,dZ^m\wedge d\bar Z^{n},\label{D3:KC4}\\
h_{m\bar n}=4\,\partial_m\partial_{\bar n}\mathcal K,\qquad H=\det h_{m\bar n}=e^{-3A_0}(-\partial_z w)^{-\frac12}.\label{D3:KH}
\end{gather}
The four-dimensional metric, $h$, is Kähler, and the master equation, \eqref{master}, becomes a complex Monge-Amp\`ere equation with a Laplacian in the transverse $\mathbb R^4$,
\begin{equation}\label{D3:MA}
\mathcal L_u\mathcal K+\det\big(4\,\partial\bar\partial\mathcal K\big)=0 .
\end{equation}
More precisely, $\mathcal L_u\mathcal K+\det h=\big[(\mathcal L_uG_0)(\partial_z^2G_0)-(\partial_u\partial_zG_0)^2-\mathcal L_vG_0\big]/\partial_z^2G_0$ identically. 

The explicit components of the four-dimensional metric are derivatives of  $\mathcal K(w,u,v)$ 
\begin{equation}
    h_{1\bar1}=\partial_w^2\mathcal K, ~~~~ h_{2\bar2}=\mathcal L_v\mathcal K,~~~~h_{1\bar2}=e^{i\phi}\partial_w\partial_v\mathcal K\,,
\end{equation}
and the dictionary with the metric functions in Section~\ref{sec:D3D3KKM} is $-\partial_z w=1/\partial_w^2\mathcal K$ and $C_1=-v\,\partial_w\partial_v\mathcal K/\partial_w^2\mathcal K$. 

Written in this form, nothing requires the solution to be independent of $\psi$, or of $\phi$. For any $\mathcal K(Z,\bar Z,u)$ that satisfies \eqref{D3:MA}, the fields \eqref{D3:Kmetric}--\eqref{D3:KH} solve the IIB equations of motion. These are the geometries produced by webs of D3 branes found by Lunin \cite{Lunin:2008tf} (his equations (5.8)-(5.9), with $K=2\mathcal K$ and $g_{m\bar n}=h_{m\bar n}/2$), here with the asymptotics of Taub-NUT rather than of $\mathbb C^2$.

Under the scaling \eqref{D3:scaling}, $Z_1\to Z_1+2\ell\log\lambda$ and $\mathcal K\to\lambda^{-2}\mathcal K$, so a localized D3$'$ brane at $Z_1=Z_1^{(0)}$ is not scale invariant. The scaling solutions of Section~\ref{sec:D3D3KKM} are the $U(1)_\psi\times U(1)_\phi$-invariant scaling solutions of \eqref{D3:MA}. Solutions of \eqref{D3:MA} that break $U(1)_\phi$ are excluded by the radial ansatz \eqref{v-def} but not by \eqref{D3:MA}, and we expect them to contain the remaining surface-operator geometries of \cite{Gomis:2007fi}.

\subsection{The scaling geometry}
\label{sec:D3scaling}

We now impose the scaling \eqref{D3:alpha1}--\eqref{D3:alpha2}, with the master function \eqref{D3:G0} and the coordinates \eqref{D3:h}. Defining
\begin{equation}\label{D3:SC}
\mathcal S\equiv-1-x\,\partial_x\mathcal G,\qquad \hat C\equiv y\,\partial_y\mathcal G,\qquad \psi\equiv2\ell\,\hat\psi ,
\end{equation}
so that $\hat\psi\sim\hat\psi+2\pi/k$, the functions of Section~\ref{sec:D3D3KKM} are
\begin{equation}\label{D3:fieldsS}
-\partial_z w=\frac{u^2(1+\mathcal S)}{x^2},\qquad \frac{\partial_u w}{\partial_z w}=\frac{2\ell\,x^2\mathcal S}{u^3(1+\mathcal S)},\qquad e^{-3A_0}(-\partial_z w)^{-\frac12}=\frac{4\ell^2x^2\mathcal S}{u^4(1+\mathcal S)},\qquad C_1=2\ell\,\hat C ,
\end{equation}
and the metric \eqref{D3:metric} becomes
\begin{gather}
ds^2_{IIB}=2\ell\Big[x\sqrt{\tfrac{1+\mathcal S}{\mathcal S}}\;ds^2_{AdS_3}+x\sqrt{\tfrac{\mathcal S}{1+\mathcal S}}\;d\Omega_3^2+ds_4^2\Big],\qquad ds^2_{AdS_3}=\frac{d\mu^2}{\mu^2}+\mu^2\big(-dt^2+dq^2\big),\label{D3:ads3}\\
ds_4^2=\mathcal V\big(dx^2+dy^2+y^2d\phi^2\big)+\mathcal V^{-1}\big(d\hat\psi+\hat C\,d\phi\big)^2,\qquad \mathcal V\equiv\frac{\sqrt{\mathcal S(1+\mathcal S)}}{x}.\label{D3:ds4}
\end{gather}
The metric is regular where $\mathcal S>0$. The four-form \eqref{D3:C4} becomes
\begin{equation}\label{D3:C4scal}
C^{(4)}=4\ell^2\Big[\frac{\mu x^2}{\mathcal S}\,dt\wedge dq\wedge d\mu\wedge\big(d\hat\psi+\hat Cd\phi\big)-\mu^2\,dt\wedge dq\wedge\Big(x\,dx\wedge\big(d\hat\psi+\hat Cd\phi\big)+(1+\mathcal S)\,y\,dy\wedge d\phi\Big)\Big],
\end{equation}
whose field strength is invariant under the AdS$_3$ isometries because the two-form multiplying $\mu^2dt\wedge dq$ is closed by \eqref{D3:harm}. The magnetic part of $F^{(5)}$ is ${\rm vol}_{S^3}\wedge d\Lambda$, with
\begin{gather}
\Lambda=4\ell^2\Big[-\frac{x^2\mathcal S}{1+\mathcal S}\big(d\hat\psi+\hat Cd\phi\big)+\big(x^2\hat C-2y\,\partial_y\tilde F\big)d\phi\Big],\label{D3:Lambda}\\
d\big(x^2\hat C-2y\,\partial_y\tilde F\big)=x^2y\,\partial_x\partial_y\mathcal G\,dx+y\big(2+x\partial_x\mathcal G-x^2\partial_x^2\mathcal G\big)dy ,\nonumber
\end{gather}
where the second line follows from $\partial_x\tilde F=x\mathcal G$ and \eqref{AppDextra1}.

The four-dimensional metric \eqref{D3:ds4} has the appearance of a deformation of a Gibbons-Hawking metric with fiber $d\hat\psi+\hat Cd\phi$: in the flat three-dimensional metric $dx^2+dy^2+y^2d\phi^2$, with the orientation $y\,dx\wedge dy\wedge d\phi$, the one-form $\hat C d\phi$ obeys
\begin{equation}\label{D3:GH}
d\big(\hat C\,d\phi\big)=\frac1x\,\star_3\,d\mathcal S ,
\end{equation}
which is equivalent to \eqref{D3:harm}.

\subsection{The map to the bubbling geometries of surface operators}
\label{sec:D3GM}

The D3$'$ branes of Table~\ref{tab:D3D3KKM} intersect the D3 branes along $\mathbb R^{1,1}$, and such intersections create surface operators in the $\mathcal N=4$ super-Yang-Mills theory on the D3 branes \cite{Constable:2002xt,Drukker:2008wr}. The supergravity duals of half-BPS surface operators were constructed in \cite{Gomis:2007fi}, as an analytic continuation of the LLM geometries \cite{Lin:2004nb}. Their metric is
\begin{equation}\label{D3:GMmetric}
ds^2=\tilde y\sqrt{\tfrac{2z_{\rm GM}+1}{2z_{\rm GM}-1}}\,ds^2_{AdS_3}+\tilde y\sqrt{\tfrac{2z_{\rm GM}-1}{2z_{\rm GM}+1}}\,d\Omega_3^2+\frac{2\tilde y}{\sqrt{4z_{\rm GM}^2-1}}\big(d\chi+V\big)^2+\frac{\sqrt{4z_{\rm GM}^2-1}}{2\tilde y}\big(d\tilde y^2+d\tilde x_id\tilde x_i\big),
\end{equation}
where the function $z_{\rm GM}$ and the one-form $V$ depend on $(\tilde x_1,\tilde x_2,\tilde y)$ and obey
\begin{equation}\label{D3:GMeqs}
\partial_{\tilde x_i}\partial_{\tilde x_i}z_{\rm GM}+\tilde y\,\partial_{\tilde y}\big(\tilde y^{-1}\partial_{\tilde y}z_{\rm GM}\big)=0\,,\qquad dV=\tilde y^{-1}*_3dz_{\rm GM}\,,
\end{equation}
with $*_3$ the Hodge dual in the flat metric $d\tilde y^2+d\tilde x_id\tilde x_i$. In our RR normalization, the five-form is\footnote{This expression is four times the five-form in (B.1)
of \cite{Gomis:2007fi}.}
\begin{equation}\label{D3:GMF5}
\begin{aligned}
F^{(5)}=&\;\tfrac14\Big\{d\Big[\tilde y^2\,\tfrac{2z_{\rm GM}+1}{2z_{\rm GM}-1}\,(d\chi+V)\Big]-\tilde y^3*_3d\Big(\tfrac{z_{\rm GM}+\frac12}{\tilde y^2}\Big)\Big\}\wedge{\rm vol}_{AdS_3}\\
&-\tfrac14\Big\{d\Big[\tilde y^2\,\tfrac{2z_{\rm GM}-1}{2z_{\rm GM}+1}\,(d\chi+V)\Big]-\tilde y^3*_3d\Big(\tfrac{z_{\rm GM}-\frac12}{\tilde y^2}\Big)\Big\}\wedge{\rm vol}_{S^3}\,.
\end{aligned}
\end{equation}

The scaling geometry \eqref{D3:ads3}--\eqref{D3:ds4} has exactly this form. The two metrics agree term by term with the identifications
\begin{equation}\label{D3:GMdict}
\tilde y=2\ell x,\qquad \tilde x_1+i\tilde x_2=2\ell y\,e^{i\phi},\qquad \chi=\hat\psi,\qquad V=\hat C\,d\phi,\qquad z_{\rm GM}=\mathcal S+\tfrac12=-x\,\partial_x\mathcal G-\tfrac12 .
\end{equation}
The second equation in \eqref{D3:GMeqs} is then \eqref{D3:GH}, while the first is obtained by acting with $x\partial_x$ on \eqref{D3:harm}, since $x\partial_x$ maps solutions of the Laplace equation on $\mathbb R^2\times\mathbb R^2$ that depend only on the two radii to solutions of the LLM-type equation in \eqref{D3:GMeqs}. Using these equations one also finds that the electric part of the five-form, $dC^{(4)}$ with $C^{(4)}$ given by \eqref{D3:C4scal}, and its magnetic part, ${\rm vol}_{S^3}\wedge d\Lambda$ with $\Lambda$ given by \eqref{D3:Lambda}, reproduce \eqref{D3:GMF5}, up to the overall normalization and the choice of orientation.

Conversely, given a solution of \eqref{D3:GMeqs} that is invariant under rotations of the $(\tilde x_1,\tilde x_2)$ plane, the last relation in \eqref{D3:GMdict} can be integrated to a solution, $\mathcal G$, of \eqref{D3:harm}, unique up to the addition of a constant and of $b\log y$. The latter shifts $\hat C$ by the constant $b$, and is undone by the coordinate change $\hat\psi\to\hat\psi-b\,\phi$. Hence the scaling solutions of the D3-D3$'$-KKM system are, locally, the $U(1)$-invariant sector of the solutions of \cite{Gomis:2007fi}, in which this $U(1)$ is the rotation of the $(\tilde x_1,\tilde x_2)$ plane, that is, the rotation of the $(v_1,v_2)$ plane of Table~\ref{tab:D3D3KKM}. The solutions of \cite{Gomis:2007fi} that break this symmetry are excluded by the radial Ansatz \eqref{v-def}, but they preserve the isometry along the fiber $\chi=\hat\psi$ of the KK monopoles, and we expect them to arise as scaling solutions of the unsmeared system \eqref{D3:MA}.

The D3-D3$'$-KKM system thus does for the solutions of \cite{Gomis:2007fi} what the D4-D6-NS5 system does, in Appendix~\ref{sec:Aharony map} and Appendix~\ref{sec:M5KKMM5p}, for the Gaiotto-Maldacena solutions.

\section{The D5-D7-NS5 scaling solutions in electrostatic variables}
\label{sec:D5D7NS5-electrostatic}

Section \ref{ss:Tdual4} identified the scale-invariant branch of the D5-D7-NS5 system, characterized by
\begin{equation}
    \alpha_1=3\,, \qquad \alpha_2=1\,,
\label{eq:ads6-scaling}
\end{equation}
and by the linear system
\begin{equation}
    \left(\partial_x^2+\partial_y^2\right)h_2=0\,, \qquad \partial_x\left(h_2^{-2}\partial_xh_1\right) +\partial_y\left(h_2^{-2}\partial_yh_1\right)=0\,.
\label{eq:ads6-linear-system}
\end{equation}
In this appendix we show that this system is equivalent to the description of the Type-IIB AdS$_6$ solutions in terms of a single Laplace equation derived in \cite{Apruzzi:2018cvq}, in the S-dual frame and conventions of \cite{Legramandi:2021uds}, where it is formulated as an electrostatic problem.

We again choose
\begin{equation}
    h_2=y\,.
\label{eq:ads6-h2-gauge}
\end{equation}
For $\alpha_1=3$ and $\alpha_2=1$, the first-order system \eqref{firstorder1} then becomes
\begin{equation}
\begin{aligned}
    3\partial_x(h_1h_3)&=1\,, &\qquad  3\partial_y(h_1h_3)&=0\,,  \\
    \partial_x\left(\frac{h_4}{y}\right) &=\frac{1}{y^2}\partial_yh_1\,, &\qquad \partial_y\left(\frac{h_4}{y}\right) &=-\frac{1}{y^2}\partial_xh_1\,.
\end{aligned}
\label{eq:ads6-first-order}
\end{equation}
After absorbing an integration constant into $x$, the first line gives
\begin{equation}
    x=3h_1h_3\,.
\label{eq:ads6-x-coordinate}
\end{equation}

For comparison with the electrostatic form of the solution, it is useful to write the scaling metric explicitly in terms of $h_1$. We define
\begin{equation}
    \mathcal{D} \equiv 3 h_1-y\,\partial_y h_1\,, \qquad \mathcal{Q} \equiv y\left[(\partial_x h_1)^2+(\partial_y h_1)^2\right] -3h_1\partial_y h_1\,.
\end{equation}
Using \eqref{P0P1sol}-\eqref{phidefn2}, the string-frame metric and dilaton can then be written as
\begin{align}
    ds^2_{\mathrm{IIB},S} &= \sqrt{-\frac{y\mathcal{D}}{\partial_y h_1}}\, \left[ ds^2_{\mathrm{AdS}_6} -\frac{h_1\partial_y h_1}{3\mathcal{Q}}\, d\Omega_2^2 -\frac{\partial_y h_1}{3yh_1}\, \left(dx^2+dy^2\right)
    \right]\,,    \label{eq:D5D7NS5-scaling-metric} \\
    e^{-2\Phi} &=  -\frac{3h_1(\partial_y h_1)\mathcal{Q}}  {y^2\mathcal{D}^2}\,,\label{eq:D5D7NS5-scaling-dilaton}
\end{align}
where the unit-radius Poincar\'e metric of $\mathrm{AdS}_6$ is
\begin{equation}
    ds^2_{\mathrm{AdS}_6} = \frac{d\mu^2}{\mu^2} +\mu^2 \left( -dt^2+dq^2+d\tilde v_2^{\,2} +d\tilde v_3^{\,2} +d\tilde v_4^{\,2} \right)\,.
    \label{eq:AdS6-Poincare}
\end{equation}
The second line of (\ref{eq:ads6-first-order}) implies that the one-form
\begin{equation}
    \frac{h_4}{y}\,dx-\frac{h_1}{y^2}\,dy
\label{eq:ads6-closed-one-form}
\end{equation}
is closed. It therefore defines a potential locally, up to an overall normalization and an additive constant. The normalization of the electrostatic  coordinates and of the potential is not fixed by the first-order equations alone. Comparing the coefficient of the unit AdS$_6$ metric fixes the normalization of the electrostatic coordinates, while matching the dilaton fixes the magnitude of the potential normalization. Choosing the sign of the latter to agree with the RR conventions of \cite{Legramandi:2021uds}, we obtain
\begin{equation}
    \sigma=\frac32y\,, \qquad  \eta=\frac32x\,,  \qquad  dV=\frac1{12}  \left( \frac{h_4}{y}\,dx-\frac{h_1}{y^2}\,dy  \right) \,.
\label{eq:ads6-normalized-potential}
\end{equation}
Equivalently,
\begin{equation}
    V_\sigma=-\frac{h_1}{18y^2}\,, \qquad  V_\eta=\frac{h_4}{18y}\,.
\label{eq:ads6-potential-derivatives}
\end{equation}
Using the first-order equations, one then finds
\begin{equation}
    \partial_\sigma\left(\sigma^2V_\sigma\right) =-\frac1{12}\partial_yh_1\,,  \qquad \sigma^2V_{\eta\eta} =\frac1{12}\partial_yh_1\,,
\label{eq:ads6-electrostatic-components}
\end{equation}
and hence
\begin{equation}
    \partial_\sigma\left(\sigma^2V_\sigma\right) +\sigma^2V_{\eta\eta}=0\,.
\label{eq:ads6-electrostatic-equation}
\end{equation}
This is precisely equation (2.2) of \cite{Legramandi:2021uds}. The complete dictionary is therefore
\begin{equation}
    \sigma=\frac32h_2\,, \qquad  \eta=\frac92h_1h_3\,,  \qquad  h_1=-8\sigma^2V_\sigma\,,  \qquad  h_4=12\sigma V_\eta\,.
\label{eq:ads6-complete-dictionary}
\end{equation}
The derivatives appearing in the supergravity fields are mapped according to
\begin{equation}
    V_{\eta\eta} =\frac{\partial_yh_1}{27y^2}\,,  \qquad  V_{\sigma\eta}  =-\frac{\partial_xh_1}{27y^2}\,,  \qquad V_{\sigma\sigma} =-\frac1{27} \partial_y\left(\frac{h_1}{y^2}\right) \,.
\label{eq:ads6-derivative-map}
\end{equation}

Finally, the electrostatic potential itself can be reconstructed from
the functions of the scaling solution:
\begin{equation}
    V(x,y) =   V_0+\frac1{12}  \int  \left( \frac{h_4}{y}\,dx-\frac{h_1}{y^2}\,dy \right) \,.
\label{eq:ads6-potential-integral}
\end{equation}
Direct substitution of (\ref{eq:ads6-complete-dictionary}) and (\ref{eq:ads6-derivative-map}) into the Type-IIB fields of equation (2.1) of \cite{Legramandi:2021uds} reproduces our string-frame metric and dilaton. It also reproduces the fluxes that descend from the three-form potential \eqref{C3gen}, up to the orientation of the $S^2$: the NS-NS two-form, $B_2 = (\partial_z w)^{-1} u^2\, \partial_u w \, {\rm Vol}(S^2)$, the RR axion, $C_0 = \partial_v w$, and the RR three-form, which is the Hodge dual of the field strength of the electric D5-brane potential.

Defining
\begin{equation}
    \widehat V=\sigma V\,,
\end{equation}
equation (\ref{eq:ads6-electrostatic-equation}) becomes    
\begin{equation}
    \left( \partial_\sigma^2+\partial_\eta^2  \right)\widehat V=0 
\end{equation}
away from localized sources. Appendix B of \cite{Legramandi:2021uds} shows that this electrostatic system is equivalent to the D'Hoker-Gutperle-Karch-Uhlemann description \cite{DHoker:2016ujz}. Thus the D5-D7-NS5 scaling solutions reproduce the complete local AdS$_6\times S^2\times\Sigma$ Type-IIB class.

\section{The D6-D8-NS5 system}
\label{secD6D8NS5}

We now complete the analysis of the D6-D8-NS5 system introduced in Section ~\ref{ss:Tdual5}. Starting from the parent M2-M5-M5$'$ solution, we reduce along $u_4$ and T-dualize along all four $v_i$ directions. A uniform RR four-form flux along the latter directions becomes the Romans mass. The resulting supersymmetric system was analyzed by Imamura \cite{Imamura:2001cr}. Its AdS$_7$ limits belong to the class classified in \cite{Apruzzi:2013yva}, and their recovery from the intersecting-brane equations was demonstrated in \cite{Bobev:2016phc,Macpherson:2016xwk}.  Here we derive the fields and BPS equations from the master equation, identify the AdS$_7$ scaling limit, and discuss the massless limit and its M-theory uplift.

\subsection{The metric}

After the dualities, we exchange $z$ with the $\vec v$-independent part $W(u,z)$ of the parent function, defined in \eqref{Womega}, and denote the latter coordinate by $w$. The resulting string-frame metric and dilaton are 
\begin{align}
    ds^2_{\text{IIA,S}} &=H^{-\frac{1}{2}}ds^2_{\mathbb{R}^{1,5}}+(-\partial_w z)H^{-\frac12}dw^2 + (-\partial_w z)H^{\frac12}\left( du^2+u^2d\Omega_2^2 \right)\,,
    \label{IIA-string-D6D8NS5} \\
    e^\Phi&=(-\partial_w z)^{\frac12}H^{-\frac34}\,,
\end{align}
where we have defined
\begin{equation}
    H \equiv e^{-3A_0}(-\partial_w z)^{-\frac12}\,, \qquad ds^2_{\mathbb{R}^{1,5}} =-dt^2+dq^2+\sum_{i=1}^4d\tilde v_i^2\,,
\end{equation}
and have imposed spherical symmetry in the three $u_i$ directions. The coordinate $w$ is the direction along the D6-branes and transverse to the D8- and NS5-branes. The coordinate $u$ is the radial coordinate in the three directions along the D8-branes and transverse to the D6- and NS5-branes.

\subsection{The fluxes}

In order to perform the T-dualities along the four $v_i$ directions, the physical fields must be invariant under translations in these directions. This, however, does not require setting to zero the $v_i$-dependence of the potential that gives rise to a translation-invariant field strength. Indeed, we retain the $\vec v$-dependent part of $C^{(3)}$ that produces a uniform four-form flux along the four $v_i$ directions. This flux becomes the Romans mass after the four T-dualities. 

Thus, before T-duality, we write $w$ as
\begin{equation}
    w(\vec u,\vec v,z) = W(\vec u,z)+\omega(\vec v)\,.
\label{Womega}
\end{equation}
The metric depends on $\partial_z w$ and $\partial_u w$, and hence only on $W(\vec u,z)$, so this split is compatible with a $\vec v$-independent metric. After T-duality we use $W(u,z)$ as the new independent coordinate and denote it by $w$. The function $\omega(\vec v)$, on the other hand, carries the uniform flux along the four T-dualized directions. We take
\begin{equation}
    \mathcal L_v\omega=m\,, \qquad \mathcal L_v=\sum_{i=1}^4\partial_{v_i}^2\,,
\end{equation}
so that, locally, one may choose
\begin{equation}
    \omega(\vec v)=\frac{m}{8}|\vec v|^2\,.
\end{equation}  

Using the general expression for $C^{(3)}$ in \eqref{C3gen}, and imposing spherical symmetry
in $(u_1, u_2, u_3) = u(\sin \theta \cos \phi, \sin \theta \sin \phi,  \cos \theta)$, one obtains
\begin{equation}
\begin{aligned}
    C^{(3)}=&H^{-1}\,dt\wedge dq\wedge dw - (\partial_z w)^{-1}(\partial_u w)\,
u^2\sin\theta\,d\theta\wedge d\phi\wedge du_4 \\
&\hspace{25mm} -\frac{1}{3!}\epsilon_{ijk\ell} (\partial_{v_\ell}\omega)\, dv^i\wedge dv^j\wedge dv^k\,.
\end{aligned}
\end{equation}
The first term becomes the electric RR potential $C^{(7)}$, the second term becomes the NS-NS
two-form potential, and the last term becomes the Romans mass. More explicitly,
\begin{equation}
    dC^{(3)}\big|_{\vec v} = (\mathcal L_v\omega)\, dv^1\wedge dv^2\wedge dv^3\wedge dv^4 =
m\, dv^1\wedge dv^2\wedge dv^3\wedge dv^4\,,
\end{equation}
and four T-dualities along the $v_i$ give
\begin{equation}
    F^{(0)}=m \,.
\end{equation}
The electric potential is
\begin{equation}
    C^{(7)}= H^{-1}\,dt\wedge dq\wedge d\tilde v_1\wedge d\tilde v_2 \wedge d\tilde v_3\wedge d\tilde v_4\wedge dw\,,
\end{equation}
while the NS-NS two-form is
\begin{equation}
    B^{(2)} = u^2\partial_u z\,\sin\theta\,d\theta\wedge d\phi\,.
\label{B2-D6D8NS5}
\end{equation}
where we used $(\partial_z w)^{-1}\partial_u w=-\partial_u z$. The gauge-invariant RR two-form is
\begin{equation}
    F^{(2)} = u^2\partial_u H\,\sin\theta\,d\theta\wedge d\phi\,.
\label{F2-D6D8NS5}
\end{equation}

Using the massive-IIA relation $F^{(2)}=dC^{(1)}+mB^{(2)}$, we can also determine the RR one-form potential as follows. As we will show in the next subsection, the first BPS equation \eqref{susyeqns1} gives
\begin{equation}
    H-mz=h(u) \,.
\label{hdef}
\end{equation}
Using \eqref{B2-D6D8NS5} and \eqref{hdef}, we find
\begin{equation}
    F^{(2)}-mB^{(2)} = u^2\partial_u h\,\sin\theta\,d\theta\wedge d\phi\,.
\end{equation}
Away from localized D6-brane sources, the Bianchi identity $dF^{(2)}=mH^{(3)}$ requires $h(u)$ to be harmonic in the three transverse $u_i$ directions. Thus, for a spherically symmetric stack of D6-branes, 
\begin{equation}
    h(u)=h_0+\frac{Q_6}{u}\,, \qquad Q_6=-u^2\partial_u h\,,
\end{equation}
and we may choose
\begin{equation}
    C^{(1)} = Q_6\cos\theta\,d\phi\,.
\end{equation}
Then indeed
\begin{equation}
    F^{(2)}=dC^{(1)}+mB^{(2)}\,.
\end{equation}
Finally, the NS-NS three-form is
\begin{equation}
    H^{(3)}=dB^{(2)} = \partial_u\left(u^2\partial_u z\right)\, du\wedge\mathrm{vol}_{S^2}+u^2 \partial_w\partial_u z\, dw\wedge\mathrm{vol}_{S^2}\,.
\end{equation}
Using the second BPS equation of \eqref{susyeqns1}, which can be written as (see \eqref{SecondBPS} below)
\begin{equation}
    \mathcal L_u z = \partial_w\left(H(-\partial_w z)\right)\,, 
\end{equation}
$H^{(3)}$ becomes 
\begin{equation}
 H^{(3)} = u^2\partial_w\left(H(-\partial_w z)\right)\, du\wedge\mathrm{vol}_{S^2} -u^2\partial_u(-\partial_w z)\, dw\wedge\mathrm{vol}_{S^2}\,.
\label{H3-D6D8NS5}
\end{equation}

\subsection{The BPS equations}
\label{sec:D6D8NS5BPS}

We now derive the BPS equations obeyed by $H(u,w)$ and $z(u,w)$ directly from \eqref{susyeqns1}. Before exchanging $z$ and $w$, we regard $H$ and $w$ as functions of $(u,z)$. Using $w(u,v,z)=W(u,z)+\omega(\vec v)$, $\mathcal L_v\omega=m$, and relabeling $W \rightarrow w $ the two equations in \eqref{susyeqns1} become
\begin{equation}
    \partial_z H=m \,, \qquad \mathcal L_u^{(z)} w=\partial_z \left(\frac{H+(\partial_u w)^2}{\partial_z w} \right) \,,
\label{BPS D6D8NS5}
\end{equation}
Here $\mathcal L_u^{(z)}$ is the radial Laplacian in the three $u_i$ directions with $z$ held fixed. The first equation gives 
\begin{equation}
    H=mz+h(u) \quad \rightarrow \qquad \partial_w H=m\partial_w z\,.
\label{FirstBPS}
\end{equation}

As for the second equation, we have to use 
\begin{equation}
    \partial_wz=\frac{1}{\partial_z w}\,,\qquad  \left.\partial_u z\right|_w =-\frac{\left.\partial_u w\right|_z}{\partial_z w}\,,
\end{equation}
and the chain rule
\begin{equation}
    \partial_z=(\partial_z w)\partial_w\,,\qquad \left.\partial_u\right|_z =\left.\partial_u\right|_w+(\partial_u w)\partial_w\,.
\end{equation}
A rather straightforward, but tedious exercise in exchanging the dependent and independent variables $w$ and $z$ gives 
\begin{equation}
\begin{aligned}
    \mathcal L_u^{(z)}w -\partial_z\left(\frac{H+(\partial_u w)^2}{\partial_z w}\right)=-\partial_z w\left(\mathcal L_u^{(w)}z+\partial_w(H\partial_wz)\right)\,.
\end{aligned}
\end{equation}
Since $\partial_z w\neq0$, the second BPS equation therefore becomes
\begin{equation}
    \mathcal L_u z =-\partial_w(H\partial_w z) \,.
\label{SecondBPS}
\end{equation}
where from now on $\mathcal{L}_u$ denotes the radial Laplacian with $w$ held fixed.

\subsection*{Relation to the solution of \cite{Imamura:2001cr}}

The supersymmetric massive-IIA D6-D8-NS5 system was analyzed in \cite{Imamura:2001cr}. In order to compare with this paper, we set 
\begin{equation}    
    S=H\,, \qquad K=-\partial_w z\,, \qquad z_{\rm Im}=-w\,, \qquad r=u\,, \qquad \theta_{\text{Im}}=\theta \,, \qquad \phi_{\text{Im}}=-\phi \,.
\label{Imamura-map}
\end{equation}
In these variables the string-frame metric \eqref{IIA-string-D6D8NS5} becomes
\begin{equation}
    ds^2_{\text{IIA,S}} = S^{-\frac12}ds^2_{\mathbb{R}^{1,5}} + KS^{-\frac12}dz_{\rm Im}^2 + KS^{\frac12} \left( dr^2+r^2d\Omega_2^2 \right)\,,
\end{equation}
and the dilaton is
\begin{equation}
    e^\Phi = K^{\frac12}S^{-\frac34}\,.
\end{equation}
The fluxes become
\begin{align}
    F^{(0)} &= m\,, \\ F^{(2)} &= -r^2\partial_r S\,\mathrm{vol}_{S^2, \,\text{Im}}\,,
\\ H^{(3)} &= r^2\partial_{z_{\rm Im}}(KS)\,dr\wedge\mathrm{vol}_{S^2, \,\text{Im}}
- r^2\partial_rK\, dz_{\rm Im}\wedge\mathrm{vol}_{S^2, \,\text{Im}}\,.
\end{align}
These agree with equations~(2.2)-(2.5) of \cite{Imamura:2001cr}.

The first BPS equation \eqref{FirstBPS} becomes
\begin{equation}
    mK=\partial_{z_{\rm Im}}S\,,
\label{Im1}
\end{equation}
while the second BPS equation takes the following form
\begin{equation}
    \mathcal L_u z=-\partial_{z_{\rm Im}}(SK)\,.
\label{Im2}
\end{equation}
Multiplying \eqref{Im2} by $m$ and using \eqref{hdef} and \eqref{Im1}, we find
\begin{equation}
    \mathcal L_rS+\frac12\partial_{z_{\rm Im}}^2(S^2)=\mathcal L_u h \,,
\end{equation}
which away from localized D6-brane sources becomes
\begin{equation}
    \mathcal L_rS+\frac12\partial_{z_{\rm Im}}^2(S^2)=0\,.
\end{equation}
This is the non-linear differential equation (2.9) appearing in \cite{Imamura:2001cr}, while \eqref{Im1} is his (2.11). For $m=0$, $K$ must instead be determined separately, as we will discuss in Appendix \ref{m=0}.

\subsection{The AdS$_7$ scaling limit}

We start from the string-frame metric
\begin{equation}
    ds^2_{\text{IIA,S}} = H^{-\frac{1}{2}}ds^2_{\mathbb{R}^{1,5}} + K\,H^{-\frac12}dw^2 + K\,H^{\frac{1}{2}}\left( du^2+u^2d\Omega_2^2 \right)\,,
\end{equation}
and we look for a scaling limit in which the coordinates of the original brane system are related to the AdS radial coordinate $\mu$ and to the remaining line coordinate $\alpha$ by 
\begin{equation}
    u=\mu^{\alpha_1}h_1(\alpha)\,, \qquad z=\mu^{\alpha_3}h_3(\alpha)\,, \qquad w=\mu^{\alpha_4}h_4(\alpha)\,,
\end{equation}
with
\begin{equation}
    \alpha_1=4\,, \qquad \alpha_3=-4\,, \qquad \alpha_4=2\,.
\end{equation}
The parent $v_i$ directions have scaling weight $\alpha_2=1$. After the four T-dualities, their dual coordinates $\tilde v_i$ are part of $ds^2_{\mathbb R^{1,5}}$ and scale as $\tilde v_i\sim\mu^{-1}$.

Using the scaling of $A_0$
\begin{equation}
    e^{A_0} = \mu^{\frac{7}{3}}e^{\frac{4}{3}P_0(\alpha)}\,,
\end{equation}
and the scaling of $K$
\begin{equation}
    K=-\partial_w z=\mu^{-6}\mathcal K(\alpha)\,,
\end{equation}
we find
\begin{equation}
    H=e^{-3A_0}K^{-\frac{1}{2}} = \mu^{-4}\mathcal H(\alpha)\,, \qquad \mathcal H(\alpha) = e^{-4P_0(\alpha)}\mathcal K(\alpha)^{-\frac12}\,,
\end{equation}
where $\mathcal{K}(\alpha)$ and $\mathcal{H}(\alpha)$ denote the scale-invariant parts of $K$ and $H$, respectively. The inverse derivative $-\partial_zW=K^{-1}$ thus scales as
$\mu^6$, while the dilaton $e^\Phi=\mathcal K^{1/2}\mathcal H^{-3/4}$ is scale invariant. The differentials are
\begin{equation}
    du = \mu^4 \left(4h_1\frac{d\mu}{\mu}+h_1'd\alpha \right)\,,
\qquad dw = \mu^2 \left( 2h_4\frac{d\mu}{\mu}+h_4'd\alpha \right)\,,
\end{equation}
where a prime denotes a derivative with respect to $\alpha$. Substituting into the metric gives
\begin{align}
    ds^2_{\text{IIA,S}}=& \mu^2\mathcal H^{-\frac{1}{2}}ds^2_{\mathbb{R}^{1,5}} + \mathcal K\mathcal H^{-\frac{1}{2}} \left( 2h_4\frac{d\mu}{\mu}+h_4'd\alpha \right)^2 \nonumber\\
+& \mathcal K\mathcal H^{\frac{1}{2}} \left( 4h_1\frac{d\mu}{\mu}+h_1'd\alpha \right)^2 + \mathcal K \mathcal H^{\frac12}h_1^2d\Omega_2^2 \,.
\end{align}
In order to get the AdS$_7 \times$S$^2\times$Line geometry we need the mixed $d\mu d\alpha$ term to vanish:
\begin{equation}
    h_4h_4' + 2\mathcal H h_1h_1' = 0\,,
\end{equation}
and the coefficient of $d\mu^2/\mu^2$ to be equal to the coefficient of $\mu^2ds^2_{\mathbb{R}^{1,5}}$:
\begin{equation}
    \mathcal K \left(4h_4^2+16\mathcal H h_1^2 \right) = 1 \,.
\end{equation}
The metric then becomes
\begin{equation}
    ds^2_{\text{IIA,S}} = e^{2A(\alpha)}ds^2_{\text{AdS}_7}+ e^{2B(\alpha)}d\alpha^2 + e^{2C(\alpha)}d\Omega_2^2\,,
\end{equation}
where
\begin{equation}
    e^{2A(\alpha)} = \mathcal H^{-\frac{1}{2}}\,, \qquad e^{2B(\alpha)} = \mathcal K \left( \mathcal H^{-\frac{1}{2}}(h_4')^2 + \mathcal H^{\frac{1}{2}}(h_1')^2 \right)\,, \qquad e^{2C(\alpha)} = \mathcal K\mathcal H^{\frac{1}{2}}h_1^2
\end{equation}
and
\begin{equation}
    ds^2_{\text{AdS}_7} = \frac{d\mu^2}{\mu^2} + \mu^2ds^2_{\mathbb{R}^{1,5}}\,.
\end{equation}
At fixed $\alpha$, the scaling gives
\begin{equation}
    u\sim \mu^4\,, \qquad z\sim \mu^{-4}\,,
\end{equation}
and hence
\begin{equation}
    z\sim \frac{1}{u}\,,
\end{equation}
which is the expected behavior of a D6-D8 spike.

\subsection{The massless limit and its M-theory uplift} 
\label{m=0}

For $m=0$, the uniform four-form flux vanishes and we may choose $\omega=0$. The first equation in \eqref{FirstBPS} implies $H=h(u)$, while the source-free RR Bianchi identity then requires $h(u)$ to be harmonic, giving
\begin{equation}
    H=h(u)=h_0 + \frac{Q_6}{u} \,.
\end{equation}
The second BPS equation \eqref{SecondBPS} reduces to 
\begin{equation}
    \frac{1}{u^2h(u)}\, \partial_u\left(u^2\partial_u z\right) +\partial_w^2z=0\,.
\label{zeqn1}
\end{equation}
Since $h$ is independent of $w$, differentiation shows that $K=-\partial_w z$ satisfies
\begin{equation}
    \mathcal L_uK+h(u)\partial_w^2K=0\,.
\end{equation}
This is the massless equation (2.13) of \cite{Imamura:2001cr}.

This massless background admits the standard M-theory uplift. Denoting the uplift circle by $\psi$, we obtain
\begin{equation}
    ds_{11}^2=K^{-\frac13}ds^2_{\mathbb R^{1,5}} +K^{\frac23}\left[    h^{-1}\left(d\psi+Q_6\cos\theta\,d\phi\right)^2 +h\left(du^2+u^2d\Omega_2^2\right)+dw^2\right]\,.
\label{masslessUplift}
\end{equation}
For $h_0,Q_6>0$, the unwarped metric in square brackets is
Taub-NUT $\times\mathbb R_w$. Its Laplacian on a function $f(u,w)$ is
\begin{equation}
    \Delta_{\mathrm{TN}\times\mathbb R}f =\frac{1}{h(u)u^2}\partial_u\left(u^2\partial_u f\right) +\partial_w^2f\,.
\end{equation}
Consequently,
\begin{equation}
    \Delta_{\mathrm{TN}\times\mathbb R}K=\frac{1}{h(u)}\left[ \mathcal{L}_u K+h(u)\partial_w^2K \right]=0\,.
\end{equation}
Thus \eqref{masslessUplift} is the harmonic ansatz for an M5-brane on Taub-NUT $\times\mathbb R$. The physical warp factor is $K$.

For $h_0=0$ and $Q_6>0$, an elementary positive warp factor is 
\begin{equation}
    K=\frac{Q_5}{(4Q_6u+w^2)^{3/2}}\,,\qquad Q_5>0\,.
\label{K-M5-example}
\end{equation}
A corresponding function $z(u,w)$, satisfying both $K=-\partial_wz$ and \eqref{zeqn1}, is 
\begin{equation}
    z=-\frac{Q_5w}{4Q_6u\sqrt{4Q_6u+w^2}}\,.
\label{z-M5-example}
\end{equation}
For $k$ coincident D6-branes, the period of $\psi$ is $4\pi Q_6/k$. Setting $u=r^2/(4Q_6)$ transforms the equation for either $f=z$ or $f=K$ into
\begin{equation}
    \frac{1}{r^3}\partial_r\left(r^3\partial_rf\right)
    +\partial_w^2f=0\,,
\label{zeqn2}
\end{equation}
which is the Laplace equation on $(\mathbb R^4/\mathbb Z_k)\times\mathbb R_w$ for functions independent of the angles.

Introducing the radial variable orthogonal to the five-branes, $R^2\equiv r^2+w^2$, the warp factor becomes $K=Q_5/R^3$ and the eleven-dimensional metric is 
\begin{equation}
    ds_{11}^2=Q_5^{-1/3}Rds_{\mathbb{R}^{1,5}}^2+Q_5^{2/3}\left(\frac{dR^2}{R^2}+ds^2_{S^4/\mathbb{Z}_k} \right) \,. 
\end{equation}
Setting $R=4Q_5 \mu^2$ we find
\begin{equation}
    ds_{11}^2=4Q_5^{2/3}\left(ds_{\text{AdS}_7}^2+\frac{1}{4}ds^2_{S^4/\mathbb{Z}_k} \right) \,.
\end{equation}
For $k=1$ the uplift is AdS$_7\times S^4$.

\section{The D0-D8-F1 system}
\label{sec:D0D8F1}

We now complete the analysis of the D0-F1-D8 system introduced in Section \ref{4.1.4}. Starting from the parent M2--M5--M5$'$ solution, we reduce along the common $q$-direction and smear and T-dualize along all four $v_i$ directions. As in Section~\ref{ss:Tdual5}, a uniform RR four-form flux along these directions becomes the Romans mass. A particular supersymmetric solution was found in \cite{Janssen:1999sa}, and the more general supersymmetric system was analyzed in \cite{Massar:1999sb,Imamura:2001cr}. Its warped $\mathrm{AdS}_2\times S^7\times I$ scaling solutions were constructed in \cite{Dibitetto:2018gbk}, and global solutions on a finite interval were subsequently obtained in \cite{Lozano:2025ief} by introducing D8-brane sources in the interior of $I$. Here we obtain the fields and reduced equations from the parent system and implement the scaling limit directly in our variables. 

\subsection{The metric}
\label{sec:D0F1D8metric}

To smear and T-dualize on all four $v_i$ directions, we take the parent function, $w$ to have the form
\begin{equation}
    w(\vec u,\vec v,z) =W(\vec u,z)+\omega(\vec v) \,, \qquad  \omega(\vec v)=\frac{m}{8}|\vec v|^2\,, \qquad  \mathcal{L}_v\omega=m \,. 
\label{eq:D0split}
\end{equation}
The metric and dilaton are independent of $\vec v$, while the $\vec v$-dependent part of the RR potential gives
\begin{equation}
    F^{(4)}\big|_{\vec v}  =m\,dv_1\wedge dv_2\wedge dv_3\wedge dv_4  \qquad \rightarrow \qquad F^{(0)}=m \,.
\label{eq:D0Romans}
\end{equation}

The four dual coordinates join the four original $u_i$ directions. Following the prescription in Section~\ref{sec:AdS2branes}, we promote the solution to depend on all eight of these directions and impose $SO(8)$ spherical symmetry. We denote the resulting radial coordinate by $u$, so that 
\begin{equation}
    \mathcal{L}_u =\frac{1}{u^7}\partial_u\big(u^7\partial_u\big) \,.
\label{eq:D0Laplacian}
\end{equation}
After the dualities, we exchange $z$ with $W(u,z)$, denote the latter coordinate by $w$, and regard $z$ as a function of $(u,w)$. Defining
\begin{equation}
    K\equiv-\partial_wz=(-\partial_zW)^{-1} \,,  \qquad  H\equiv e^{-3A_0}K^{-1/2}\,,  
\label{eq:D0HK}
\end{equation}
the $k=4$ implementation of \eqref{IIstring-met2}-\eqref{IIAdil5} gives the string-frame metric and dilaton
\begin{align}
    ds^2_{\mathrm{IIA},S}  &=-H^{-1}K^{-1/2}dt^2 +H^{-1}K^{1/2}dw^2 +K^{1/2}\left(du^2+u^2d\Omega_7^2\right) \,,
\label{eq:D0metric} \\
e^\Phi&=K^{3/4}H^{-1/2} \,.
 \label{eq:D0dilaton}
\end{align}

\subsection{The fluxes}
\label{sec:D0F1D8fluxes}

Reducing the electric component of the original three-form \eqref{C3gen} along $q$, with $C^{(3)}_{11}=C^{(3)}_{\mathrm{IIA}}+B^{(2)}\wedge dq$, gives 
\begin{equation}
    B^{(2)}=-H^{-1}dt\wedge dw \,.
\label{eq:D0B2}
\end{equation}
This potential is unchanged by the four T-dualities. The magnetic component of the RR three-form along the original $u$-directions becomes an RR seven-form potential. After the extension to the spherically symmetric eight-dimensional $u$-space, it can be written as
\begin{equation}
    C^{(7)}=u^7\partial_uz\,\mathrm{vol}_{S^7} \,.
\label{eq:D0C7}
\end{equation}
Hodge-dualizing its field strength determines $F^{(2)}$: 
\begin{equation}
    F^{(2)}=dt\wedge\left[\frac{\partial_uK}{K^2}\,du +\left(\frac{\partial_wK}{K^2}-\frac{m}{H}\right)dw  \right] \,,
 \label{eq:D0F2}
\end{equation}
where we used the first two equations in \eqref{eq:D0reducedBPS}, derived below. Using the massive-IIA relation
\begin{equation}
    F^{(2)}=dC^{(1)}+mB^{(2)} \,,
\label{eq:D0massiveF2}
\end{equation}
we can determine the RR 1-form potential:
\begin{equation}
    C^{(1)}=K^{-1}dt \,.
\label{eq:D0C1}
\end{equation}
The RR four-form vanishes, while the higher-degree RR field strengths are determined by duality.

\subsection{The BPS equations and the relation to the flat-brane solutions}
\label{sec:D0F1D8BPS}

The reduction of the parent equations proceeds exactly as in Appendix~\ref{sec:D6D8NS5BPS}, the only change being the dimension of the radial Laplacian. Applying the same split~\eqref{eq:D0split} and exchange of $z$ and $W$, the BPS equations \eqref{susyeqns1} give
\begin{equation}
    \partial_wH=-mK \,,  \qquad  \mathcal L_uz=\partial_w(HK)\,, \qquad
 H=mz+h(u) \,.
\label{eq:D0reducedBPS}
\end{equation}
The additional equation-of-motion condition \eqref{susyeqns0} requires $h$ to be harmonic. Thus, away from sources,
\begin{equation}
    \mathcal L_uh=0 \,, \qquad  h(u)=h_0+\frac{q_h}{u^6} \,.
\label{eq:D0harmonic}
\end{equation}
Eliminating $z$ gives
\begin{equation}
    \partial_wH=-mK\,,  \qquad  \mathcal L_uH+\frac12\partial_w^2(H^2)=0 \,.
\label{eq:D0ImamuraSystem}
\end{equation}
Since $m\neq0$, the first equation determines $K$ in terms of $H$. These are the same reduced equations as for the D6--D8--NS5 system, with the three-dimensional radial Laplacian replaced by the eight-dimensional one in~\eqref{eq:D0Laplacian}.

The dictionary to Section~6 of~\cite{Imamura:2001cr} is
\begin{equation}
    S_{\mathrm{Im}}=H\,, \qquad K_{\mathrm{Im}}=K\,, \qquad z_{\mathrm{Im}}=-w,
 \qquad r_{\mathrm{Im}}=u \,.
\label{eq:D0ImamuraDictionary}
\end{equation}
The metric, dilaton and potentials reproduce equations (6.2)-(6.3) of that reference, while~\eqref{eq:D0ImamuraSystem} reproduces (6.4)-(6.6). 

\subsection{The $\mathrm{AdS}_2$ scaling limit}
\label{sec:D0F1D8scaling}

The scaling exponents of Section \ref{4.1.4} are
\begin{equation}
 \alpha_1=\frac14 \,, \qquad  \alpha_2=-\frac14 \,, \qquad  \alpha_3=-\frac32 \,, \qquad \alpha_4=-\frac12 \,.
\label{eq:D0weights}
\end{equation}
All four original $v_i$ directions have been dualized, so there is no remaining $v$-radial coordinate. In particular, $\beta_1=7$, while $\beta_2$ no longer labels a second radial Laplacian. The scaling limit leaves a single internal coordinate, which we denote by $\eta$. We write
\begin{equation}
    u=\mu^{1/4}h_1(\eta) \,, \qquad z=\mu^{-3/2}h_3(\eta) \,, \qquad  w=\mu^{-1/2}h_4(\eta) \,.
\label{eq:D0coordinateScaling}
\end{equation}
Using~\eqref{eq:D0HK} and the scaling of $A_0$ we obtain
\begin{equation}
    K=\mu^{-1}\mathcal K(\eta) \,, \qquad H=\mu^{-3/2}\mathcal H(\eta) \,, \qquad
 \mathcal H=e^{-4P_0(\eta)}\mathcal K^{-1/2} \,,
\label{eq:D0functionScaling}
\end{equation}
where $\mathcal{K}(\eta)$ and $\mathcal{H}(\eta)$ denote the scale-invariant parts of $K$ and $H$, respectively. Using these, it is straightforward to see that the dilaton is scale invariant
\begin{equation}
    e^\Phi=\mathcal K^{3/4}\mathcal H^{-1/2} \,.
\label{eq:D0scalingDilaton}
\end{equation}

The coordinate differentials are
\begin{equation}
    du=\mu^{1/4}\left( \frac14h_1\frac{d\mu}{\mu}+h_1' d\eta\right) \,, \qquad dw=\mu^{-1/2}\left(-\frac12h_4\frac{d\mu}{\mu}+h_4' d\eta\right) \,,
\label{eq:D0differentials}
\end{equation}
where a prime denotes differentiation with respect to $\eta$. Substituting into~\eqref{eq:D0metric} gives
\begin{equation}
\begin{aligned}
    ds^2_{\mathrm{IIA},S} =&-\mu^2\mathcal H^{-1}\mathcal K^{-1/2}dt^2 +\mathcal H^{-1}\mathcal K^{1/2} \left(-\frac12h_4\frac{d\mu}{\mu}+h_4' d\eta\right)^2 \\
 &+\mathcal K^{1/2} \left(\frac14h_1\frac{d\mu}{\mu}+h_1' d\eta\right)^2
 +\mathcal K^{1/2}h_1^2d\Omega_7^2. 
\label{eq:D0expandedMetric}
\end{aligned}
\end{equation}
The mixed $d\mu\,d\eta$ term vanishes provided
\begin{equation}
    \mathcal Hh_1h_1'-2h_4h_4'=0 \,.
\label{eq:D0crossCondition}
\end{equation}
Matching the coefficient of $d\mu^2/\mu^2$ to the coefficient of
$-\mu^2dt^2$ further requires
\begin{equation}
    \mathcal K\big(\mathcal Hh_1^2+4h_4^2\big)=16 \,.
\label{eq:D0radialCondition}
\end{equation}

The resulting geometry is
\begin{equation}
    ds^2_{\mathrm{IIA},S}=e^{2A(\eta)}ds^2_{\mathrm{AdS}_2} +e^{2B(\eta)}d\eta^2 +e^{2C(\eta)}d\Omega_7^2 \,,
\label{eq:D0AdSmetric}
\end{equation}
where
\begin{align}
    e^{2A(\eta)}=\mathcal H^{-1}\mathcal K^{-1/2} \,, \quad  e^{2B(\eta)}=\mathcal K^{1/2} \left(\mathcal H^{-1}(h_4')^2+(h_1')^2\right) \,, \quad e^{2C(\eta)}&=\mathcal K^{1/2}h_1^2 \,,
\label{eq:D0warpFactors}
\end{align}
and
\begin{equation}
    ds^2_{\mathrm{AdS}_2} =\frac{d\mu^2}{\mu^2}-\mu^2dt^2
\label{eq:D0unitAdS}
\end{equation}
is the unit-radius Poincar\'e metric.

Finally, at fixed $\eta$, the coordinate scaling gives
\begin{equation}
    z \sim \frac{1}{u^6} \,,
\label{eq:D0spike}
\end{equation}
which is the expected behavior of an F1-D8 spike.

\section{Codimension-two defects from M5-KKM-M5' scaling solutions}
\label{ss:Example}

The scaling geometries of Appendix~\ref{sec:M5KKMM5p} are  {locally} the $U(1)_\beta$-invariant
solutions of Gaiotto and Maldacena \cite{Gaiotto:2009gz}. The solutions of this class that have been studied
most describe four-dimensional $\mathcal{N}=2$ superconformal field theories
\cite{Gaiotto:2009gz,Aharony:2012tz}. In this appendix we discuss a different set of scaling solutions
 {with} an asymptotic AdS$_7\times S^4$ region, in which the
AdS$_5$ factor of \eqref{11metric5} combines with  {a radial direction and} a circle into AdS$_7$, written
in the slicing adapted to a codimension-two defect. These solutions are therefore holographic duals of half-BPS
codimension-two defects of the six-dimensional $\mathcal{N}=(2,0)$ theory, which preserve the four-dimensional
$\mathcal{N}=2$ superconformal algebra \cite{Gutperle:2022pgw,Gutperle:2023yrd,Capuozzo:2023fll}. In the theory
of type $A_{N-1}$ these  {untwisted regular} defects are labeled by Young diagrams with
$N$ boxes, and they are the regular punctures of the class-$\mathcal{S}$ theories \cite{Gaiotto:2009we,Chacaltana:2012zy}.
In the language of Table~\ref{M5KKMM5p}, the defects are associated with KK monopoles.
 {A} stack of $k$ KK monopoles  {with $k>1$} appears as an $\IR^4/\IZ_k$ singularity
at the tip of the defect geometry \cite{Gutperle:2023yrd}.

This provides the motivation for the explicit solutions of this appendix {. The} scaling limit of the
M5-KKM-M5$'$ system describes, within a single framework, both the SCFTs obtained from M5 branes wrapped on
Riemann surfaces and the codimension-two defects of the six-dimensional theory that are the local origin of
their punctures. We first discuss the simplest such solution, which is  {regular in eleven dimensions}
and interpolates between AdS$_7\times S^4$ far from the defect and the $\mathcal{N}=2$ solution of Maldacena
and N\'u\~nez \cite{Maldacena:2000mw} close to it. We then show that it is a limit of a family of scaling solutions
that reproduces the  {one-charge} defect solutions of \cite{Gutperle:2022pgw,Gutperle:2023yrd}, and that
at large $N$ it describes  {the exterior geometry of} the maximal defect.

\subsection{A regular defect solution}

We again take $h_2=y$, and recall that $h_1$ must  {satisfy}
\begin{equation}
 \partial_x^2    h_1  ~+~ y\,  \partial_y \big(y^{-1}\,    \partial_y  h_1 \big) ~=~ 0 \,.
 \label{h2eqn3}
\end{equation}
It is surprisingly hard to find a choice of $h_1$ that produces a positive definite  {internal} metric
for all  {$x,y>0$}. The electrostatic description of Appendix~\ref{sec:Aharony map} provides
a systematic way to construct such solutions \cite{Gaiotto:2009gz,Aharony:2012tz}. The simplest example is the family
\begin{equation}
h_1   ~=~ a \, x ~+~ \frac{q \, x}{\sqrt{x^2 + y^2}} \,, \qquad  a, q> 0\,.
 \label{h1fam}
\end{equation}
Its line-charge density is
\begin{equation}
 \lambda(\eta) ~=~ 2\,h_1(\eta,0) ~=~ 2\,(a\,\eta+q)\,,\qquad \eta=x>0\,.
 \label{lambdaA2}
\end{equation}

Introducing polar coordinates
\begin{equation}
    x=r\cos\theta \,, \qquad y=r\sin\theta \,, \qquad  {r>0\,,\quad 0\leq\theta\leq\tfrac{\pi}{2}} \,,
\end{equation}
one obtains
\begin{equation}
\begin{aligned}
e^{2 P_1} & ~=~    \frac{q  }{2\,r^2 \,( a\,r +q)}  \,,  \qquad  \qquad\qquad \qquad e^{-4 P_0 - \phi} \, h_2^2 ~=~  \frac{q\, \sin^2 \theta}{2\, ( a\,r +q) + q \,  \sin^2 \theta}  \,,  \\
    e^{2 \phi}  & ~=~  \frac{r^2\, (2\, ( a\,r +q) + q \,  \sin^2 \theta) }{2\,(  a\,r +q) ( ( a\,r +q)^2 + q^2 \,  \cos^2 \theta)}     \,,  \qquad
C_1 = v \,\partial_{v} w   ~=~ -  \frac{2\, ( a\,r +q)( a\,r + q \,  \sin^2 \theta )}{r\, (2\, ( a\,r +q) + q \,  \sin^2 \theta) }\,.
\end{aligned}
 \label{metfns2}
\end{equation}
 {We also have}
\begin{equation}
\mathcal{V}  {{}\equiv -\frac{1}{y}\,\partial_y h_1} ~=~ \frac{q\cos\theta}{r^2} \,,
\qquad A  {{}\equiv \partial_x h_1} ~=~ a ~+~ \frac{q\sin^2\theta}{r} \,.
 \label{VAex}
\end{equation}
Moreover,
\begin{equation}
 e^{-4 P_0 + \phi}  ~=~  \frac{q}{2\,  (a\,r +q) (\, ( a\,r +q)^2 + q^2 \,  \cos^2 \theta)}  \,, \qquad e^{-4 P_0 + \phi} \, h_1^2  ~=~  \frac{q\,  ( a\,r +q)  \,\cos^2 \theta}{2\, ( ( a\,r +q)^2 + q^2 \,  \cos^2 \theta)}   \,.
 \label{P0dil1}
\end{equation}

The full eleven-dimensional metric is thus
\begin{equation}
\begin{aligned}
d\tilde s_{11}^2 ~=~   \Lambda^{\frac{1}{3} }\,&  \bigg[ \,   {ds^2_{\AdS_5}}  ~+~ \frac{q  }{2\,( a\,r +q)}  \, \frac{dr^2}{r^2}  \\
&   ~+~     \frac{r^2 (2\, ( a\,r +q) + q \,  \sin^2 \theta)}{2\,  (a\,r +q) ( ( a\,r +q)^2 + q^2 \,  \cos^2 \theta)} \,\bigg (d \psi -  \frac{2\, ( a\,r +q)( a\,r + q \,  \sin^2 \theta )}{r\, (2\, ( a\,r +q) + q \,  \sin^2 \theta) }  \, d\varphi \bigg)^2  \\
&~+~  \frac{q  }{2\,( a\,r +q)}  \,  \bigg( \,d \theta^2  +  \frac{2\,( a\,r +q)\, \sin^2 \theta}{2\, ( a\,r +q) + q \,  \sin^2 \theta}\, d\varphi^2 + \frac{( a\,r +q)^2  \,\cos^2 \theta}{( ( a\,r +q)^2 + q^2 \,  \cos^2 \theta)}\,  d\Omega_2^2  \bigg) \,  \bigg]  \,,
 \label{11metric6}
\end{aligned}
\end{equation}
where
\begin{equation}
\Lambda ~\equiv~   \frac{2}{q}\, (a\,r +q) \big( ( a\,r +q)^2 + q^2 \,  \cos^2 \theta\big)  \,,
 \label{Lambdadefn}
\end{equation}
{and $ds^2_{\AdS_5}$ is the unit-radius AdS$_5$ metric of Appendix~\ref{sec:M5KKMM5p}. (We do not write it
in Poincar\'e coordinates, in order to avoid a clash between the coordinate $q$ of $\IR^{1,3}$ and the parameter
$q$ of \eqref{h1fam}.)}
As $r \to \infty$ this metric approaches
\begin{equation}
\begin{aligned}
d\tilde s_{11}^2 ~=~   \bigg(  \frac{2}{q}  \bigg)^{\frac{1}{3} }\,a \,&  \bigg[ \,  {\big(r {{}+\tfrac{q}{a}}\big)\, ds^2_{\AdS_5}}   \\
& ~+~ \frac{q}{2\,  a}  \, \frac{dr^2}{r^2}   ~+~     \frac{r {{}-q/a}}{a^2} \,\big (d \psi - a \, d\varphi \big)^2 \\
& ~+~  \frac{q}{2\, a}  \,  \big( \,d \theta^2  +  \sin^2 \theta \,  {\big(2\,d\varphi - a^{-1} d\psi\big)^2} +   \cos^2 \theta\,  d\Omega_2^2  \big) \,  \bigg]  {~+~ {\cal O}(r^{-1})} \,.
 \label{11met-ex-inf}
\end{aligned}
\end{equation}
 {Here the radial one-form is $dr/r$.}
The last parenthesis is the metric on a unit $S^4$. To identify the remaining part, recall that if  $ds_5^2$
is the metric on a unit, global  AdS$_5$, and $\chi$ is the angle around a circle of unit radius, then the
metric on global  AdS$_7$ is given by
\begin{equation}
ds_7^2 ~=~ d\nu^2 ~+~ \cosh^2 \nu \, ds_5^2 ~+~ \sinh^2 \nu \,  d\chi^2\,.
 \label{globAdS7}
\end{equation}
One can get the Poincar\'e section of AdS$_7$ by using the Poincar\'e section  {of} AdS$_5$,
\begin{equation}
d\tilde s_7^2 ~=~ d\nu^2 ~+~ \cosh^2 \nu \,  {ds^2_{\AdS_5}} ~+~ \sinh^2 \nu \,  d\chi^2\,.
 \label{PoinAdS7}
\end{equation}
As $\nu\to\infty$,  {the leading terms are}
\begin{equation}
d\tilde s_7^2 ~\mathrel{ {\sim}}~ d\nu^2 ~+~\frac{1}{4} \, e^{2 \nu} \, \bigg(   {ds^2_{\AdS_5}} ~+~  d\chi^2 \bigg) \,.
 \label{AdS7inf}
\end{equation}
Setting  {$r=\frac{q}{2a}\,e^{2\nu}$, $\psi = a\,(2\chi+\tilde\varphi)$ and $\varphi=\chi+\tilde\varphi$}
in \eqref{11met-ex-inf} gives
\begin{equation}
\begin{aligned}
d\tilde s_{11}^2 ~\mathrel{ {\sim}}~ & {\big(16\,q^2\big)^{\frac13} \bigg[ d\nu^2
 ~+~\frac14\, e^{2\nu}\,\Big(ds^2_{\AdS_5} ~+~ d\chi^2\Big)} \\
& {\qquad ~+~ \frac14\,\big(d\theta^2 + \sin^2\theta\,d\tilde\varphi^2
                   +\cos^2\theta\,d\Omega_2^2\big) \bigg]} \,,
\end{aligned}
\label{11met-ex-inf2}
\end{equation}
 {Thus, for all $a,q>0$,} the large-$r$ region is asymptotically AdS$_7\times S^4$,
 {with AdS$_7$ radius $L=(4q)^{1/3}$.}
 {The angles $\chi$ and $\tilde\varphi$ have period $2\pi$ for $\Delta\psi=2\pi a$ and $\Delta\varphi=2\pi$.}

In the limit $r\to0$,  {which lies at infinite distance,} the metric becomes
\begin{equation}
\begin{aligned}
d\tilde s_{11}^2 ~\sim~   \big(2\, q^2 \, (1+ \cos^2 \theta) \big)^{\frac{1}{3}} \,&  \bigg[ \,   {ds^2_{\AdS_5}} \\
&   ~+~ \frac{1}{2}\frac{dr^2}{r^2} ~+~   \frac{r^2}{q^2}\, \frac{ (1+ \frac{1}{2}\, \sin^2 \theta)}{ (1+ \cos^2 \theta) } \,\bigg (d \psi - \frac{1}{r} \,\frac{q\, \sin^2 \theta}{ (1+ \frac{1}{2}\, \sin^2 \theta)} \, d\varphi \bigg)^2  \\
&~+~ \frac{1}{2}\, \bigg( d \theta^2 +  \frac{\sin^2 \theta}{ (1+ \frac{1}{2}\, \sin^2 \theta)} \, d\varphi^2 + \frac{\cos^2 \theta}{(1+ \cos^2 \theta)} \,  d\Omega_2^2  \bigg) \,  \bigg]  \,.
 \label{11met-rto0-a}
\end{aligned}
\end{equation}
There is a completely regular overall warp factor that depends on $\theta$ alone.
The AdS$_5$ and $S^4$ are stabilized at fixed scales, but the latter is distorted.
The remainder of the metric forms a hyperbolic space, $\cH_2$,  {over which the $S^4$ is fibered.}

It is instructive to complete the square in $(\psi, {\varphi})$ in the opposite manner {. This gives}
\begin{equation}
\begin{aligned}
d\tilde s_{11}^{ {2}} ~\sim~   \big(2\, q^2 \, (1+ \cos^2 \theta) \big)^{\frac{1}{3}} \,&  \bigg[ \,   {ds^2_{\AdS_5}} \\
&  ~+~\frac{1}{2}\bigg( \frac{dr^2}{r^2} +   {\frac{r^2}{q^2}}\, d \psi ^2 \bigg)   \\
&~+~ \frac{1}{2}\, \bigg( d \theta^2 +  \frac{2\, \sin^2 \theta}{ (1+ \cos^2 \theta)} \,  \bigg(d\varphi  - \frac{r}{q}\,d\psi \bigg)^2 + \frac{\cos^2 \theta}{(1+ \cos^2 \theta)} \,  d\Omega_2^2  \bigg) \,  \bigg]  \,.
 \label{11met-rto0-c}
\end{aligned}
\end{equation}
This makes the hyperbolic sections, $\cH_2$, much simpler and shows that the fibration is smooth as $r\to0$.
 {With $X=-\psi$ and $Z=q/r$, \eqref{11met-rto0-c} reproduces the $\mathcal{N}=2$ solution of
Maldacena and N\'u\~nez \cite{Maldacena:2000mw}, equation~(26), up to a factor $L^2$.}
 {Since $\psi$ is periodic, $r\to0$ is a cusp of $\cH_2/\IZ$.}
If one were to reduce to IIA on $\psi$,  {the resulting geometry would be singular at the cusp.}

The metric in \eqref{11met-rto0-c} has all the hallmarks of an uplift of an $S^4$ compactification to gauged
supergravity in seven dimensions, with a Kaluza-Klein  {connection} $-\frac{r}{q}\,d\psi$.
 {In fact, \eqref{h1fam} gives the $S^4$ uplift \cite{Cvetic:1999xp} of the one-charge solution of
\cite{Gutperle:2022pgw,Gutperle:2023yrd} at $q_1=\tfrac14$.}
 {In the conventions of equation~(3.6) of \cite{Gutperle:2023yrd} (GKR), we set
$g=2$, $q_2=\mu_{\rm GKR}=0$, $a_1=-\tfrac12$, $\kappa=4q$ and identify}
 {\begin{equation}
y_{\rm GKR} ~=~ \frac12 ~+~ \frac{a\,r}{2\,q} \,, \qquad z ~=~ \frac{\psi}{a}-\varphi ~=~ \chi \,, \qquad \phi_1
~=~ \varphi \,, \qquad \theta_{\rm GKR} ~=~ \theta \,.
 \label{GKRmap}
\end{equation}}
 {The cusp corresponds to the double root at $y_{\rm GKR}=\frac12$
studied in Appendix~A.2 of \cite{Couzens:2022yjl}.}

\subsection{A family of defect solutions}
\label{ssA:family}

 {Consider the family}  {with $\eta_0>0$}
 {%
\begin{equation}
h_1 ~=~ a\,x ~+~ \frac{b}{2}\,\big(r_+ - r_-\big) \,, \qquad r_\pm ~=~ \sqrt{(x\pm\eta_0)^2+y^2}\,, \qquad
b ~\geq~ a ~>~ 0 \,,
 \label{h1kink}
\end{equation}
which solves \eqref{h2eqn3} and has line-charge density}
 {\begin{equation}
\lambda(\eta) ~=~ \begin{cases}
  2\,(a+b)\,\eta\,, &  {0\leq\eta\leq\eta_0}\,, \\[2pt]
  2\,(a\,\eta + b\,\eta_0)\,, & \eta>\eta_0\,.
\end{cases}
\label{lambdakink}
\end{equation}}
 {In prolate spheroidal coordinates}
 {$x=\eta_0\,\xi c$, $y=\eta_0\sqrt{(\xi^2-1)(1-c^2)}$, with $\xi\geq1$ and $0\leq c\leq1$,
one has $h_1=\eta_0\,c\,(a\xi+b)$.}
 {For $b=ka$, $k\in\IZ_{>0}$, this gives the one-charge solution
of \cite{Gutperle:2023yrd} with $q_1=\frac14(1-k^{-2})$}  {and $q=b\eta_0$.
In the same gauge as in \eqref{GKRmap}, the map is}
 {\begin{equation}
y_{\rm GKR} ~=~ \frac{\xi+k}{2k}\,, \qquad \cos\theta_{\rm GKR} ~=~  {c} \,, \qquad z ~=~ \frac{\psi}{a}-\varphi
\,, \qquad  {\phi_1 ~=~ \varphi} \,.
\label{GKRmapk}
\end{equation}}

 {For $k=1$ the solution is AdS$_7\times S^4$. For $k>1$ the kink at}
 {$\xi=c=1$}  {gives an $\IR^4/\IZ_k$ singularity, corresponding to $k$ D6 branes upon reduction along $\psi$.}
 {The four-cycle at the tip ($\xi=1$) carries $N/k$ units of four-form flux.}
 {Flux quantization requires $k\mid N$.}
 {The Young diagram is a rectangle of width $k$ and height $N/k$
\cite{Gaiotto:2009gz,Gutperle:2023yrd,Couzens:2025nxw}.}

 {Since $r_+-r_-=4x\eta_0/(r_++r_-)$, the formal limit $k\to\infty$ at fixed $a,q$
gives \eqref{h1fam} for $r>0$.}
 {The maximal defect, with flavour symmetry $SU(N)$, has $k=N$.}
 {At large $N$, \eqref{h1fam} approximates its geometry for $r\gg\eta_0=q/(Na)$, outside the orbifold tip.}

\subsection{Relation to other solutions}

Evidently there is rich structure in these M5-KKM solutions.
 {The same seven-dimensional family also includes the two-charge spindle solutions
\cite{Ferrero:2021wvk} and the one-charge disc solutions \cite{Bah:2021mzw,Bah:2021hei,Couzens:2022yiv}.}
 {Line charges with several kinks give defects labelled by arbitrary Young diagrams
\cite{Gaiotto:2009gz,Gutperle:2023yrd,Couzens:2025nxw}.}
 {They follow by superposing the $r_+-r_-$ terms in \eqref{h1kink}, since \eqref{h2eqn3} is linear.}
We also expect a parallel story for the M2-KKM{-M2'} system described in Section~\ref{ss:M-Ads2} and for the D3-KKM-D3' system described in Section \ref{sec:D3D3KKM}, in
which the M2/D3 and M2'/D3' also combine by wrapping holomorphic curves in the $4$-manifold defined by the KKM.

\newpage

\begin{adjustwidth}{-1mm}{-1mm} 

\bibliographystyle{utphys}      

\bibliography{references}       

\end{adjustwidth}

\end{document}